\documentclass[10pt,twoside,letterpaper]{article}
\usepackage[letterpaper,textwidth=5.55in,textheight=8.6in,
  hcentering,top=1.05in,headheight=13pt,headsep=15pt]{geometry}
\usepackage{lmodern}
\usepackage{fancyhdr}
\usepackage[small,bf]{titlesec}
\usepackage[font=small,labelfont=bf]{caption}
\usepackage{graphicx,multirow}
\usepackage{amsmath,amssymb,amsfonts,amsthm}
\usepackage[title]{appendix}
\usepackage{booktabs,longtable,array,microtype,enumitem}
\usepackage{tikz}
\usetikzlibrary{arrows.meta,positioning}
\usepackage{bm,tabularx,pdflscape,xspace}
\usepackage{xcolor}
\usepackage[hidelinks]{hyperref}

\theoremstyle{plain}
\newtheorem{theorem}{Theorem}[section]
\newtheorem{proposition}[theorem]{Proposition}
\newtheorem{lemma}[theorem]{Lemma}
\newtheorem{corollary}[theorem]{Corollary}
\theoremstyle{definition}
\newtheorem{definition}[theorem]{Definition}

\theoremstyle{remark}
\newtheorem{remark}[theorem]{Remark}

\newcommand{\NN}{\mathbb{N}}
\newcommand{\uplusm}{\mathbin{\uplus}}
\newcommand{\mset}[1]{\{\!\!\{#1\}\!\!\}}
\newcommand{\wt}{\operatorname{wt}}
\newcommand{\degH}{\operatorname{deg}_{\mathcal H}}
\newcommand{\OPT}{\operatorname{OPT}}
\newcommand{\val}{\operatorname{val}}
\newcommand{\pos}[1]{(#1)_{+}}
\newcommand{\ThreeDM}{\textnormal{\textsc{3DM}}\xspace}

\newcommand{\Symthreepart}{\textup{Sym-3-Partition}\xspace}
\newcommand{\MaxSymthreepart}{\textup{Max-Sym-3-Partition}\xspace}
\newcommand{\MaxThreeDMThree}{\textnormal{\textsc{Max-3DM-3}}\xspace}
\newcommand{\NthreeDM}{\textnormal{\textsc{N3DM}}\xspace}
\newcommand{\MaxNthreeDM}{\textnormal{\textsc{Max-N3DM}}\xspace}
\newcommand{\SNthreeDM}{\textnormal{\textsc{SN3DM}}\xspace}
\newcommand{\MaxSNthreeDM}{\textnormal{\textsc{Max-SN3DM}}\xspace}
\newcommand{\SthreeDM}{\textnormal{\textsc{S3DM}}\xspace}
\newcommand{\MaxSthreeDM}{\textnormal{\textsc{Max-S3DM}}\xspace}
\newcommand{\APX}{\textnormal{APX}\xspace}
\newcommand{\NkDM}{\textnormal{\textsc{N$k$DM}}\xspace}
\newcommand{\SNkDM}{\textnormal{\textsc{SN$k$DM}}\xspace}
\newcommand{\MaxNkDM}{\textnormal{\textsc{Max-N$k$DM}}\xspace}
\newcommand{\MaxSNkDM}{\textnormal{\textsc{Max-SN$k$DM}}\xspace}
\newcommand{\MinMaxNkDM}{\textnormal{\textsc{MinMax-N$k$DM}}\xspace}
\newcommand{\MinMaxSNkDM}{\textnormal{\textsc{MinMax-SN$k$DM}}\xspace}
\newcommand{\ErgWork}{\textnormal{\textsc{Erg-Work}}\xspace}

\newcommand{\Pairset}{\mathcal{P}}
\newcommand{\barrier}{\bot}
\newcommand{\Kvec}{\mathbf{K}}
\newcommand{\omegavec}{\boldsymbol{\omega}}

\hypersetup{
  pdftitle={Class Symmetry in Multidimensional Matching: Complexity and Approximability},
  pdfauthor={Zhi-Long Chen and Nicholas G. Hall},
  pdfkeywords={multidimensional matching, class symmetry, strong NP-completeness, APX-completeness, job rotation, scheduling with bag constraints}
}

\makeatletter
\renewcommand{\@maketitle}{%
  \noindent{\raggedright\LARGE\bfseries \@title\par}
  \vspace{0.8em}
  \noindent{\large \@author\par}
  \vspace{1.4em}}
\makeatother
\renewenvironment{abstract}
  {\par\noindent\textbf{Abstract.}\enspace\ignorespaces}
  {\par\medskip}

\title{Class Symmetry in Multidimensional Matching: Complexity and Approximability}
\author{Zhi-Long Chen\thanks{Robert H. Smith School of Business, University of Maryland, College Park, MD 20742, United States. \href{mailto:zlchen@umd.edu}{\texttt{zlchen@umd.edu}}.}
  \qquad Nicholas G. Hall\thanks{Corresponding author. Fisher College of Business, The Ohio State University, Columbus, OH 43210, United States. \href{mailto:hall.33@osu.edu}{\texttt{hall.33@osu.edu}}.}}
\date{}

\begin{document}
\maketitle

\begin{abstract}
\leavevmode{}Multidimensional matching problems partition the items of several classes into tuples with one item from each class. We study five such problems, arising in scheduling, vehicle platooning, repeated assignment, selective assembly, and risk aggregation: numerical three-dimensional matching, numerical matching with $k$ classes, job rotation scheduling, scheduling with bag constraints, and three-dimensional matching with its graph version, triangle packing. An instance is class-symmetric if all classes carry the same multiset of data. The general versions of these problems are intractable, whereas the complexity of their class-symmetric versions was open or only partly known. We show that class symmetry alone makes none of them easier. We prove that numerical three-dimensional matching remains strongly NP-complete with three identical classes, which settles an open problem, and that the same holds with $k$ identical classes for every fixed $k\in\{4,6,8,12,16,\ldots\}$. We also prove that job rotation with time-invariant risks is strongly NP-hard for three periods, as conjectured by Kovalev, Chalamon, and Collignon, and hence so is scheduling with three identical bags. Three-dimensional matching and triangle packing stay NP-complete when one bounded-degree graph governs all pairs of classes. Their maximum-cardinality versions, and that of symmetric numerical three-dimensional matching, are APX-complete. For job rotation and bag-constrained scheduling, a known efficient polynomial-time approximation scheme applies, and we show that no fully polynomial one exists unless $\mathrm{P}=\mathrm{NP}$. As a by-product, 3-Partition remains strongly NP-complete when its input is three copies of one multiset. Finally, we collect known and new special cases in which class symmetry does make a problem easier to solve.

\end{abstract}

\section{Introduction}\label{sec:intro}

\leavevmode{}Many problems in scheduling, logistics, fair division, and risk management ask for \emph{tuples} that take exactly one item from each of several given sets, which we call \emph{classes}. The classes may be the periods of a rotation plan, the rounds of a repeated allocation, the bags of a scheduling instance, or the lots of an assembly process. Whether a tuple is acceptable, or what it costs, depends only on the data of its items. Three-Dimensional Matching (\ThreeDM) and Numerical Three-Dimensional Matching (\NthreeDM) \cite{Karp1972,GareyJohnson1979} are the classical multidimensional matching problems of this kind. Their hardness proofs rely on classes that play visibly different roles. In many applications, however, the classes are not different at all: the same stations are staffed in every period, and the same items are offered in every round. This paper studies what such \emph{class symmetry} does to the complexity and approximability of multidimensional matching problems.

\subsection{Class Symmetry}\label{subsec:class-symmetry}

\begin{definition}[Class symmetry]\label{def:class-symmetry}
Consider a multidimensional matching problem whose instances consist of $k\ge2$ pairwise disjoint \emph{classes} $V_1,\ldots,V_k$ of $n$ items each, a datum $w(v)$ for every item $v$, and a rule that decides which \emph{class-transversal} $k$-tuples, that is, tuples with exactly one item from each class, are admissible, or what they cost, as a function of the multiset of data of their items. A solution is a partition of the items into $n$ class-transversal $k$-tuples or, in a maximization version, a collection of pairwise disjoint admissible ones. An instance is \emph{class-symmetric} if all $k$ classes carry the same multiset of data. It is \emph{partially class-symmetric} if at least two, but not all, of the classes carry the same multiset.
\end{definition}

\leavevmode{}Because admissibility depends only on the multiset of data in a tuple, a class-symmetric instance is unchanged when its classes are relabeled. In the numerical problems of this paper, the data are positive integers, and a tuple is admissible when its data sum to a target. In the combinatorial problems, the data are vertices, and a tuple is admissible when it forms an edge or a triangle. The classes of a class-symmetric instance remain distinct sets of items: a station in period~1 and the same station in period~2 carry the same risk but are different items. If the class labels are forgotten, the $k$ classes become one pool in which every datum occurs a multiple of $k$ times, and a solution becomes a partition of the pool into $k$-element parts. This \emph{unlabeled form} is a partition problem rather than a matching problem, but it is a useful proof device. Proposition~\ref{prop:transfer} shows that forgetting the labels leaves the optimum unchanged, and Section~\ref{subsec:sym3part} uses this to obtain a consequence for 3-Partition. Whether a tuple may use the same underlying object in two classes, as when a worker returns to a station, depends on the application; our results for three classes hold either way (Proposition~\ref{prop:impact-window}).

\leavevmode{}The same restriction appears in the literature under problem-specific names: identical columns in column-permutation and joint-mixability problems \cite{Haus2015,BelliniKarasanPinar2016}, complete mixability in risk theory \cite{WangWang2016}, time-invariant risks in job rotation \cite{OttoScholl2013,KovalevChalamonCollignon2021}, and identical valuations in repeated allocation \cite{CaragiannisNarang2024,IgarashiEtAl2024}. We use the single term \emph{class symmetry} for all of them. Other notions of symmetry, such as symmetric distance matrices, concern different invariances and are not considered. In particular, class symmetry is a property of the input data. It differs from the symmetry of an integer programming formulation, which symmetry-breaking methods address \cite{Margot2010}, although identical classes do create large symmetry groups in assignment formulations. Our hardness results show that, unless $\mathrm{P}=\mathrm{NP}$, this structure cannot be exploited to obtain polynomial or pseudo-polynomial algorithms for the problems we consider.

\subsection{Applications with Class Symmetry}\label{subsec:impact-models}

In each of the following applications, a solution is a multidimensional matching: the items of the classes are partitioned into class-transversal tuples, and the application determines what the classes and the tuples are.

\paragraph{Job rotation}
\leavevmode{}In ergonomic job rotation \cite{OttoScholl2013,KovalevChalamonCollignon2021}, $n$ workers rotate among $n$ stations over $T$ periods. Every station is staffed in every period, and the maximum cumulative risk of a worker is to be minimized. The classes are the periods, and the stations that a worker staffs in the $T$ periods form a class-transversal $T$-tuple. The instance is class-symmetric when every station $j$ carries the same risk $e_j$ in every period. For $T=3$, the lower bound $3\sum_je_j/n$ is attained exactly when the three copies of the stations can be split into equal-risk triples, one station per period. Kovalev, Chalamon, and Collignon~\cite{KovalevChalamonCollignon2021} proved this time-invariant problem NP-hard in the ordinary sense and left open whether it is strongly NP-hard, conjecturing that it is.

\paragraph{Risk aggregation}
\leavevmode{} Suppose that each of $k$ business units faces $n$ equally likely loss scenarios. Rearranging the losses of a unit across the scenarios leaves its marginal distribution unchanged, and the aggregate loss has zero variance exactly when every scenario total equals the average \cite{Haus2015,WangWang2016}. The classes are the units, every scenario takes one loss from each unit, and a scenario table is a $k$-dimensional matching. The classes are identical when all units share one loss catalogue.

\paragraph{Repeated matching}

In repeated matching \cite{CaragiannisNarang2024}, agents are matched to the same items in each of several rounds, so every agent receives one item per round. The rounds are identical classes, and the items that an agent receives over the rounds form a class-transversal tuple. Under identical valuations, an outcome is envy-free overall exactly when all agents receive the same cumulative value.

\paragraph{Scheduling with identical bags}

In scheduling with bag constraints \cite{DasWiese2017,GrageJansenKlein2019}, no machine may process two jobs of the same bag. If every bag contains one job for each machine, every machine receives exactly one job of each bag, so the bags are the classes and the job sets of the machines are class-transversal tuples. The bags are identical when the same batch of jobs is submitted several times.

\paragraph{Selective assembly}
Selective assembly matches measured parts to meet tolerances tighter than those of random assembly \cite{MeaseNairSudjianto2004}. If every stack takes one spacer from each of three lots that are balanced to the same grade counts, the lots are identical classes and the stacks form a three-dimensional matching.

\paragraph{Vehicle platooning and other models based on \NthreeDM}
\leavevmode{}In the platoon formation problems that we studied in earlier work~\cite{ChenHallVehicle2026}, a three-segment problem with identical vehicles is exactly \NthreeDM with three identical classes. More broadly, \NthreeDM is a hardness source for two-machine flow shops with delays \cite{YuHoogeveenLenstra2004}, single-machine scheduling with equal processing times \cite{WeiYuan2019}, shared multi-processor scheduling \cite{DereniowskiKubiak2017}, periodic due-date scheduling \cite{ChoiMinPark2019}, finite pinwheel scheduling \cite{KanellopoulosEtAl2026}, and optimistic bilevel scheduling \cite{SchauEtAl2026}. When the three pools of such a model carry identical profiles, its symmetric special case needs a hardness source with identical weight classes.

\subsection{Purpose and Contributions}\label{subsec:results}

\leavevmode{}The applications of Section~\ref{subsec:impact-models} lead to five problems, which we define in Section~\ref{sec:problems}. \NthreeDM models vehicle platooning, selective assembly, repeated matching, and risk aggregation with three classes. Numerical matching with $k$ classes (\NkDM) models the same applications with $k$ classes. Job rotation scheduling and scheduling with bag constraints are min--max versions of \NkDM, with the periods or the bags as classes (Sections~\ref{subsec:prob-jobrot} and~\ref{subsec:prob-bags}). Three-dimensional matching and its graph version, triangle packing, form the combinatorial counterpart of \NthreeDM. There, a triple is admissible when it is an edge of a given hypergraph or a triangle of a given graph, not when its numbers sum to a target. We write \SNthreeDM, \SNkDM, and \SthreeDM for the class-symmetric versions of \NthreeDM, \NkDM, and \ThreeDM, respectively.

\leavevmode{}For each of these problems, the general version, with arbitrary classes, is known to be intractable. The class-symmetric version looks much simpler, and its complexity was open; for job rotation, only ordinary NP-hardness was known \cite{KovalevChalamonCollignon2021}. For two of the problems, the question has been posed explicitly as an open problem, each time with a conjecture of strong NP-hardness. We posed the complexity of \SNthreeDM in earlier work on vehicle platooning~\cite{ChenHallVehicle2026}, and Kovalev, Chalamon, and Collignon~\cite{KovalevChalamonCollignon2021} posed the strong NP-hardness of job rotation with time-invariant risks. %
The few class-symmetric cases settled in the literature, such as two identical classes \cite{Hsu1984} or a fixed class size \cite{Haus2015,KovalevChalamonCollignon2021}, do not cover full class symmetry with arbitrary data. This paper has two goals. The first is to show that class symmetry is a common and practically motivated restriction that unites several multidimensional matching problems. The second is to determine the complexity and approximability of their class-symmetric versions, and thus to show where symmetry {\em does}, and where it {\em does not}, change the difficulty of a problem.

\leavevmode{}Table~\ref{tab:contrib} summarizes our results. We show that class symmetry does not reduce the complexity of any of the five problems. In particular, our results settle both open problems and confirm both conjectures: \SNthreeDM is strongly NP-complete, and job rotation with time-invariant risks is strongly NP-hard already for three periods. Section~\ref{subsec:further} collects a few boundary cases, some from the literature and some observed by us, in which class symmetry does make a problem easier.

For the maximum-cardinality objective, we show that all the problems are in \APX{}, the class of optimization problems that admit a polynomial-time constant-factor approximation algorithm. We also show that the maximization versions of \SNthreeDM, \SthreeDM, and triangle packing with a common graph are APX-complete, so they admit no polynomial-time approximation scheme (PTAS) unless $\mathrm{P}=\mathrm{NP}$. For $k\ge4$ identical classes, approximation hardness remains open. For the min--max objective, Grage, Jansen, and Klein~\cite{GrageJansenKlein2019} gave an efficient polynomial-time approximation scheme (EPTAS) for bag-constrained scheduling. By an observation of ours (Section~\ref{subsec:prob-bags}), it also applies to job rotation, and our hardness results show that it cannot be improved to a fully polynomial-time approximation scheme (FPTAS) unless $\mathrm{P}=\mathrm{NP}$.

Finally, we show that forgetting the class labels leaves the optimum unchanged (Proposition~\ref{prop:transfer}). As a consequence of our results, 3-Partition remains strongly NP-complete, and its maximization version APX-complete, when the input consists of three copies of one multiset (Section~\ref{subsec:sym3part}). 

\begin{table}[t]
\caption{The five problems and our results for their class-symmetric versions. Here $\mathcal{K}=\{3,4,6,8,12,16,\ldots\}=\{3\}\cup\{2^a:a\ge2\}\cup\{3\cdot2^a:a\ge1\}$; ``max'' is the maximum-cardinality objective and ``min--max'' the bottleneck objective; inapproximability results assume $\mathrm{P}\ne\mathrm{NP}$, and APX-completeness is under PTAS-reductions. Entries with a citation are known results, except that a citation after ``posed as open'' or ``conjectured'' gives the source of an open problem; all other entries are results of this paper.\label{tab:contrib}}
\centering
\small
\begin{tabular}{@{}>{\raggedright\arraybackslash}p{0.27\textwidth}>{\raggedright\arraybackslash}p{0.25\textwidth}>{\raggedright\arraybackslash}p{0.21\textwidth}>{\raggedright\arraybackslash}p{0.17\textwidth}@{}}
\toprule
Class-symmetric problem & Complexity status & Approximability & Reference \\
\midrule
\SNthreeDM: three identical classes & Strongly NP-complete; posed as open and conjectured in \cite{ChenHallVehicle2026}. & Max: APX-complete; no PTAS; $3$-approximation. & Theorems~\ref{thm:main-exact}, \ref{thm:main-gap}, \ref{thm:main-lred}; Proposition~\ref{prop:apx-membership} \\

\addlinespace
\SNkDM: $k$ identical classes & Strongly NP-complete for fixed $k\in\mathcal{K}$; polynomial for $k=2$ \cite{Hsu1984}; open for other $k\ge5$. & Max: $k$-approximation; APX-hardness open for $k\ge4$. & Theorem~\ref{th:arity}; Proposition~\ref{prop:k-approx} \\
\addlinespace
Job rotation, $T$ periods, time-invariant risks & Strongly NP-hard for fixed $T\in\mathcal{K}$, as conjectured in \cite{KovalevChalamonCollignon2021}; polynomial for $T=2$ \cite{Hsu1984}. & Min--max: EPTAS via \cite{GrageJansenKlein2019}; no FPTAS. & Theorem~\ref{thm:jobrot} \\
\addlinespace
Scheduling with $b$ identical bags & Strongly NP-hard for $b\in\mathcal{K}$ identical bags. & Min--max: EPTAS \cite{GrageJansenKlein2019}; no FPTAS. & Corollary~\ref{cor:bags} \\
\addlinespace
\SthreeDM: class-symmetric \ThreeDM; triangle packing with a common graph & NP-complete, also for maximum degree eight. & Max: APX-complete; no PTAS; $3$-approximation. & Theorems~\ref{th:graph}, \ref{thm:graph-apx}; Corollary~\ref{cor:cs3dm} \\
\bottomrule
\end{tabular}
\end{table}

\leavevmode{}\emph{A common method.} All our hardness proofs face the same difficulty, \emph{role recovery}. An ordinary reduction from a three-class source lets the three destination classes play the three source roles. Under class symmetry the destination classes expose identical catalogues, so the asymmetric source roles must be reconstructed from incidence structure alone. We do this with one set of mechanisms in all our proofs. We forget the class labels and restore them at the end by edge coloring. A role tag on every item admits only the intended tuples, two coordinates of the weights keep auxiliary items inside one gadget, and degree equations force the multiplicities of filler tuples. For the approximation results, the decoding also tolerates a bounded number of missing tuples. Section~\ref{subsec:common} describes these mechanisms, and Sections~\ref{sec:exact}--\ref{sec:lred} develop them for \SNthreeDM and extend them to the other problems.

\subsection{Organization}\label{subsec:organization}

Section~\ref{sec:problems} defines the five problems and reviews the literature, and Section~\ref{sec:problem} states the results. Sections~\ref{sec:exact}, \ref{sec:gap}, and~\ref{sec:lred} give the NP-completeness, inapproximability, and APX-completeness arguments, and Section~\ref{sec:conclusion} concludes and records a design checklist for symmetry-preserving reductions. The proofs are in Appendices~\ref{app:exact}--\ref{app:sym3part}, and Appendix~\ref{app:examples} gives worked yes- and no-instances.

\section{Problems and Related Literature}\label{sec:problems}

This section defines the five problems, each in its general and in its class-symmetric version, links them to the applications of Section~\ref{subsec:impact-models}, and reviews what is known about their complexity and approximability.

\subsection{Numerical Three-Dimensional Matching}\label{subsec:prob-n3dm}

Numerical Three-Dimensional Matching (\NthreeDM), problem SP16 of Garey and Johnson~\cite{GareyJohnson1979}, is a standard source of strong NP-completeness reductions, because its common target enforces both a three-way assignment and exact arithmetic \cite{GareyJohnson1978}. Repeated values are allowed throughout the paper, so we distinguish an \emph{item occurrence} from its weight.

\begin{definition}[Numerical Three-Dimensional Matching]\label{def:n3dm}
An instance of \NthreeDM is a tuple $I=(X,Y,Z,w,T)$, where $X,Y,Z$ are pairwise disjoint finite sets with $|X|=|Y|=|Z|=m\ge1$, $w:X\uplusm Y\uplusm Z\to\NN_{>0}$, and $T\in\NN_{>0}$ is a target. A feasible matching is a partition of $X\uplusm Y\uplusm Z$ into $m$ triples, each containing one item of every class and having total weight $T$; a feasible instance therefore satisfies $mT=\sum_{u}w(u)$.
\end{definition}

\begin{definition}[Identical weight classes; \SNthreeDM]\label{def:sn3dm}
\SNthreeDM is the restriction of \NthreeDM to instances whose three classes carry the same multiset of weights. Equivalently, the classes are disjoint labeled copies $S^X,S^Y,S^Z$ of one weighted occurrence set $S$; they remain disjoint and labeled.
\end{definition}

\begin{definition}[\MaxNthreeDM and \MaxSNthreeDM]\label{def:max-n3dm}\label{def:max-sn3dm}
An instance of \MaxNthreeDM is a tuple $I=(A,B,C,w,t)$ with pairwise disjoint classes $A,B,C$ of cardinality $n$, $w:A\uplusm B\uplusm C\to\NN_{>0}$, and $t\in\NN_{>0}$. A feasible solution is a collection of pairwise item-disjoint triples $(a,b,c)\in A\times B\times C$ with $w(a)+w(b)+w(c)=t$, and the objective is to maximize their number; the optimum is $\OPT_{\mathrm{N}}(I)$. \MaxSNthreeDM is the restriction to identical weight classes, with optimum $\OPT_{\mathrm{SN}}$.
\end{definition}

\leavevmode{}\NthreeDM is strongly NP-complete \cite{GareyJohnson1979}. \MaxNthreeDM is a special case of $3$-set packing, for which local search gives the ratios $3/2+\varepsilon$ \cite{HurkensSchrijver1989} and $4/3+\varepsilon$ \cite{Cygan2013}. The closest prior hardness result is that of Yu, Hoogeveen, and Lenstra~\cite{YuHoogeveenLenstra2004}, who prove \NthreeDM strongly NP-complete when \emph{two} of the classes equal $\{1,\ldots,n\}$. This partially class-symmetric problem is called Restricted Numerical Three-Dimensional Matching (RN3DM). Whether it remains strongly NP-complete when its free class consists of distinct numbers is open \cite{KanellopoulosEtAl2026b}. The two restrictions are different: in RN3DM, two classes are the fixed set $\{1,\ldots,n\}$ and the third is arbitrary, whereas in \SNthreeDM all three classes carry the same arbitrary multiset. Neither problem contains the other, so the RN3DM result does not imply ours and vice versa. The labeled problem is also a column-permutation problem \cite{Hsu1984,CoffmanYannakakis1984} (Section~\ref{subsec:prob-nkdm}). Haus~\cite{Haus2015} proves its equal-row-sum version strongly NP-complete for arbitrary columns and solves identical columns for a fixed number of rows. In earlier work on vehicle platooning~\cite{ChenHallVehicle2026}, we identified \SNthreeDM for a specific three segment journey, posed its complexity as an open problem, and conjectured that it is strongly NP-hard. For the class-symmetric problem, neither the complexity nor the approximability was known before this paper. 

\subsection{Numerical \texorpdfstring{$k$}{k}-Dimensional Matching}\label{subsec:prob-nkdm}

\begin{definition}[Numerical $k$-dimensional matching]\label{def:nkdm}
Let $k\ge2$ be fixed. An instance consists of pairwise disjoint classes $V_1,\ldots,V_k$ of $n$ items each, a weight function $w:V_1\uplusm\cdots\uplusm V_k\to\NN_{>0}$, and a target $B\in\NN_{>0}$. Numerical $k$-Dimensional Matching (\NkDM) asks whether the items can be partitioned into $n$ class-transversal $k$-tuples, each of total weight $B$. Its maximization version \MaxNkDM asks for the maximum number of pairwise item-disjoint class-transversal $k$-tuples of weight $B$. Further, its bottleneck version \MinMaxNkDM, which has no target, asks for a partition of the items into $n$ class-transversal $k$-tuples that minimizes the largest tuple weight. An instance has \emph{identical classes} if all $k$ classes carry the same multiset of weights; the corresponding restrictions are denoted \SNkDM, \MaxSNkDM, and \MinMaxSNkDM.
\end{definition}

\leavevmode{}For $k=3$, \NkDM is \NthreeDM. A perfect solution consists of $n$ tuples of weight $B$, so it can exist only if $B$ equals the total weight of all items divided by $n$. We call this value the \emph{forced average} target; with identical classes and common class $\mset{\alpha_1,\ldots,\alpha_n}$, it equals $k\sum_j\alpha_j/n$. Write the weights of class $V_j$ as the $j$th column of an $n\times k$ matrix. Then \MinMaxNkDM is the column-permutation, or assembly-line crew scheduling, problem \cite{CoffmanYannakakis1984,Hsu1984}, and \NkDM with the forced average target asks whether the matrix is jointly mixable \cite{Haus2015,BelliniKarasanPinar2016}. Class symmetry means that all columns contain the same entries. \NkDM is strongly NP-complete for every fixed $k\ge3$, by padding an \NthreeDM instance with $k-3$ classes of unit weights \cite{Haus2015}, and Haus~\cite{Haus2015} gives a PTAS for \MinMaxNkDM for every fixed $k$. For identical classes, three cases are polynomially solvable: $k=2$ \cite{Hsu1984}, a fixed class size \cite[Lemma~7]{Haus2015}, \cite[Theorem~2]{KovalevChalamonCollignon2021}, and a bounded number of distinct weights \cite[Theorem~4]{Haus2015}. The complexity for fixed $k\ge3$ was open before this paper.

\subsection{Job Rotation Scheduling}\label{subsec:prob-jobrot}

\begin{definition}[Ergonomic job rotation scheduling]\label{def:jobrot}
There are $n$ workers, $n$ jobs, and $T$ periods. In every period each worker performs exactly one job and each job is performed by exactly one worker. Performing job $j$ in period $t$ incurs an ergonomic risk $e_{jt}\in\NN_{>0}$, and the objective is to minimize the maximum, over the workers, of the total risk accumulated over the $T$ periods. The risks are \emph{time-invariant} if $e_{jt}=e_j$ for all periods $t$.
\end{definition}

With time-varying risks, this is the ergonomic job rotation scheduling problem of Otto and Scholl~\cite{OttoScholl2013}; it is \MinMaxNkDM with the $k=T$ periods as classes, and it is strongly NP-hard \cite{Hsu1984,OttoScholl2013}. Time-invariant risks give identical classes, that is, \MinMaxSNkDM with common class $\mset{e_1,\ldots,e_n}$; this is the static variant of \cite{OttoScholl2013} and the problem \ErgWork of \cite{KovalevChalamonCollignon2021}. It is solved by sorting when $T=2$ \cite{Hsu1984} and is polynomially solvable for every fixed $n$ \cite[Lemma~7]{Haus2015}, \cite[Theorem~2]{KovalevChalamonCollignon2021}. Kovalev, Chalamon, and Collignon~\cite{KovalevChalamonCollignon2021} proved it NP-hard in the ordinary sense, with $T=n/2$ periods and risks that are exponentially large in $n$, and conjectured that it is strongly NP-hard.

\subsection{Scheduling with Bag Constraints}\label{subsec:prob-bags}

\begin{definition}[Makespan scheduling with bag constraints]\label{def:bags}
An instance consists of $m$ identical machines and a set of jobs with processing times in $\NN_{>0}$ that is partitioned into bags $B_1,\ldots,B_b$. A schedule assigns every job to a machine so that no machine receives two jobs of the same bag, and the objective is to minimize the makespan, the maximum total processing time assigned to a machine. An instance has \emph{identical bags} if all bags carry the same multiset of processing times.
\end{definition}

The problem, often denoted $P|\mathrm{bag}|C_{\max}$, has a PTAS \cite{DasWiese2017} and an EPTAS \cite{GrageJansenKlein2019} for an arbitrary number of bags. With bags of size one it is makespan minimization on identical machines, so it is strongly NP-hard \cite{GareyJohnson1979}, but the complexity of the problem with identical bags was unknown before this paper. We observe that if every bag contains exactly $m$ jobs, every machine receives one job of each bag, and the problem is \MinMaxNkDM with $k=b$ and $n=m$. In particular, job rotation with $T$ periods is bag-constrained scheduling with $T$ bags of $n$ jobs on $n$ machines, and time-invariant risks correspond to identical bags.

\subsection{Three-Dimensional Matching and Triangle Packing}\label{subsec:prob-3dm}

In Three-Dimensional Matching (\ThreeDM) \cite{Karp1972}, the input consists of pairwise disjoint sets $X,Y,Z$ of $q$ elements each and a set $M\subseteq X\times Y\times Z$ of triples, and the question is whether $M$ contains $q$ pairwise disjoint triples. Its graph version is triangle packing in a tripartite graph with classes $X,Y,Z$: the admissible triples are the triangles, and the perfect version is Partition into Triangles \cite{GareyJohnson1979} on tripartite graphs. Triangle packing is the special case of \ThreeDM in which admissibility of a triple is decided by three bipartite compatibility graphs, one for each pair of classes. We use the following bounded maximization version of \ThreeDM as the source of our approximation-preserving reductions.

\begin{definition}[Bounded Maximum Three-Dimensional Matching]\label{def:max3dm3}
An instance of \MaxThreeDMThree is a three-partite $3$-uniform hypergraph $H=(U,V,W;E)$ with $E\subseteq U\times V\times W$, in which every vertex belongs to at most three edges. A feasible solution is a set of pairwise vertex-disjoint edges; the maximum cardinality is denoted $\OPT_{3\mathrm{DM}}(H)$. We write $p=|E|$.
\end{definition}

\MaxThreeDMThree is a standard APX-hard source: Kann~\cite{Kann1991} proved bounded Maximum Three-Dimensional Matching MAX SNP-complete, and later explicit results establish approximation hardness even when every element has only two occurrences \cite{ChlebikChlebikova2006}.

\begin{definition}[Class-symmetric \ThreeDM{} (\SthreeDM); triangle packing with a common graph]\label{def:cs3dm}
Let $S$ be a finite set and let $\mathcal{H}$ be a set of three-element subsets of $S$. The \ThreeDM instance $\mathcal{H}^{(3)}$ has as its classes three labeled copies $S^X,S^Y,S^Z$ of $S$, and $(a^X,b^Y,c^Z)$ is a triple of $\mathcal{H}^{(3)}$ exactly when $\{a,b,c\}\in\mathcal{H}$. A \ThreeDM instance of this form is \emph{class-symmetric}. Symmetric Three-Dimensional Matching (\SthreeDM) is \ThreeDM restricted to class-symmetric instances, and \MaxSthreeDM is its maximization version, which asks for the maximum number of pairwise disjoint triples of $\mathcal{H}^{(3)}$. For a simple graph $G$, the tripartite graph $G^{(3)}$ has three labeled copies of $V(G)$ as its classes, and two vertices in different copies are adjacent exactly when their originals are adjacent in $G$.
\end{definition}

\leavevmode{}These are the class-symmetric instances of \ThreeDM and of tripartite triangle packing. The triple set of $\mathcal{H}^{(3)}$ is invariant under permutations of the coordinates, and one compatibility graph governs all pairs of classes of $G^{(3)}$, as in team or platoon formation with a single pairwise compatibility relation. The triangles of $G^{(3)}$ are the triples of $\mathcal{H}^{(3)}$ for the set $\mathcal{H}$ of triangles of $G$. By Lemma~\ref{lem:partial-recoloring}(b), $\mathcal{H}^{(3)}$ has a perfect matching exactly when edges of $\mathcal{H}$, with repetitions allowed, can cover every element exactly three times. \ThreeDM is NP-complete \cite{Karp1972}, and its bounded maximization version is MAX SNP-complete \cite{Kann1991}. Vertex-disjoint triangle packing is NP-complete \cite{GareyJohnson1979}, polynomially solvable in graphs of maximum degree three, and APX-hard in graphs of maximum degree four \cite{CapraraRizzi2002}. The local-search ratios for $3$-set packing \cite{HurkensSchrijver1989,Cygan2013} apply to both problems. We are not aware of earlier results for the class-symmetric versions.

\section{Main Results}\label{sec:problem}

\leavevmode{}This section introduces the encoding and hardness concepts that we need (Section~\ref{subsec:apx-notions}) and states the main results of this paper (Sections~\ref{subsec:main-results}--\ref{subsec:res-models}). Sections~\ref{subsec:main-results}--\ref{subsec:impact-graph} treat the five problems one at a time, and Section~\ref{subsec:res-models} treats the other problems of Section~\ref{subsec:impact-models}. The proofs are given in Sections~\ref{sec:exact}--\ref{sec:lred} and the appendices.

\subsection{Encodings and Hardness Notions}\label{subsec:apx-notions}

\begin{definition}[Unary encoding]\label{def:unary}
In the unary version of a numerical problem of this paper, every weight and the target are represented in unary. Item labels and delimiters use the usual polynomial-size binary or symbolic representation. A problem is \emph{unary NP-hard} if its unary-encoded restriction is NP-hard.
\end{definition}

Unary NP-hardness is equivalent to strong NP-hardness in the sense of Garey and Johnson~\cite{GareyJohnson1978}: hardness that persists when all numerical values are polynomially bounded in the combinatorial input size.

\begin{definition}[Perfect-completeness gap]\label{def:perfect-gap}
Let $\Pi$ be a maximization problem and let $N(I)$ be a polynomial-time computable upper bound on the optimum. A \emph{perfect-completeness gap} of width $\varepsilon>0$ is an NP-hard promise distinction between $\OPT_\Pi(I)=N(I)$ and $\OPT_\Pi(I)\le(1-\varepsilon)N(I)$.
\end{definition}

Such a gap immediately excludes a PTAS; the substantive work is to establish a constant width. If a maximization instance has a natural perfect upper bound $B$ and a feasible solution has value $B-d$, we call $d$ the \emph{defect} of the solution.
\begin{definition}[L-reduction; \cite{PapadimitriouYannakakis1991}]\label{def:lred}
Let $A$ and $B$ be maximization problems. For an instance $I$ of either problem, let $\val(\cdot)$ denote the objective value of a feasible solution and $\OPT(I)$ the optimal value, with subscripts indicating the problem. An \emph{L-reduction} from $A$ to $B$ consists of two polynomial-time computable maps and constants $\alpha,\beta>0$: an instance map $f$ that sends every instance $I$ of $A$ to an instance $f(I)$ of $B$, and a solution map $g$ that sends every pair $(I,Y)$, where $Y$ is a feasible solution of $f(I)$, to a feasible solution $g(I,Y)$ of $I$, such that
\begin{align}
  \OPT_B(f(I))&\le \alpha\,\OPT_A(I),\label{eq:lred1}\\
  \OPT_A(I)-\val_A(g(I,Y))&\le \beta\bigl(\OPT_B(f(I))-\val_B(Y)\bigr).\label{eq:lred2}
\end{align}
For maximization problems, all displayed differences are nonnegative, so absolute values are unnecessary.
\end{definition}

The second inequality is what distinguishes an L-reduction from a mere perfect-completeness gap: errors are measured from the actual destination optimum, so a zero destination error forces a zero decoded source error. Finally, \APX denotes the class of NP optimization problems admitting a polynomial-time constant-factor approximation algorithm. Throughout this paper, APX-hardness and APX-completeness are with respect to PTAS-reductions: APX-hardness means that every problem in \APX PTAS-reduces to the problem, and APX-completeness additionally requires membership in \APX. A MAX SNP-complete source under L-reductions is APX-hard under PTAS-reductions \cite{AusielloEtAl1999}. Thus our explicit L-reduction from \MaxThreeDMThree establishes MAX SNP-hardness under L-reductions and, by composition of PTAS-reductions, APX-hardness under the convention just specified. Section~\ref{subsec:apx28-reduction-convention} shows that this convention cannot be strengthened to L-reductions unless $\mathrm{P}=\mathrm{NP}$.

\subsection{Symmetric Numerical Three-Dimensional Matching}\label{subsec:main-results}

\begin{theorem}[Strong NP-completeness]\label{thm:main-exact}
\SNthreeDM is NP-complete when all numerical data are encoded in unary. Consequently, Numerical Three-Dimensional Matching remains strongly NP-complete when its three classes have identical weight multisets.
\end{theorem}

\leavevmode{}Theorem~\ref{thm:main-exact} answers the open problem that we posed in~\cite{ChenHallVehicle2026} and confirms our conjecture there that \SNthreeDM is strongly NP-hard. It is proved in Section~\ref{sec:exact} and Appendix~\ref{app:exact}.

Theorem~\ref{thm:main-exact} remains true when the common class is a set, that is, when its weights are pairwise distinct. Hulett, Will, and Woeginger~\cite[Corollary~8]{HulettWillWoeginger2008} proved that Numerical Matching with Target Sums remains strongly NP-hard when all $3n$ numbers are distinct. In Appendix~\ref{app:exact-main} we derive from their result that \NthreeDM remains strongly NP-complete when all $3n$ numbers are distinct, and we show that our reduction maps such an instance to an instance of \SNthreeDM whose common class has pairwise distinct weights. By contrast, for RN3DM the corresponding question, whether the problem remains strongly NP-complete when its free class consists of distinct numbers, is open \cite{KanellopoulosEtAl2026b}. At the other extreme, \SNthreeDM is polynomially solvable when the number of distinct weights is bounded \cite[Theorem~4]{Haus2015}.

\begin{theorem}[Unary perfect-completeness gap for \MaxSNthreeDM]\label{thm:main-gap}
There exists a constant $\varepsilon_{\mathrm{SN}}>0$ such that the following promise problem is NP-hard. The input is a \MaxSNthreeDM instance with $M$ items in each of its three disjoint labeled classes, identical weight multisets in the three classes, positive integer weights, and one positive integer target. Distinguish between
\begin{align*}
  \textnormal{(YES)}&\qquad \OPT_{\mathrm{SN}}=M,\\
  \textnormal{(NO)}&\qquad \OPT_{\mathrm{SN}}\le(1-\varepsilon_{\mathrm{SN}})M.
\end{align*}
The hardness holds when every numerical value is bounded by a polynomial in the combinatorial input size and hence when all numerical data are encoded in unary.
\end{theorem}

\begin{corollary}[Fixed-ratio inapproximability]\label{cor:no-ptas}
Unless $\mathrm{P}=\mathrm{NP}$, \MaxSNthreeDM has no polynomial-time approximation scheme. In particular, there is a constant $\rho>1$ for which no polynomial-time $\rho$-approximation exists unless $\mathrm{P}=\mathrm{NP}$.
\end{corollary}

\begin{proposition}[Membership in \APX]\label{prop:apx-membership}
Every maximal collection of pairwise item-disjoint target-sum class-transversal triples is a $3$-approximation for \MaxSNthreeDM and can be computed in polynomial time. Hence \MaxSNthreeDM belongs to \APX.
\end{proposition}

Theorem~\ref{thm:main-gap} and Proposition~\ref{prop:apx-membership} are proved in Section~\ref{sec:gap} and Appendix~\ref{app:gap}. The constant $\varepsilon_{\mathrm{SN}}$ obtained there is $\gamma/624$, where $\gamma$ is the width of Petrank's gap for bounded three-dimensional matching; the constant is intentionally coarse, and only its positivity is needed.

\begin{theorem}[Standard L-reduction]\label{thm:main-lred}
There is an L-reduction from \MaxThreeDMThree to unary \MaxSNthreeDM with $\alpha=764$ and $\beta=1$. Consequently, \MaxSNthreeDM is MAX SNP-hard under L-reductions and APX-hard under PTAS-reductions. Together with its polynomial-time $3$-approximation, this establishes APX-completeness under PTAS-reductions.
\end{theorem}

Because \MaxThreeDMThree has no PTAS unless $\mathrm{P}=\mathrm{NP}$ \cite{Kann1991,ChlebikChlebikova2006}, Theorem~\ref{thm:main-lred} also excludes a PTAS: by \eqref{eq:lred1}--\eqref{eq:lred2}, a $(1-\delta)$-approximate symmetric solution decodes to a $(1-764\delta)$-approximate source solution.

\begin{remark}[Relationship between Theorems~\ref{thm:main-gap} and~\ref{thm:main-lred}]\label{rem:gap-vs-lred}

\leavevmode{}The two approximation results are not nested. Theorem~\ref{thm:main-gap} is a direct perfect-completeness gap on the grouped instances of the symmetric construction, but it does not control the error from the actual optimum that \eqref{eq:lred2} requires. In a grouped instance, one missing filler can release capacity in several roles at once. Theorem~\ref{thm:main-lred} gives the required control on the separated instances of Section~\ref{sec:lred}, where each group can be charged at most once, through an exact optimum identity and a solution-by-solution decoder.

\end{remark}

\begin{proposition}[Distinct occurrences]\label{prop:impact-window}
Theorems~\ref{thm:main-exact}--\ref{thm:main-lred} remain true when no triple may contain two labeled copies of the same occurrence.
\end{proposition}

In job rotation, this is the requirement that no worker performs the same job twice.

\subsection{Numerical Matching with \texorpdfstring{$k$}{k} Identical Classes}\label{subsec:impact-arity}

\begin{theorem}[Identical classes at higher arity]\label{th:arity}
For every fixed $k\in\{2^a:a\ge2\}\cup\{3\cdot2^a:a\ge1\}$, numerical $k$-dimensional matching with $k$ identical labeled classes is strongly NP-complete, even when the target is the forced average.
\end{theorem}

Together with Theorem~\ref{thm:main-exact}, Theorem~\ref{th:arity} covers the arities $k\in\mathcal{K}=\{3,4,6,8,12,16,\ldots\}$; the case $k=2$ is polynomially solvable \cite{Hsu1984} (Section~\ref{subsec:further}), and the arities $k\ge5$ outside $\mathcal{K}$ remain open.

\begin{proposition}[Membership in \APX for $k$ classes]\label{prop:k-approx}
For every fixed $k\ge3$, every maximal collection of pairwise item-disjoint class-transversal $k$-tuples of target weight is a $k$-approximation for \MaxNkDM and can be computed in polynomial time. Hence \MaxNkDM and \MaxSNkDM belong to \APX{}.
\end{proposition}

\subsection{Job Rotation Scheduling}\label{subsec:res-jobrot}

\begin{theorem}[Job rotation with time-invariant risks]\label{thm:jobrot}
Let $\mathcal{K}=\{3\}\cup\{2^a:a\ge2\}\cup\{3\cdot2^a:a\ge1\}$.
\begin{itemize}
\item[\textnormal{(a)}] For every fixed number of periods $T\in\mathcal{K}$, job rotation scheduling with time-invariant risks is strongly NP-hard: it is strongly NP-complete to decide whether the maximum cumulative risk of a worker can equal the lower bound $T\sum_je_j/n$. For $T=3$ this remains true when no worker may perform the same job twice.
\item[\textnormal{(b)}] Consequently, for every fixed $T\in\mathcal{K}$, the problem has no FPTAS unless $\mathrm{P}=\mathrm{NP}$. The same holds for \MinMaxSNkDM with $k\in\mathcal{K}$ and for the problem of maximizing the minimum cumulative risk.
\item[\textnormal{(c)}] Job rotation scheduling with time-varying risks, and hence also with time-invariant risks, has an EPTAS \cite{GrageJansenKlein2019}, even when $T$ is part of the input.
\end{itemize}
\end{theorem}

\leavevmode{}Part (a) proves the conjecture of Kovalev, Chalamon, and Collignon~\cite{KovalevChalamonCollignon2021} that the problem is strongly NP-hard, and it does so with three periods. Because two periods are solved by sorting \cite{Hsu1984}, three is the smallest number of periods for which the problem is hard. Part (b) follows from part (a). Part (c) follows from the EPTAS of Grage, Jansen, and Klein~\cite{GrageJansenKlein2019} for scheduling with bag constraints, through our observation in Section~\ref{subsec:prob-bags} that job rotation is a special case of that problem. Part (c) concerns the problem of Definition~\ref{def:jobrot}; we do not claim an EPTAS under the additional requirement in part (a) that no worker performs the same job twice. Together, parts (b) and (c) settle the approximability of the min--max objective for $T\in\mathcal{K}$: an EPTAS exists, and no FPTAS exists unless $\mathrm{P}=\mathrm{NP}$.

\subsection{Scheduling with Bag Constraints}\label{subsec:res-bags}

By Section~\ref{subsec:prob-bags}, Theorem~\ref{thm:jobrot} has the following consequence.

\begin{corollary}[Identical bags]\label{cor:bags}
For every $b\in\mathcal{K}$, makespan scheduling with bag constraints is strongly NP-hard even when the instance consists of $b$ identical bags of $m$ jobs each, where $m$ is the number of machines. Hence, unless $\mathrm{P}=\mathrm{NP}$, the EPTAS of \cite{GrageJansenKlein2019} cannot be improved to an FPTAS even for three identical bags.
\end{corollary}

\subsection{Three-Dimensional Matching and Triangle Packing}\label{subsec:impact-graph}

Every triangle of a graph $G^{(3)}$ of Definition~\ref{def:cs3dm} has one vertex in each copy of $V(G)$; we call such triangles \emph{transversal}.

\begin{theorem}[Common-adjacency triangle packing]\label{th:graph}
Deciding whether $G^{(3)}$ has $|V(G)|$ vertex-disjoint transversal triangles is NP-complete, even when $G$ has maximum degree at most eight. Moreover, for some constant $\varepsilon_G>0$, it is NP-hard to distinguish such graphs for which $G^{(3)}$ has $|V(G)|$ disjoint transversal triangles from those for which it has at most $(1-\varepsilon_G)|V(G)|$; hence the maximization problem has no PTAS unless $\mathrm{P}=\mathrm{NP}$.
\end{theorem}

\begin{corollary}[\SthreeDM]\label{cor:cs3dm}
\SthreeDM is NP-complete, even when every element of $S$ lies in at most four edges of $\mathcal{H}$, and \MaxSthreeDM has no PTAS unless $\mathrm{P}=\mathrm{NP}$.
\end{corollary}

\begin{theorem}[APX-completeness for \SthreeDM and triangle packing]\label{thm:graph-apx}
\textnormal{(a)} There is an L-reduction from \MaxThreeDMThree to \MaxSthreeDM with $\alpha=253$ and $\beta=1$, whose images $\mathcal{H}^{(3)}$ have every element of $S$ in at most four edges of $\mathcal{H}$. \textnormal{(b)} There is an L-reduction from \MaxThreeDMThree to maximum triangle packing in graphs $G^{(3)}$ with $\alpha=1429$ and $\beta=1$, whose images have maximum degree of $G$ at most eight. Consequently, both problems are MAX SNP-hard under L-reductions and, since every maximal collection of disjoint triples or triangles is a $3$-approximation, APX-complete under PTAS-reductions.
\end{theorem}

\subsection{Results for the Other Problems}\label{subsec:res-models}

Some of the results in the previous subsections also apply to the remaining problems of Section~\ref{subsec:impact-models}, namely repeated matching, risk aggregation, and selective assembly.

\paragraph{Repeated matching}
\leavevmode{}In repeated matching \cite{CaragiannisNarang2024} with identical valuations that do not change over the rounds, overall envy-freeness means equal cumulative values. By Theorem~\ref{thm:main-exact}, deciding whether an envy-free repeated matching with three rounds exists is therefore strongly NP-complete, although envy-freeness up to one item is attainable in polynomial time \cite{CaragiannisNarang2024}.

\paragraph{Risk aggregation and selective assembly}
\leavevmode{}With three business units and a common loss catalogue, a scenario table with zero aggregate variance is a solution of \SNthreeDM. For $k\in\mathcal{K}$ units, Theorem~\ref{th:arity} applies. In both cases, deciding whether such a table exists is strongly NP-complete. The hardness concerns finite scenario tables: complete mixability \cite{WangWang2016} is a fractional relaxation, which can hold when no such table exists (Appendix~\ref{app:models}). For three lots balanced to the same grade counts, exact-height selective assembly is \SNthreeDM, and maximizing the number of conforming stacks is \MaxSNthreeDM \cite{MeaseNairSudjianto2004}. Equal grade counts alone do not guarantee feasibility (Appendix~\ref{app:models}).

\section{NP-Completeness Proofs}\label{sec:exact}

In this section we prove our NP-completeness results. Section~\ref{subsec:common} describes the structure shared by all reductions, Sections~\ref{subsec:exact-overview}--\ref{subsec:exact-size} carry it out for \SNthreeDM, Sections~\ref{subsec:transfer}--\ref{subsec:np-graph} extend it to the other problems, Section~\ref{subsec:sym3part} derives consequences for unlabeled problems, and Section~\ref{subsec:further} records tractable boundary cases. All proofs are in Appendices~\ref{app:exact} and~\ref{app:sym3part}.

\subsection{Common Structure of the Reductions}\label{subsec:common}

An ordinary reduction to a three-class problem lets the three destination classes play the three roles of the source, for instance the classes $A,B,C$ of \NthreeDM. A class-symmetric destination cannot do this, because its classes are indistinguishable. All our reductions resolve this difficulty, \emph{role recovery}, in five steps.
\begin{enumerate}
\item[\textnormal{(S1)}] \emph{Forget the classes.} By class symmetry, a solution is the same object as a multiset of admissible tuples on \emph{one} base set in which every item has degree $k$. Such a degree-$k$ system lifts back to a labeled solution by a proper $k$-edge-coloring of a bipartite multigraph (Lemma~\ref{lem:copy-forgetting} for $k=3$, Proposition~\ref{prop:transfer} in general). This is the only step that uses class symmetry, and it also relates the labeled problems to their unlabeled forms.
\item[\textnormal{(S2)}] \emph{Internalize the roles.} The base set contains \emph{ports}, which carry the source data, with one port role for each source class, and \emph{private items}. A role filter admits one \emph{main} pattern, which reproduces a source tuple from ports of different roles, and a fixed list of \emph{filler} patterns.
\item[\textnormal{(S3)}] \emph{Enforce locality.} The private items of a filler must come from one source group. In the numerical problems, two coordinates proportional to $i$ and $i^2$ force this (Lemma~\ref{lem:two-moments}); in the combinatorial problems, locality is built into the hypergraph.
\item[\textnormal{(S4)}] \emph{Lock the degrees.} The degree equations of the private items have a unique solution, which consumes all their incidences and all but a prescribed number of the incidences of every port. The remaining port incidences can be used only by main tuples, and these recover a source solution.
\item[\textnormal{(S5)}] \emph{Encode.} In the numerical problems, a no-carry mixed-radix encoding (Lemma~\ref{lem:no-carry}) turns the coordinates into polynomially bounded positive integers, so that the hardness is strong.
\end{enumerate}
Each extension changes one component. Numerical matching with $k$ identical classes adds a degree-doubling gadget whose fillers are the vertices of a graph with an odd cycle. Job rotation and bag constraints need no new gadget. For \ThreeDM and triangle packing, the filler patterns become hyperedges, steps (S3) and (S5) are not needed, and a prism gadget turns hyperedges into triangles. Our approximation results in Sections~\ref{sec:gap} and~\ref{sec:lred} add a sixth step, \emph{stability}: the degree equations of (S4) become inequalities with explicit deficits, so that a nearly perfect destination solution decodes to a nearly perfect source solution.

\subsection{\SNthreeDM: Overview of the Reduction}\label{subsec:exact-overview}

Sections~\ref{subsec:exact-overview}--\ref{subsec:exact-size} prove Theorem~\ref{thm:main-exact}. We reduce from unary \NthreeDM, which is NP-complete by the strong NP-completeness of the classical problem \cite{GareyJohnson1979}. The proofs are in Appendix~\ref{app:exact}, and Appendix~\ref{app:examples-exact} presents two fully worked source-to-output instances of the reduction.

Let the source classes be represented by the occurrence multisets $A=\mset{a_1,\ldots,a_n}$, $B=\mset{b_1,\ldots,b_n}$, and $C=\mset{c_1,\ldots,c_n}$, with common target $t$. An arbitrary source \NthreeDM instance need not have identical weight classes, and no such assumption is made. The reduction does not identify the source classes $A,B,C$ with the three output classes. Instead, the three source roles are represented internally by port types $P_1,P_2,P_3$ in one common occurrence set $S$, and the output consists of three labeled copies of that entire set. Consequently, the output classes have identical weight multisets, while the role and source coordinates retain the asymmetry of the original data.

\begin{figure}[t]

\centering
\resizebox{\linewidth}{!}{%
\begin{tikzpicture}[
  box/.style={draw,rounded corners,align=center,minimum height=1.05cm,text width=2.15cm,fill=black!3},
  note/.style={draw,rounded corners,align=center,minimum height=.9cm,text width=2.55cm,fill=gray!5},
  arr/.style={-{Latex[length=2.3mm]},thick},
  node distance=6mm,
  font=\small
]
\node[box] (src) {Unary source\\\NthreeDM\\$A,B,C;t$};
\node[box,right=of src] (groups) {For each $i$:\\3 ports $+$\\10 private items};
\node[box,right=of groups] (common) {Common set $S$\\$|S|=13n$};
\node[box,right=of common] (copies) {Labeled copies\\$S^X,S^Y,S^Z$};
\node[box,right=of copies] (out) {Symmetric \NthreeDM\\target $K^\star$};
\node[note,below=8mm of groups] (coords) {role $\mid$ source\\group $\mid$ group-square};
\node[note,below=8mm of out] (factor) {3-regular target-sum\\triple system};
\draw[arr] (src) -- (groups);
\draw[arr] (groups) -- (common);
\draw[arr] (common) -- (copies);
\draw[arr] (copies) -- (out);
\draw[arr] (groups) -- node[right,font=\scriptsize]{four coordinates} (coords);
\draw[<->,thick] (out) -- node[left,align=right,font=\scriptsize]{forget/recolor\\class incidences} (factor);
\end{tikzpicture}}
\caption{Architecture of the reduction.  \label{fig:exact-overview} The lower-right box is an unlabeled view of a solution, not a second instance: forgetting the copy labels gives a degree-three triple system, and edge coloring restores them (Lemma~\ref{lem:copy-forgetting}).}
\end{figure}
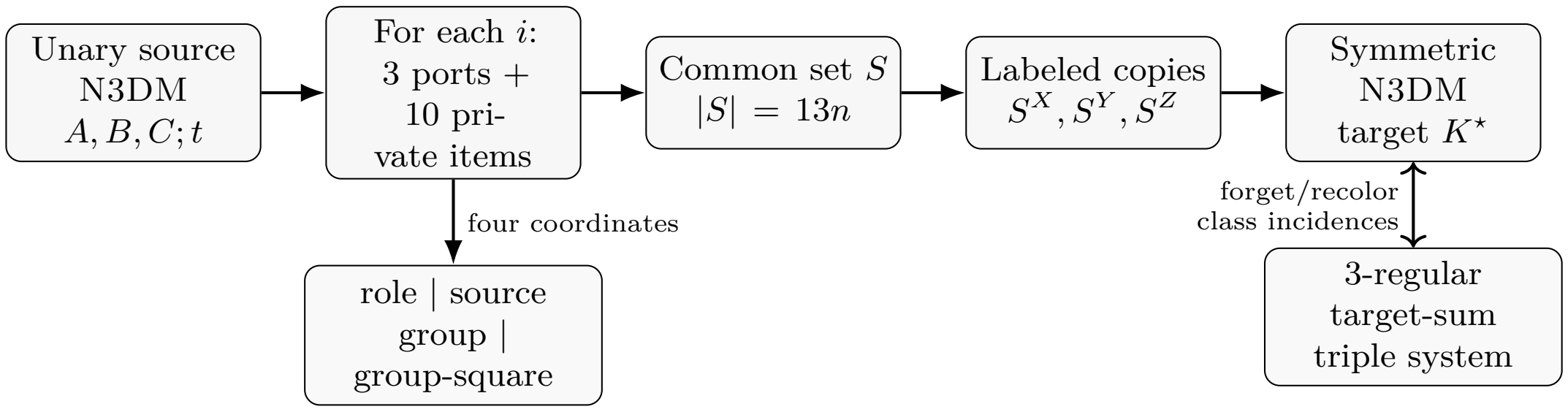

For each source index $i$, the reduction creates a group of three \emph{ports} $P_{1,i},P_{2,i},P_{3,i}$, which carry $a_i,b_i,c_i$, and ten \emph{private items} $Q_{1,i},\ldots,Q_{10,i}$. Only ports can enter a \emph{main} triple $(P_{1,i},P_{2,j},P_{3,k})$, which reproduces a source equation $a_i+b_j+c_k=t$; private items occur only in the local \emph{filler} triples of their group, where they regulate how many of the three incidences of each port are used locally. All $13n$ occurrences form one common set $S$, and the output classes are three labeled copies of $S$. Each occurrence carries a four-dimensional weight: a \emph{role} coordinate admits only the main pattern and nine filler patterns, a \emph{source} coordinate makes a main triple encode $a_i+b_j+c_k=t$, and two \emph{group} coordinates, proportional to $i$ and $i^2$, force the private items of every filler to come from one group. In every feasible solution, the fillers use all incidences of the private items and, for each source value, two of the three incidences of the ports carrying that value. The remaining port incidences belong to main triples, which recover a source matching (Appendix~\ref{app:exact-reverse}). A mixed-radix encoding finally replaces the vector weights by positive integers. Figure~\ref{fig:exact-overview} summarizes this architecture.

The following lemma explains why a degree-three triple system is the correct intermediate object; it is proved in Appendix~\ref{app:exact-forgetting}, where a small worked example of the recoloring procedure is also given.

\begin{lemma}[Copy-forgetting and recoloring]\label{lem:copy-forgetting}
Let $S$ be a finite occurrence set with weight function $q:S\to\NN_{>0}$, and let $K\in\NN_{>0}$. Form a symmetric \NthreeDM instance from three labeled copies $S^X,S^Y,S^Z$, assigning all three copies of $s$ the weight $q(s)$ and using target $K$. This instance is feasible if and only if there is a finite multiset $\mathcal{H}$ of three-incidence hyperedges on $S$ such that
\begin{enumerate}
  \item[(a)] every hyperedge has total $q$-weight $K$; and
  \item[(b)] every occurrence $s\in S$ has incidence degree $\degH(s)=3$, where $\degH(s)$ is the number of times $s$ shows up across all the hyperedges of $\mathcal{H}$, counting every appearance separately, including when $s$ shows up more than once in the same hyperedge.
\end{enumerate}
Parallel hyperedges, and repeated incidences within a hyperedge, are permitted in this intermediate representation.
\end{lemma}

\subsection{The Constructed Instance}\label{subsec:exact-construction}

Let $I=(A,B,C,t)$ be a unary \NthreeDM instance, where $A=\mset{a_1,\ldots,a_n}$, $B=\mset{b_1,\ldots,b_n}$, and $C=\mset{c_1,\ldots,c_n}$ consist of positive integer occurrences; repeated values are allowed. For each $i\in[n]=\{1,\ldots,n\}$, define
\begin{equation}\label{eq:common-set}
 S_i=\{P_{1,i},P_{2,i},P_{3,i},Q_{1,i},\ldots,Q_{10,i}\},
 \qquad
 S=\biguplus_{i=1}^n S_i.
\end{equation}
The occurrences $P_{1,i},P_{2,i},P_{3,i}$ are the ports representing $a_i,b_i,c_i$, respectively, and the $Q$-occurrences are private filler items. The output classes are $X^\star=S^X$, $Y^\star=S^Y$, and $Z^\star=S^Z$, three disjoint labeled copies of $S$; they therefore have identical weight multisets by construction.

\subsubsection{Vector weights}
Let the set of roles be $\mathcal{R}=\{P_1,P_2,P_3,Q_1,\ldots,Q_{10}\}$. For each role $R\in\mathcal{R}$, fix a role code $\rho_R$ and a group coefficient $h_R$; the source-coordinate expression $\eta_{R,i}$ depends on the source values at index $i$. All data are given in Table~\ref{tab:role-data}. For an occurrence $R_i\in S_i$, define its four-dimensional integer weight and the vector target by
\begin{equation}\label{eq:vector-weight}
  \omegavec(R_i)=\bigl(\rho_R,\;\eta_{R,i},\;h_R i,\;h_R i^2\bigr),
  \qquad
  \Kvec=(300,\,3t,\,0,\,0).
\end{equation}
The four coordinates are called the \emph{role}, \emph{source}, \emph{group}, and \emph{group-square} coordinates. These vectors are an intermediate bookkeeping device: the actual integer weight of each occurrence is a weighted sum of the components of $\omegavec(R_i)$, with the weights being powers of a base $L$ defined below, and the actual target is the same weighted sum of the components of $\Kvec$.

\begin{table}[t]
\caption{Role data for the vector construction.\label{tab:role-data}}
\centering
\small
\begin{tabular}{@{}c r r l@{\qquad\qquad}c r r l@{}}
\toprule
Role $R$ & $\rho_R$ & $h_R$ & $\eta_{R,i}$ & Role $R$ & $\rho_R$ & $h_R$ & $\eta_{R,i}$ \\
\midrule
$P_1$    & 31  & 0  & $3a_i$ & $Q_5$    & 23  & 2  & $a_i-2b_i-2c_i$ \\
$P_2$    & 8   & 0  & $3b_i$ & $Q_6$    & 16  & $-2$ & $3t-a_i+2b_i-c_i$ \\
$P_3$    & 261 & 0  & $3c_i$ & $Q_7$    & 27  & 1  & $2a_i-b_i-c_i$ \\
$Q_1$    & 184 & 2  & $-3b_i$ & $Q_8$    & 89  & $-3$ & $3t-2a_i+4b_i+c_i$ \\
$Q_2$    & 85  & $-2$ & $3t-3a_i+3b_i$ & $Q_9$    & 188 & 1  & $a_i-2b_i+c_i$ \\
$Q_3$    & 177 & $-2$ & $3t-2a_i+b_i+c_i$ & $Q_{10}$ & 96  & 1  & $0$ \\
$Q_4$    & 115 & 2  & $2a_i-4b_i-c_i$ & & & & \\
\bottomrule
\end{tabular}
\end{table}

\leavevmode{} The role code $\rho_R$ is a type label that does not depend on the input. Through the first-coordinate target $300$, it decides which combinations of ports and private items can form a target-sum triple. The source expression $\eta_{R,i}$ carries the input values, and the expressions of the private items are chosen so that their terms cancel in every intended filler pattern. The coefficient $h_R$ marks the group of a private item. It is zero for the ports, because a main triple must be able to combine ports from three different groups. For example, the rows for $P_1,Q_1,Q_2$ work together: their role codes add to $31+184+85=300$, their source expressions add to $3t$, and their group coefficients add to $0+2-2=0$. 

\subsubsection{Permitted role patterns}
The intended role patterns are
\begin{equation}\label{eq:role-patterns}
\begin{aligned}
 F_0&=(P_1,P_2,P_3),\\
 F_1&=(P_1,Q_1,Q_2), & F_2&=(P_2,Q_3,Q_4), & F_3&=(P_3,Q_5,Q_6),\\
 F_4&=(Q_1,Q_7,Q_8), & F_5&=(Q_2,Q_7,Q_9), & F_6&=(Q_3,Q_7,Q_{10}),\\
 F_7&=(Q_4,Q_8,Q_{10}), & F_8&=(Q_5,Q_8,Q_9), & F_9&=(Q_6,Q_9,Q_{10}).
\end{aligned}
\end{equation}
We write $F_r(\cdot,\cdot,\cdot)$ for the occurrence triple obtained by assigning the listed group index to each of its three roles. A \emph{local} filler triple takes all three roles from one group, so it is written $F_r(i,i,i)$ for $r\ge1$; a \emph{main} occurrence triple may use three different indices and is written $F_0(i,j,k)=(P_{1,i},P_{2,j},P_{3,k})$.

\begin{lemma}[Role filter]\label{lem:role-filter}
An unordered multiset of three roles has role-code sum $300$ if and only if it is one of $F_0,F_1,\ldots,F_9$.
\end{lemma}

The proof, in Appendix~\ref{app:exact-role-filter}, is a finite complementary-pair certificate: for each possible first role it lists every role pair that completes it to $300$, yielding exactly the ten patterns in \eqref{eq:role-patterns} and no others.

\subsubsection{Target identities}
A \emph{target identity} is an algebraic equality showing that the coordinates of an intended filler pattern add to the target for every permissible choice of the source data. It is built into the formulas in Table~\ref{tab:role-data} and is not an additional condition on the source instance. For a local filler triple, the role and source coordinates must equal $300$ and $3t$, while the group and group-square coordinates must equal zero. For example,
\begin{align*}
 \eta_{P_1,i}+\eta_{Q_1,i}+\eta_{Q_2,i}
 &=3a_i-3b_i+(3t-3a_i+3b_i)=3t,\\
 \eta_{Q_1,i}+\eta_{Q_7,i}+\eta_{Q_8,i}
 &=-3b_i+(2a_i-b_i-c_i)+(3t-2a_i+4b_i+c_i)=3t.
\end{align*}
The remaining source-coordinate identities, together with the group coefficients, are summarized in Table~\ref{tab:pattern-identities} in Appendix~\ref{app:exact-encoding}; since all occurrences in $F_r(i,i,i)$ have the same index $i$, a zero sum of the $h_R$ coefficients makes both group coordinates vanish. The table verifies that every intended filler pattern succeeds; Lemma~\ref{lem:role-filter} supplies the converse by showing that only these nine filler patterns and the one main pattern have role-code sum $300$. In this way the four coordinates divide the work: role codes select the pattern, source expressions check its numerical meaning, and group data enforce locality. For a main triple, the port coefficients $h_{P_1},h_{P_2},h_{P_3}$ are all zero, and therefore
\begin{equation}\label{eq:main-equivalence}
 \omegavec(P_{1,i})+\omegavec(P_{2,j})+\omegavec(P_{3,k})=\Kvec
 \quad\Longleftrightarrow\quad
 a_i+b_j+c_k=t.
\end{equation}

\subsubsection{Encoding the vector weights by positive integers}\label{subsubsec:encoding}
Some coordinates in \eqref{eq:vector-weight} are negative. We shift the source, group, and group-square coordinates by constants $D_1,D_2,D_3$ that make all of them nonnegative, choose an integer base $L$ that exceeds every shifted target digit and every sum of three shifted item digits, and define
\begin{align*}
 W(R_i)&=\rho_R+(\eta_{R,i}+D_1)L+(h_Ri+D_2)L^2+(h_Ri^2+D_3)L^3,\\
 K^\star&=300+(3t+3D_1)L+3D_2L^2+3D_3L^3 .
\end{align*}
Every $W(u)$ is positive, and the output $I^\star=(X^\star,Y^\star,Z^\star,W,K^\star)$ has the same weight multiset in every class. The precise choice of the shifts and the base is given in Appendix~\ref{app:exact-encoding}. Because no digit sum of three items reaches $L$, there is no carry, and the four coordinates can be compared independently:

\begin{lemma}[No-carry encoding]\label{lem:no-carry}
For any three occurrences $u,v,z\in S$,
\[
 W(u)+W(v)+W(z)=K^\star
 \quad\Longleftrightarrow\quad
 \omegavec(u)+\omegavec(v)+\omegavec(z)=\Kvec.
\]
\end{lemma}

\subsection{Correctness of the Reduction}\label{subsec:exact-correctness}

Correctness of the reduction is the equivalence stated in the next two lemmas. The forward direction is proved in Appendix~\ref{app:exact-forward}, where Figure~\ref{fig:degree-budget} shows its degree budget, and the longer reverse direction is proved in Appendix~\ref{app:exact-reverse}.

\begin{lemma}[Forward direction]\label{lem:exact-forward}
If the source instance $I$ has a feasible matching, then the constructed symmetric instance $I^\star$ is feasible.
\end{lemma}

\begin{lemma}[Reverse direction]\label{lem:exact-reverse}
If the constructed symmetric instance $I^\star$ is feasible, then the source instance $I$ has a feasible matching.
\end{lemma}

The proof of Lemma~\ref{lem:exact-reverse} proceeds in five steps, which we outline here because the same skeleton reappears in the quantitative arguments of Sections~\ref{sec:gap} and~\ref{sec:lred}. First, by Lemmas~\ref{lem:copy-forgetting} and~\ref{lem:no-carry}, a feasible symmetric matching yields a multiset $\mathcal{H}$ of vector-target triples on $S$ in which every occurrence has degree three, and by Lemma~\ref{lem:role-filter} every edge of $\mathcal{H}$ has one of the role patterns $F_0,\ldots,F_9$. Second, the group and group-square coordinates force the private items of every filler edge to come from one common group; the elementary two-moment argument is isolated in the following lemma.

\begin{lemma}[Two moments force a common group]\label{lem:two-moments}
Let $\alpha,\beta,\gamma$ be nonzero real numbers satisfying $\alpha+\beta+\gamma=0$, with two of them of one sign and the third of the opposite sign. If indices $i,j,k$ satisfy $\alpha i+\beta j+\gamma k=0$ and $\alpha i^2+\beta j^2+\gamma k^2=0$, then $i=j=k$.
\end{lemma}

Third, for each group $i$ and filler pattern $F_r$, let $x_{r,i}$ denote the number of $F_r$-edges of $\mathcal{H}$ all of whose private items lie in group $i$. These counts are not known in advance. There are ten private-degree balance equations, one per private item, each stating that the total number of filler edges containing $Q_{\ell,i}$ equals three. They admit the unique nonnegative integral solution
\begin{equation}\label{eq:forced-multiplicities}
 x_{1,i}=x_{2,i}=x_{3,i}=2,
 \qquad
 x_{4,i}=\cdots=x_{9,i}=1.
\end{equation}
This locking is purely combinatorial: no source value appears in it. Fourth, the source coordinate identifies the port values. An $F_1$-edge whose private items come from group $i$ has private source-coordinate sum $3t-3a_i$, so it meets the target if and only if its port $P_{1,j}$ satisfies $a_j=a_i$. This is an equality of \emph{values}, not of indices, and the same holds for $F_2$ and $F_3$. Fifth, a counting ledger per source value $\alpha$ shows that filler edges consume exactly $2r_A(\alpha)$ of the $3r_A(\alpha)$ available $P_1$-incidences of value $\alpha$, where $r_A(\alpha)$ is the number of groups with $A$-value $\alpha$. The remaining $r_A(\alpha)$ incidences feed main edges, so the main edges use the source multisets $A,B,C$ exactly once each at the common target and form a feasible source matching.

\subsection{Unary Size and Proof of Theorem~\ref{thm:main-exact}}\label{subsec:exact-size}

\begin{lemma}[Polynomial unary size]\label{lem:exact-size}
Let $U=\max(\{t\}\cup\{a_i,b_i,c_i:i\in[n]\})$. The shifts and base can be chosen with $D_r=O(U+n^2)$ and $L=O(U+n^2)$, every encoded item weight and the encoded target are $O((U+n^2)^4)$, and the unary length of $I^\star$ is $O(n(U+n^2)^4)$, polynomial in the unary length of $I$. All shifts, base choices, and encoded weights can be computed in polynomial time. 
\end{lemma}

The instance map is a fixed polynomial-time function: it uses the smallest admissible shifts, $D_r=\max\{0,-\min_u\omegavec_r(u)\}$, and the smallest base satisfying \eqref{eq:base-choice} in Appendix~\ref{app:exact-encoding}. No distinctness assumption on the source values is used: the reverse direction works with value multiplicities, so equal-valued occurrences may be exchanged without changing the recovered matching. The forward construction uses parallel hyperedges, but only in the intermediate triple system; recoloring assigns parallel edges different labeled copies, and Section~\ref{subsec:transfer} relates the labeled problem to its unlabeled form. If the source values are pairwise distinct within each class, the role, group, and source digits distinguish all occurrences in $S$. Appendix~\ref{app:exact-main} gives the digit argument and proves strong NP-completeness of \NthreeDM with all $3n$ weights distinct.

\subsection{Copies versus Classes: A Transfer Principle}\label{subsec:transfer}\label{sec:applications}

Step (S1) was used above for three classes and perfect solutions. The other problems need it for every number of classes and for partial solutions, and they need it as a statement about the problems themselves and not only about one construction.

Definition~\ref{def:sn3dm} keeps the three classes disjoint and labeled. Forgetting the labels turns an instance with $k$ identical classes into a single multiset in which every value appears $k$ times, and a solution into a partition of this multiset into $k$-element parts, which may use several copies of one value. Hardness of the labeled problem does not by itself settle the unlabeled problem, because forgetting the labels enlarges the set of feasible solutions. The next proposition shows that the two formulations are nevertheless interchangeable, in a cardinality-preserving way, for every number of classes. It is the copy-forgetting and recoloring machinery of Lemma~\ref{lem:partial-recoloring}, detached from any particular construction.

\begin{proposition}[Copies versus classes]\label{prop:transfer}
Let $\alpha_1,\ldots,\alpha_n$ be positive integers, let $B$ be a positive integer, and let $k\ge2$. Let $X_{(k)}$ be the multiset consisting of $k$ copies of each $\alpha_j$, and let $I^{(k)}$ be the $k$-class instance whose $k$ disjoint labeled classes each carry the multiset $\mset{\alpha_1,\ldots,\alpha_n}$, with target $B$. Then, for every $h\ge0$, the following are equivalent, and each kind of solution converts into the other in polynomial time:
\begin{itemize}
\item[(i)] $X_{(k)}$ contains $h$ pairwise disjoint $k$-element sub-multisets, each summing to $B$;
\item[(ii)] $I^{(k)}$ admits $h$ pairwise item-disjoint class-transversal $k$-tuples, each summing to $B$.
\end{itemize}
For $k=3$, statement (ii) concerns exactly the \SNthreeDM instance with common class multiset $\mset{\alpha_1,\ldots,\alpha_n}$ and target $B$.
\end{proposition}

The direction (i)$\Rightarrow$(ii) is the substantive one: it says that the additional freedom of the unlabeled problem, which may use several copies of one value in one tuple, does not increase the optimum. This equivalence is a consequence of the machinery of this paper, not an a priori triviality. It converts every hardness result for the labeled problem into one for its unlabeled counterpart, provided the labeled hard instances have the forced average target of the unlabeled problem. The proposition is used in two ways: as step (S1) for $k$ identical classes (Section~\ref{subsec:np-arity}), and to transfer our results to unlabeled problems (Section~\ref{subsec:sym3part}).

\subsection{More Identical Classes}\label{subsec:np-arity}

Theorem~\ref{th:arity} is proved in Appendix~\ref{app:impact-arity} by applying steps (S1)--(S5) to a family of source problems. For three labeled numerical classes with target $t$, let $\mathcal{D}_d$ ask for a \emph{degree-$d$ system}: a multiset of class-transversal target triples in which every occurrence lies in exactly $d$ triples. Thus $\mathcal{D}_1$ is \NthreeDM. When the class labels are forgotten, a partition of the $d$-fold replication of the weight multiset into target triples corresponds to an \emph{unlabeled} degree-$d$ system, whose triples need not be class-transversal. For arbitrary classes, such a system can exist when $\mathcal{D}_d$ has no solution. In our constructions, the role filters exclude this: after doubling, every target triple is class-transversal, and after tripling, every target triple is a filler or a main triple that reproduces a class-transversal triple of the source (Lemmas~\ref{lem:doubling}--\ref{lem:replication}). Two lemmas change the degree.

A \emph{doubling} lemma reduces $\mathcal{D}_d$ to $\mathcal{D}_{2d}$ while keeping three labeled classes. Its gadget has three ports and $21$ private occurrences per source group. The private occurrences correspond to the edges, and the fillers to the vertices, of a fixed connected graph $J$ on $15$ vertices that contains a triangle, and each port is attached to one filler. The degree equations of the private occurrences read $x_u+x_v=2d$ for every edge $uv$ of $J$, where $x_v$ is the multiplicity of the filler at $v$; the odd cycle forces $x_v=d$ on its vertices and connectivity forces it everywhere. This is the degree lock (S4), and it leaves $d$ of the $2d$ incidences of every port for main triples. A role tag, two group coordinates, and the no-carry encoding play the same parts as in the reduction for \SNthreeDM. A \emph{tripling} lemma is the reduction for \SNthreeDM itself, read at degree $3d$: its degree equations then force the filler multiplicities $(2d,2d,2d,d,\ldots,d)$.

Composing the two lemmas gives degree-$d$ systems, and hence Lemma~\ref{lem:replication}, for every $d=2^a$ and $d=3\cdot2^a$. For Theorem~\ref{th:arity}, each triple of a degree-$k$ system is padded with $k-3$ dummy entries of weight one, after a shift of the weights that forces every part of target sum to contain exactly three original entries; Proposition~\ref{prop:transfer} then returns from the $k$-fold replicated multiset to $k$ labeled identical classes. With our method, an arity outside $\mathcal{K}$, beginning with $k=5$, would need a gadget that multiplies the degree by another prime; we leave these arities open.

\subsection{Job Rotation and Scheduling with Bag Constraints}\label{subsec:np-jobrot}

Theorem~\ref{thm:jobrot}(a) and the first statement of Corollary~\ref{cor:bags} need no new construction. In an instance of \MinMaxSNkDM with common class $\mset{e_1,\ldots,e_n}$, every partition into class-transversal $k$-tuples has average tuple weight $k\sum_je_j/n$. Hence the min--max optimum equals this value exactly when all tuples have this weight, that is, when the \SNkDM instance with the forced average target is feasible. Theorem~\ref{thm:main-exact} for $k=3$ and Theorem~\ref{th:arity} for the other $k\in\mathcal{K}$ show that this question is strongly NP-complete. Read with periods as classes, this is job rotation with time-invariant risks; read with bags as classes, it is scheduling with $k$ identical bags of $m=n$ jobs on $m$ machines. The statement on repeated jobs follows from Proposition~\ref{prop:impact-window}. The details, and the proofs of parts (b) and (c) of Theorem~\ref{thm:jobrot}, are in Appendix~\ref{app:jobrot}.

\subsection{Three-Dimensional Matching and Triangle Packing}\label{subsec:np-graph}

The proof of Theorem~\ref{th:graph} (Appendix~\ref{app:impact-graph}) shows that role recovery does not depend on numbers. The source is a bounded \ThreeDM instance $H=(U,V,W;E)$ with parts of equal size. Step (S1) is Lemma~\ref{lem:partial-recoloring}, with edges of a hypergraph in place of target triples: a class-symmetric instance $\mathcal{H}^{(3)}$ has a perfect matching exactly when edges of $\mathcal{H}$ can cover every element three times. For step (S2), the vertices of $H$ are the ports, paired into groups $(u_i,v_i,w_i)$, and each group receives ten private vertices. The hypergraph consists of the edges of $H$, as main edges, and of the nine filler patterns $F_1,\ldots,F_9$ of \eqref{eq:role-patterns} in every group. Locality (S3) holds by construction, and the degree lock (S4) is the one of \SNthreeDM: the private vertices force the filler multiplicities $(2,2,2,1,\ldots,1)$, which leave one incidence at every port, so the main edges form a perfect matching of $H$. No encoding is needed. This proves Corollary~\ref{cor:cs3dm}. For triangle packing, every hyperedge is replaced by a six-vertex prism whose triangles are two private triangles and three port triangles; choosing the port triangles $x$ times and the private triangles $3-x$ times represents multiplicity $x$ of the hyperedge.

\subsection{Consequences for Unlabeled Problems}\label{subsec:sym3part}

Proposition~\ref{prop:transfer} also has consequences outside multidimensional matching. Forgetting the labels of an instance with $k$ identical classes gives a partition problem on a $k$-fold replicated multiset, and the proposition transfers hardness from the labeled problem to this unlabeled problem, provided that the hard labeled instances have the forced average target. We record the consequences for $k=3$, where the unlabeled problem, once the usual size window is imposed, is a restriction of 3-Partition.

In 3-Partition, problem SP15 of Garey and Johnson~\cite{GareyJohnson1979}, the input is a multiset of $3n$ positive integers with sum $nB$, each strictly between $B/4$ and $B/2$, and the question is whether the multiset can be partitioned into $n$ triples of sum $B$. The problem is strongly NP-complete \cite{GareyJohnson1978,GareyJohnson1979}, and it remains so when all $3n$ integers are distinct \cite{HulettWillWoeginger2008}. The unlabeled form of \SNthreeDM asks the same question for inputs that consist of three copies of each of $n$ numbers, without the size window; with the window, it is a restriction of 3-Partition.

\begin{definition}[Symmetric 3-Partition; \Symthreepart]\label{def:sym3part}
An instance is a multiset $A=\mset{\alpha_1,\ldots,\alpha_n}$ of $n\ge1$ positive integers for which $B=3\bigl(\sum_{j=1}^n\alpha_j\bigr)/n$ is an integer. Let $X$ be the multiset consisting of three copies of each $\alpha_j$. The question is whether $X$ can be partitioned into $n$ three-element sub-multisets $X_1,\ldots,X_n$ with $\sum(X_i)=B$ for every $i$; a sub-multiset may contain two or three copies of the same value. In the maximization version \MaxSymthreepart, a feasible solution is a collection of pairwise disjoint three-element sub-multisets of $X$, each summing to $B$, and the objective is to maximize their number.
\end{definition}

\Symthreepart is the unlabeled counterpart of \SNthreeDM. Its definition does not impose the size window of 3-Partition. With the window, it is the restriction of classical 3-Partition to inputs that consist of value triplicates, so the classical hardness result does not apply to it. It models the balanced placement of triple-replicated tasks in storage and computing systems that do not place two replicas of a block on one node \cite{GhemawatGobioffLeung2003,ShvachkoEtAl2010}. Part (d) of the following theorem shows that our results also hold with the size window $B/4<\alpha_j<B/2$. We are not aware of earlier work on 3-Partition restricted to inputs that consist of three copies of one multiset; the opposite restriction, to distinct numbers, is settled in \cite{HulettWillWoeginger2008}.

\begin{theorem}[Symmetric 3-Partition]\label{thm:sym3part}
\textnormal{(a)} \Symthreepart is strongly NP-complete. \textnormal{(b)} With the constant  $\varepsilon_{\mathrm{SN}}=\gamma/624$ of Theorem~\ref{thm:main-gap}, it is NP-hard to distinguish unary \MaxSymthreepart instances that admit a perfect partition into $U$ triples from instances in which every feasible solution has at most $(1-\varepsilon_{\mathrm{SN}})U$ triples; consequently, \MaxSymthreepart has no PTAS unless $\mathrm{P}=\mathrm{NP}$.
\textnormal{(c)} There is an L-reduction from \MaxThreeDMThree to unary \MaxSymthreepart with $\alpha\le7316$ and $\beta=1$; hence \MaxSymthreepart is MAX SNP-hard under L-reductions and, since every maximal feasible solution is a $3$-approximation, APX-complete under PTAS-reductions.
\textnormal{(d)} Parts \textnormal{(a)--(c)} remain true for instances with $B/4<\alpha_j<B/2$ for every $j$ and, with or without this window, when no part may contain two copies of the same $\alpha_j$.
\end{theorem}

\begin{corollary}[Replicated tasks]\label{cor:replicas}
It is strongly NP-complete to decide whether $n$ tasks, each consisting of three replicas of equal size that may not share a machine, can be scheduled on $n$ machines so that all machine loads are equal.
\end{corollary}

Here every task is a bag of three equal jobs, and tasks may have different sizes, so the bags need not be identical. The corollary concerns the unlabeled form, in which the three replicas of a task play the role of the three copies of a number. Repeated fair allocation \cite{IgarashiEtAl2024} is another unlabeled problem: an agent may receive several items in one round, so the items that an agent receives over the rounds need not form a class-transversal tuple. With as many items as agents, three rounds, and identical additive utilities in the window of part (d), overall envy-freeness holds exactly when the three copies of the items split into equal-value bundles of three. By Theorem~\ref{thm:sym3part}(a) and~(d), deciding it is therefore strongly NP-complete, which answers, for identical utilities, the open question of Igarashi et al.~\cite{IgarashiEtAl2024} on the computational complexity of deciding whether such allocation sequences exist.

Theorem~\ref{thm:sym3part} is proved in Appendix~\ref{app:sym3part}. By Proposition~\ref{prop:transfer}, it suffices that the hard labeled instances of Theorems~\ref{thm:main-exact}--\ref{thm:main-lred} have the forced average target of the unlabeled problem. For parts (a) and (b) this holds by a direct computation with the role data (Lemma~\ref{lem:consistency}); for part (c), inert padding groups, whose entries occur in no target triple, restore it without changing the optimum or the decoder. Part (d) follows from a common shift of all numbers and from the role filter (Lemma~\ref{lem:role-filter}). In Appendix~\ref{app:impact-arity} we also show that partitioning the $d$-fold replication of a multiset into triples with the forced average sum is strongly NP-complete for every $d\in\{2,3,4,6,8,12,\ldots\}$ (Lemma~\ref{lem:replication}).

\subsection[Tractable Boundary Cases]{Tractable Boundary Cases}\label{subsec:further}

The threshold at three classes is sharp. For $k=2$, numerical matching with two identical classes is solvable in polynomial time. With the forced average target $B$, as we observe, a perfect matching exists exactly when the common multiset is symmetric about $B/2$, that is, exactly when sorting one class in increasing and the other in decreasing order pairs every item with one of weight $B$ minus its own. Hsu~\cite{Hsu1984} showed that the same opposite sorting solves the min--max problem. Symmetry thus becomes hard exactly at $k=3$.

Hardness also needs large classes and many distinct weights: for a fixed class size, any number of identical classes is polynomial \cite[Lemma~7]{Haus2015}, \cite[Theorem~2]{KovalevChalamonCollignon2021}. With $s$ distinct weights, \NthreeDM is an integer program in at most $s^3$ variables, polynomial for bounded $s$ by Lenstra's algorithm \cite{Lenstra1983} (cf.\ \cite[Theorem~4]{Haus2015}). With two identical classes and individual targets, Numerical Matching with Target Sums is strongly NP-complete already for the classes $\{1,\ldots,n\}$ \cite{YuHoogeveenLenstra2004}; full symmetry matters under one common target.

Appendix~\ref{app:structured-weights} examines two restrictions on the weights of the common class. Reflection symmetry suffices for feasibility at the forced average target when $k$ is even, but can fail for $k=3$. For three identical classes in arithmetic progression with positive common difference, a perfect matching at that target exists exactly when the number of terms is odd.

\section[Approximability]{Approximability}\label{sec:gap}

The optimization versions of the five problems use two objectives, and the approximability of a class-symmetric problem depends on which one is used.

The \emph{maximum-cardinality} objective counts the admissible tuples of a partial solution; it is the objective of \MaxSNthreeDM, of \MaxSNkDM, and of \MaxSthreeDM and of maximum triangle packing with a common graph. For this objective, we show that class symmetry leaves the problems constant-factor approximable but, except for $k\ge4$ identical classes, where the question is open, without a PTAS. In Sections~\ref{subsec:gap-overview}--\ref{subsec:gap-transfer} we prove this for \MaxSNthreeDM (Theorem~\ref{thm:main-gap}, Corollary~\ref{cor:no-ptas}, and Proposition~\ref{prop:apx-membership}); the new ingredient, beyond the steps (S1)--(S5) of Section~\ref{subsec:common}, is a defect-stability analysis of the degree lock. In Section~\ref{subsec:gap-others} we transfer the result to the other maximum-cardinality problems.

The \emph{min--max} objective asks for a complete assignment that minimizes the largest tuple weight; it is the objective of job rotation, of scheduling with bag constraints, and of \MinMaxSNkDM. For this objective, an approximation scheme is known \cite{GrageJansenKlein2019}, and we show that, even with identical classes, it cannot be improved to an FPTAS unless $\mathrm{P}=\mathrm{NP}$ (Section~\ref{subsec:minmax}).

All proofs are in Appendices~\ref{app:gap} and~\ref{app:sym3part}.

\subsection[\MaxSNthreeDM: Overview of the Gap Proof]{\MaxSNthreeDM: Overview of the Gap Proof}\label{subsec:gap-overview}

Sections~\ref{subsec:gap-overview}--\ref{subsec:gap-transfer} prove Theorem~\ref{thm:main-gap}, Corollary~\ref{cor:no-ptas}, and Proposition~\ref{prop:apx-membership}. The proofs are in Appendix~\ref{app:gap}. Appendix~\ref{app:examples-gap} presents two fully worked one-group instances that isolate the single main triple distinguishing the yes and no cases.

The proof of Theorem~\ref{thm:main-gap} is a chain of gap-preserving transformations, recorded in Table~\ref{tab:gap-ledger}. We first balance Petrank's gap for bounded three-dimensional matching (Section~\ref{subsec:3dm-gap}) and then compile it into a gap for \MaxNthreeDM (Section~\ref{subsec:n3dm-gap}); in the reverse direction, each of the two numerical compilers loses at most one source object for each missing destination object. The final step is the symmetric construction of Section~\ref{sec:exact}, whose exact reverse proof is made \emph{stable}. Degree equations become inequalities with deficits, a repair step controls repeated values, and a symmetric solution with $d$ missing triples decodes to a source solution with at most $4d$ missing triples (Section~\ref{subsec:stability}). The compiled instance has at most $12q$ items per class, which gives the width $\gamma/12$ of Theorem~\ref{thm:n3dm-gap}. The symmetric construction multiplies the size by $13$ and loses at most four source triples per missing triple, which gives $\varepsilon_{\mathrm{SN}}=\gamma/(12\cdot4\cdot13)=\gamma/624$. No numerical magnitude enters this constant.

\begin{table}[t]
\caption{Defect and size ledger for the reduction chain.\label{tab:gap-ledger} The third column records additive loss statements, not approximation ratios; the fourth column converts them into a relative gap.}
\centering
\small
\begin{tabular}{@{}>{\raggedright\arraybackslash}p{.21\textwidth}>{\raggedright\arraybackslash}p{.19\textwidth}>{\raggedright\arraybackslash}p{.29\textwidth}>{\raggedright\arraybackslash}p{.19\textwidth}@{}}
\toprule
Stage & Perfect upper bound & Reverse statement from a solution of defect $d$ & Size relation used in the gap\\
\midrule
Equal-part bounded \ThreeDM & $q$ edges & the Petrank NO case permits at most $(1-\gamma)q$ & maximum degree $3$\\
Numerical four-dimensional matching & $p$ quadruples & $p-d$ quadruples recover at least $q-d$ source edges & $q\le p\le3q$\\
Compiled \MaxNthreeDM & $N=p+r$ triples & $N-d$ triples recover at least $p-d$ quadruples & $p\le r\le3p$, hence $N\le12q$\\
Symmetric \MaxSNthreeDM & $M=13n$ triples & $M-d$ triples recover at least $n-4d$ source triples & $M=13n$\\
\bottomrule
\end{tabular}
\end{table}

\subsection{An Equal-Part Gap for Bounded Three-Dimensional Matching}\label{subsec:3dm-gap}

Petrank's theorem is formulated for a quality version of bounded three-dimensional matching. For a three-partite hypergraph $G=(X,Y,Z;E)$ and a subfamily $F\subseteq E$, define $\operatorname{sat}_G(F)=|\{v\in X\uplusm Y\uplusm Z:\deg_F(v)=1\}|$, the number of vertices that occur exactly once in the selected hyperedges (the selected family itself need not be a matching).

\begin{theorem}[Petrank's gap-location theorem; \cite{Petrank1994}]\label{thm:petrank}
There is a constant $\gamma>0$ such that it is NP-hard to distinguish three-partite hypergraphs $G=(X,Y,Z;E)$ of maximum vertex degree at most three satisfying
\begin{align*}
 \textnormal{(YES)}&\qquad \max_{F\subseteq E}\operatorname{sat}_G(F)=|X|+|Y|+|Z|,\\
 \textnormal{(NO)}&\qquad \max_{F\subseteq E}\operatorname{sat}_G(F)\le(1-\gamma)(|X|+|Y|+|Z|).
\end{align*}
\end{theorem}
Theorem~\ref{thm:petrank} is the case $B=3$ of Theorem~4.4 of Petrank~\cite{Petrank1994}; the bounded optimization problem was earlier shown MAX SNP-complete by Kann~\cite{Kann1991}. Gap results of this kind rest on the PCP theorem \cite{AroraEtAl1998}. The following lemma converts it into an equal-part maximum-matching gap by taking three vertex-disjoint cyclic copies of $G$; as the proof shows, the copies do not amplify the gap but only balance the three part sizes.

\begin{lemma}[Cyclic equalization]\label{lem:cyclic-equalization}
For the same constant $\gamma$, it is NP-hard to distinguish three-dimensional matching instances $H=(U,V,W;\mathcal{E})$ with $|U|=|V|=|W|=q$ and maximum degree at most three satisfying $\OPT_{3\mathrm{DM}}(H)=q$ \textnormal{(YES)} from those satisfying $\OPT_{3\mathrm{DM}}(H)\le(1-\gamma)q$ \textnormal{(NO)}.
\end{lemma}

\subsection{A Unary Perfect-Completeness Gap for \MaxNthreeDM}\label{subsec:n3dm-gap}

The symmetric construction expects a numerical instance, so the equal-part gap is compiled into \MaxNthreeDM in two steps, which Appendix~\ref{app:gap-chain} gives in full. The first step maps a bounded \ThreeDM instance with parts of size $q$ and $p$ edges to numerical four-dimensional matching. Every edge receives four items whose weights record its three endpoints, and every vertex has one \emph{actual} item, at a chosen incident edge, and \emph{dummy} items at its other edges. A target quadruple consists either of the three actual endpoint items of an edge, which records a selected edge, or of three dummy items, which disposes of an unselected edge. The second step eliminates the fourth dimension: a quadruple is split into a left and a right triple that share a pair item, and the pairs that are not used are absorbed by fallback triples. Both steps preserve perfect completeness and lose at most one source object for each missing destination object (Table~\ref{tab:gap-ledger}). Since the source has maximum degree three, the compiled class size $N$ is at most $12q$, and all numbers are polynomially bounded. This gives the following intermediate gap theorem.

\begin{theorem}[Unary perfect-completeness gap for \MaxNthreeDM]\label{thm:n3dm-gap}
There is a constant $\varepsilon_{\mathrm{N}}>0$ such that it is NP-hard to distinguish unary \MaxNthreeDM instances with $N$ items in each class satisfying $\OPT_{\mathrm{N}}=N$ \textnormal{(YES)} from those satisfying $\OPT_{\mathrm{N}}\le(1-\varepsilon_{\mathrm{N}})N$ \textnormal{(NO)}. One may take $\varepsilon_{\mathrm{N}}=\gamma/12$, where $\gamma$ is the constant in Theorem~\ref{thm:petrank}.
\end{theorem}

\subsection{Defect Stability of the Symmetric Construction}\label{subsec:stability}

The final transformation applies the symmetric construction of Section~\ref{subsec:exact-construction}, unchanged, to a \MaxNthreeDM instance with $n$ items per class; the output has $M=13n$ items per class. What must change is the analysis: the reverse proof of Lemma~\ref{lem:exact-reverse} assumed degree exactly three everywhere, whereas a partial solution creates occurrences of degree zero, one, or two. Two structural lemmas, proved in Appendix~\ref{app:gap-structure}, extend the machinery of Section~\ref{sec:exact} to this setting. The first consolidates the classification facts established in Appendix~\ref{app:exact-reverse}, now stated per edge without any degree assumption; the second replaces the regular case of Lemma~\ref{lem:copy-forgetting} by K\H{o}nig's line-coloring theorem \cite{LovaszPlummer1986}, which applies to every bipartite multigraph of maximum degree three.

\begin{lemma}[Structure of encoded target triples]\label{lem:target-structure}
Every triple of encoded weight $K^\star$ has one of the role patterns $F_0,\ldots,F_9$ of \eqref{eq:role-patterns}. Moreover: (a) a main triple has the form $(P_{1,i},P_{2,j},P_{3,k})$ and is legal if and only if $a_i+b_j+c_k=t$; (b) in every filler triple, all private $Q$-items have one common group index; (c) if an $F_1$-triple has private items from group $i$, its $P_1$-port represents the value $a_i$, and analogously an $F_2$- or $F_3$-triple localized at $i$ uses a port representing $b_i$ or $c_i$; (d) for every $i$, each local triple $F_r(i,i,i)$, $r=1,\ldots,9$, has encoded weight $K^\star$.
\end{lemma}

\begin{lemma}[Partial copy-forgetting and recoloring]\label{lem:partial-recoloring}
Let $S^X,S^Y,S^Z$ be three labeled copies of a weighted occurrence set $S$. (a) A partial symmetric matching of $h$ target triples becomes, after copy labels are forgotten, a multiset $\mathcal{H}$ of $h$ three-incidence target hyperedges on $S$ with $\degH(s)\le3$ for every $s\in S$. (b) Conversely, every multiset $\mathcal{H}$ of three-incidence target hyperedges on $S$ with maximum incidence degree at most three can be lifted in polynomial time to a partial symmetric matching of the same cardinality.
\end{lemma}

\begin{lemma}[Forward extension of a partial source matching]\label{lem:forward-partial}
If the source \MaxNthreeDM instance has a matching of size $k$, the constructed symmetric instance has a matching of size $12n+k$. In particular, a perfect source matching yields a perfect symmetric matching of size $13n$.
\end{lemma}

\subsubsection{Local filler inequalities}\label{subsec:local-filler}
We first establish the local inequalities needed for partial solutions. Fix a group $i$ in any partial symmetric matching and forget its copy labels as in Lemma~\ref{lem:partial-recoloring}. By Lemma~\ref{lem:target-structure}(b), every filler has all its private items in one group. Let $x_{r,i}$ count the fillers of pattern $F_r$ localized at $i$, for $r=1,\ldots,9$, and put $f_i=\sum_{r=1}^{9}x_{r,i}$. Capacity three at every private item gives ten inequalities $C_1,\ldots,C_{10}$, one for each private role; for instance, $Q_1$ lies in the fillers $F_1$ and $F_4$, which gives $C_1:\ x_{1,i}+x_{4,i}\le3$. They are listed in \eqref{eq:capacity-system} in Appendix~\ref{app:gap-local}, together with four nonnegative linear combinations of them that prove the following lemma.

\begin{lemma}[Four linear-combination certificates]\label{lem:four-certificates}
Every nonnegative solution of \eqref{eq:capacity-system} satisfies $f_i\le12$ and $f_i-x_{r,i}\le10$ for each $r\in\{1,2,3\}$.
\end{lemma}

\begin{corollary}[One-port deficit inequality]\label{cor:one-port-deficit}
For each $r\in\{1,2,3\}$,
\begin{equation}\label{eq:key-local}
 \pos{2-x_{r,i}}\le12-f_i.
\end{equation}
\end{corollary}

The canonical local scaffold has $f_i=12$ and $x_{1,i}=x_{2,i}=x_{3,i}=2$. Inequality~\eqref{eq:key-local} says that each unit by which one port-attaching filler count falls below two requires at least one missing filler triple. These inequalities hold for every group and require no restriction on its source values.

\subsubsection{The defect-stability bound}

The heart of the proof is the following quantitative strengthening of the reverse implication, proved in Appendix~\ref{app:gap-stability}. Missing triples create incidence deficits. The port-attaching filler counts can fall below two only in proportion to the local deficit (Corollary~\ref{cor:one-port-deficit}). A final repair charges repeated-value overuse to the deficits, after which the surviving main triples form a source matching.

\begin{lemma}[Defect-stability lemma]\label{lem:defect-stability}
Let $I$ be a \MaxNthreeDM instance with $n$ items in each source class, and let $I^\star$ be its symmetric instance constructed as in Section~\textnormal{\ref{subsec:exact-construction}}.
If $I^\star$ has a matching of size $13n-d$, then $I$ has a matching of size at least $\max\{0,n-4d\}$. Moreover, such a source matching can be recovered in polynomial time from the symmetric matching.
\end{lemma}

\leavevmode{}The factor four arises as follows. Each missing destination triple costs at most one source triple directly, which gives $n-d$. Each unit of filler shortfall $g=12n-\sum_if_i$, the number of missing filler triples, costs at most two more source triples. Since $g$ is at most half the private deficit and the private deficit is at most $3d$, the total loss is at most $d+2g\le4d$. The bound is not claimed to be tight; its purpose is to be uniform, linear, and independent of the numerical values and the instance size.

\subsection{Gap Transfer and Approximation Consequences}\label{subsec:gap-transfer}

Theorem~\ref{thm:main-gap} now follows by combining Theorem~\ref{thm:n3dm-gap}, Lemma~\ref{lem:forward-partial}, and Lemma~\ref{lem:defect-stability}; the resulting gap width is
\begin{equation}\label{eq:epsilon-SN}
{\varepsilon_{\mathrm{SN}}=\frac{\varepsilon_{\mathrm{N}}}{52}=\frac{\gamma}{624}.}
\end{equation}

The short proofs of Corollary~\ref{cor:no-ptas} and of Proposition~\ref{prop:apx-membership} are in Appendix~\ref{app:gap-transfer}. The latter is the elementary set-packing bound: any maximal family of item-disjoint legal triples is a $3$-approximation, because each of the three items of a greedy triple can block at most one optimum triple.

\subsection{The Other Maximum-Cardinality Problems}\label{subsec:gap-others}

\paragraph{Three-dimensional matching and triangle packing}
The second part of Theorem~\ref{th:graph} is proved by the same chain as Theorem~\ref{thm:main-gap}, without the numerical compilers. It starts from the equal-part gap of Lemma~\ref{lem:cyclic-equalization}, builds the hypergraph of Section~\ref{subsec:np-graph}, and replaces the degree equations of the filler block by deficits. A multiset of hyperedges with all degrees at most three and total deficit $D$ decodes to a matching of the source of size at least $q-10D$. A packing of $|V(G)|-f$ transversal triangles decodes to such a multiset with $D\le6f$. This gives the gap $\varepsilon_G=\gamma/5100$ for triangle packing and, without the prism gadget, the gap $\gamma/390$ for \MaxSthreeDM (Corollary~\ref{cor:cs3dm}).

\paragraph{$k$ identical classes}
Proposition~\ref{prop:k-approx} places \MaxSNkDM in \APX for every fixed $k$. Whether it has a PTAS for $k\ge4$ is open. The doubling gadget of Section~\ref{subsec:np-arity} is analyzed only for exact degrees; a gap would follow from a defect-stable version of its odd-cycle degree lock, in the same way as Lemma~\ref{lem:defect-stability} stabilizes the degree lock of \SNthreeDM.

\paragraph{Approximation ratios}
The ratio $3$ of Proposition~\ref{prop:apx-membership} is that of an arbitrary maximal solution. Because the target triples of an instance can be listed in polynomial time, the local-search algorithms for $3$-set packing apply to \MaxSNthreeDM, to \MaxSthreeDM, and to triangle packing with a common graph, and give the ratios $3/2+\varepsilon$ \cite{HurkensSchrijver1989} and $4/3+\varepsilon$ \cite{Cygan2013}. For larger $k$, \MaxNkDM is a special case of $k$-set packing, which is NP-hard to approximate within a factor $O(k/\ln k)$ \cite{HazanSafraSchwartz2006}; this bound does not transfer to the special case.

\subsection{Min--Max Objectives: An EPTAS but No FPTAS}\label{subsec:minmax}

For the min--max objective, Theorem~\ref{thm:jobrot} and Corollary~\ref{cor:bags} give a complete picture for every number of classes in $\mathcal{K}$, and both halves are short.

The negative half is the standard consequence of strong NP-hardness \cite{GareyJohnson1978}. The optimum of a job rotation instance is an integer of size at most $T\max_je_j$, which is polynomially bounded in the unary input length. An FPTAS, run with $\varepsilon=1/(T\max_je_j+1)$, would return a solution of value less than the optimum plus one, hence an optimal solution, in time polynomial in the unary input length; by Theorem~\ref{thm:jobrot}(a) this would imply $\mathrm{P}=\mathrm{NP}$.

The positive half uses the observation of Section~\ref{subsec:prob-bags}: job rotation with $T$ periods, with time-varying or time-invariant risks, is makespan scheduling with $T$ bags of $n$ jobs on $n$ machines. The EPTAS of Grage, Jansen, and Klein~\cite{GrageJansenKlein2019} for scheduling with bag constraints, whose running time is $f(1/\varepsilon)$ times a polynomial for an arbitrary number of bags, therefore applies to job rotation, even when $T$ is part of the input. For a fixed number of periods, the PTAS of Haus~\cite{Haus2015} for the min--max row sum is a second, more elementary scheme. We have not found this connection between job rotation and bag constraints, or the resulting EPTAS for an arbitrary number of periods, in the literature.

\leavevmode{}In summary, our results show the following. For the min--max objective, class symmetry changes neither the existence of an efficient approximation scheme nor the impossibility of a fully polynomial one. For the maximum-cardinality versions of \SNthreeDM, \SthreeDM, and triangle packing with a common graph, it changes neither the constant-factor approximability nor the impossibility of an approximation scheme.

\section[L-Reductions and APX-Completeness]{L-Reductions and APX-Completeness}\label{sec:lred}

In this section we establish APX-completeness for the maximum-cardinality versions of two of the problems: \SNthreeDM (Theorem~\ref{thm:main-lred}) and \SthreeDM together with triangle packing with a common graph (Theorem~\ref{thm:graph-apx}). Sections~\ref{subsec:lred-source}--\ref{subsec:lred-final} develop the L-reduction for \MaxSNthreeDM, Section~\ref{subsec:apx28-reduction-convention} explains the reduction notion, and Section~\ref{subsec:lred-graph} extends the L-reduction to three-dimensional matching and triangle packing; Section~\ref{subsec:sym3part} describes its consequence for 3-Partition. The common principle is \emph{one-live-port separation}: every source group keeps a single port that can enter a main tuple, so that the degree lock of step (S4) yields an exact affine relation between the source and the destination optimum. All proofs are in Appendices~\ref{app:lred} and~\ref{app:sym3part}.

We begin with Theorem~\ref{thm:main-lred}. The reduction starts from \MaxThreeDMThree (Definition~\ref{def:max3dm3}) rather than from the gap chain of Section~\ref{sec:gap}, because a standard L-reduction requires the two affine inequalities \eqref{eq:lred1}--\eqref{eq:lred2} for \emph{every} feasible destination solution, measured from the actual optimum. The local filler certificates were stated in Section~\ref{subsec:local-filler}, the proofs are in Appendix~\ref{app:lred}, and Appendix~\ref{app:examples-lred} presents two fully worked source-to-destination instances whose optima differ by exactly one unit.

The obstacle to an L-reduction is double charging: one defective grouped gadget can free capacity in several source roles at once, so a single local deficit may be counted against more than one recovered source object. One-live-port separation removes this possibility, and once it does, the fixed filler scaffold becomes an exact affine offset between the source and destination optima.

The instance map is the pipeline source $\to$ pair compiler $\to$ padding $\to$ one-live separation $\to$ symmetric construction (Sections~\ref{subsec:lred-source}--\ref{subsec:lred-certificate}); Sections~\ref{subsec:lred-affine} and~\ref{subsec:lred-final} prove the exact optimum identity $\OPT_{\mathrm{SN}}=36m+r+k^\star$ and the two L-inequalities with $\alpha=764$ and $\beta=1$.

\subsection{Source Normalization and the Size Bound}\label{subsec:lred-source}

Let $H=(U,V,W;E)$ be a nonempty instance of \MaxThreeDMThree. Delete every isolated vertex; this changes neither the feasible edge sets nor the optimum, and it gives $|U|,|V|,|W|\le p$. Write $k^\star=\OPT_{3\mathrm{DM}}(H)$. The following bound, proved by charging each edge of a maximal matching to itself and its at most six conflicting neighbors, supplies the size-to-optimum relation needed for the first L-inequality.

\begin{lemma}[Edges are linearly bounded by the optimum]\label{lem:pbound}
For every nonempty degree-at-most-three source instance, $p\le7k^\star$.
\end{lemma}

\subsection{An Exact Pair Compiler}\label{subsec:lred-compiler}

\begin{figure}[t]
\centering
\begin{tikzpicture}[
 item/.style={draw,circle,minimum size=8mm,inner sep=1pt,font=\small},
 edge/.style={thick},
 lab/.style={font=\small,align=center}
]
\node[item] (A) at (0,1.2) {$A_i$};
\node[item] (B) at (1.6,1.2) {$B_j$};
\node[item] (R) at (3.2,1.2) {$R_{ij}$};
\node[item] (L) at (0,-1.0) {$L_{ij}$};
\node[item] (C) at (1.6,-1.0) {$C_k$};
\node[item] (D) at (3.2,-1.0) {$D_{ijk}$};
\node[item] (F) at (1.6,-2.5) {$F_{ij}$};
\draw[edge,black] (A)--(B)--(R)--cycle;
\draw[edge,black] (L)--(C)--(D)--cycle;
\draw[edge,gray!70] (L)--(F)--(R)--cycle;
\node[lab] at (1.6,2.0) {left triple $T^L_{ij}$};
\node[lab] at (1.6,-0.15) {right triple $T^R_{ijk}$};
\node[lab] at (3.95,-2.1) {fallback $T^F_{ij}$};
\end{tikzpicture}
\caption{One pair gadget.\label{fig:pair-gadget} A represented edge uses the black left and right triples; if the pair is not completed, the gray fallback triple contributes one baseline unit. The shared items $L_{ij}$ and $R_{ij}$ prevent combining the fallback with either side of a completed pair. The figure depicts item sharing, not a graph instance.}
\end{figure}
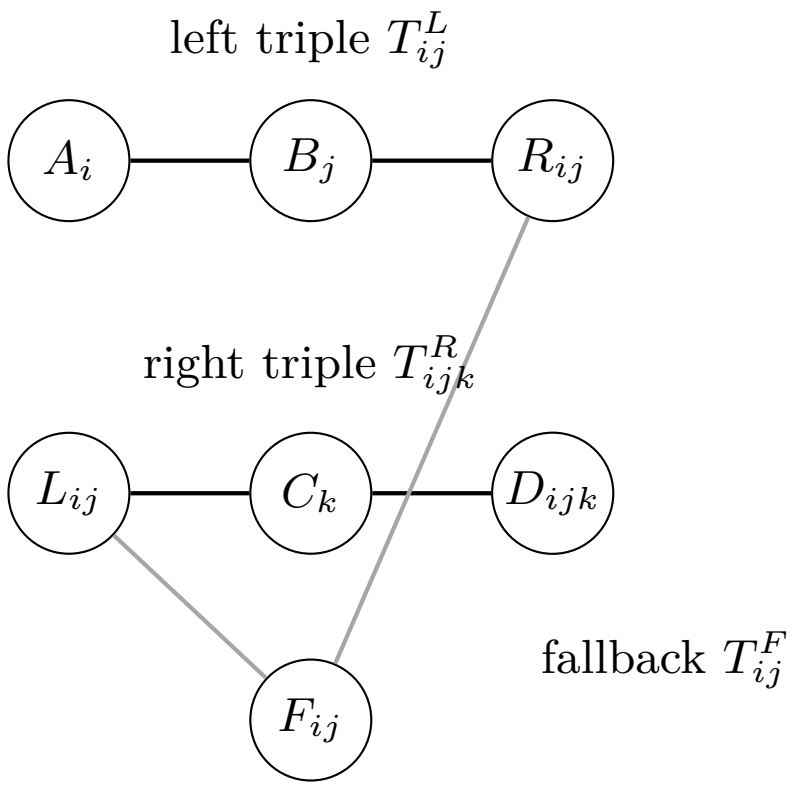

Index the source vertices as $U=\{u_1,\ldots,u_a\}$, $V=\{v_1,\ldots,v_b\}$, $W=\{w_1,\ldots,w_c\}$, and define the represented pair set
\[
 \Pairset=\{(i,j):\text{there exists }k\text{ with }(u_i,v_j,w_k)\in E\},
 \qquad r=|\Pairset|\le p.
\]
Create the three numerical classes
\begin{equation}\label{eq:compiler-classes}
 X_N=\{A_i\}\uplusm\{L_{ij}\},
 \qquad
 Y_N=\{B_j\}\uplusm\{C_k\}\uplusm\{F_{ij}\},
 \qquad
 Z_N=\{R_{ij}\}\uplusm\{D_{ijk}\},
\end{equation}
with one $A_i,B_j,C_k$ per source vertex, one $L_{ij},F_{ij},R_{ij}$ per represented pair, and one $D_{ijk}$ per source edge. The intended target triples are
\begin{equation}\label{eq:intended-triples}
 T^L_{ij}=(A_i,B_j,R_{ij}),
 \qquad
 T^R_{ijk}=(L_{ij},C_k,D_{ijk}),
 \qquad
 T^F_{ij}=(L_{ij},F_{ij},R_{ij}).
\end{equation}
A selected source edge is represented by the pair $T^L_{ij},T^R_{ijk}$; an unused pair is disposed of by the single fallback triple $T^F_{ij}$. Because the fallback uses both shared items $L_{ij}$ and $R_{ij}$, selecting it blocks both halves of a completed pair: every pair contributes either one baseline triple or, when completed, two triples and one unit of source objective. This is the mechanism behind the affine offset $r$; Figure~\ref{fig:pair-gadget} depicts one pair gadget.

Appendix~\ref{app:lred-compiler} assigns every item a six-dimensional signed vector. A role coordinate restricts the class-respecting type combinations to the three intended types, two pairs of moment coordinates synchronize the indices $i$ and $j$ as in Lemma~\ref{lem:two-moments}, and a last coordinate matches the third endpoint $k$. After a no-carry scalarization as in Section~\ref{subsubsec:encoding}, the target triples are exactly the triples in \eqref{eq:intended-triples} (Lemmas~\ref{lem:compiler-characterization} and~\ref{lem:compiler-no-carry}), every weight is positive, and, because isolated vertices were deleted, all weights and the target are $O(p^{12})$, so the compiler is polynomial under unary encoding. The compiler's objective behavior is exact, in the following sense.
Call a represented pair $(i,j)$ \emph{complete} in a numerical solution if the solution contains both one left triple $T^L_{ij}$ and one right triple $T^R_{ijk}$ for some edge $(i,j,k)$.

\begin{lemma}[Forward pair completion]\label{lem:compiler-forward}
A source matching of size $k$ gives a numerical matching of size $r+k$.
\end{lemma}

\begin{lemma}[Complete-pair decoder]\label{lem:complete-pair-decoder}
Every numerical compiler matching of size $s$ contains at least $s-r$ complete pairs and yields in polynomial time a source matching of size at least $\max\{0,s-r\}$.
\end{lemma}

\begin{theorem}[Exact pair-compiler identity]\label{thm:compiler-identity}
The unpadded compiler instance satisfies $\OPT_{\mathrm{N}}=r+k^\star$, and the forward and reverse maps are polynomial-time algorithms. (Its three classes need not have equal cardinality, so it is a three-class numerical matching system rather than literally an instance of Definition~\ref{def:max-n3dm}; the padding of Section~\ref{subsec:lred-separation} equalizes the classes without changing the optimum or the decoder.)
\end{theorem}

\subsection{Padding and One-Live-Port Separation}\label{subsec:lred-separation}

The three compiler classes need not have equal sizes. Pad each class with isolated items of the barrier weight $\barrier=T_N+1$ until all have common size $m=\max\{|X_N|,|Y_N|,|Z_N|\}$; because all weights are positive, no target triple can contain a padding item, so padding changes neither the optimum nor the decoder. Then create a separated numerical instance with $n=3m$ indexed groups:
\begin{equation}\label{eq:separation}
\begin{aligned}
 (a_i,b_i,c_i)&=(W_N(x_i),\barrier,\barrier) &&(1\le i\le m),\\
 (a_{m+i},b_{m+i},c_{m+i})&=(\barrier,W_N(y_i),\barrier) &&(1\le i\le m),\\
 (a_{2m+i},b_{2m+i},c_{2m+i})&=(\barrier,\barrier,W_N(z_i)) &&(1\le i\le m),
\end{aligned}
\end{equation}
with target $t=T_N$.

\begin{lemma}[One-live-port separation]\label{lem:separation}
The separated numerical instance has the same feasible matchings and the same optimum as the padded compiler instance, under the natural identification of nonbarrier occurrences. Every separated group has at most one coordinate whose item can occur in a target triple.
\end{lemma}

Separation ensures that only one of the three port shortages in a group can be useful to a main triple, so the previously proved local inequality \eqref{eq:key-local} is charged exactly once per group; this removes the double-charging obstruction described at the start of this section (cf. Remark~\ref{rem:gap-vs-lred}). Since $r\le p$ and isolated vertices were deleted, $|X_N|\le2p$, $|Y_N|\le3p$, and $|Z_N|\le2p$, whence
\begin{equation}\label{eq:m-bound}
 m\le3p,
 \qquad
 n=3m\le9p.
\end{equation}

\subsection{The Symmetric Construction and the Local Filler Certificate}\label{subsec:lred-certificate}

Apply the symmetric $13$-role construction of Section~\ref{subsec:exact-construction} (i.e., the role data of Table~\ref{tab:role-data}, the patterns \eqref{eq:role-patterns}, and the mixed-radix encoding of Section~\ref{subsubsec:encoding}) to the separated instance \eqref{eq:separation}, with a base $L_S$ chosen for its numbers. Each output class then contains $13n$ items with identical weight multisets, and Lemmas~\ref{lem:target-structure} and~\ref{lem:partial-recoloring} apply verbatim, as does the forward extension of Lemma~\ref{lem:forward-partial}: a separated numerical matching of size $s$ yields a symmetric matching of size $12n+s$.

For an arbitrary partial symmetric solution, define $x_{r,i}$ and $f_i$ as in Section~\ref{subsec:local-filler}. Lemma~\ref{lem:four-certificates} and Corollary~\ref{cor:one-port-deficit}, stated there for every group before their first use in the defect-stability argument, give $f_i\le12$ and $\pos{2-x_{r,i}}\le12-f_i$. The new ingredient here is one-live-port separation: only one of the three port shortages in a group can contribute to a main triple, so the missing fillers can be charged at most once per group.
\subsection{Exact Affine Behavior}\label{subsec:lred-affine}

Let $Y$ be any symmetric solution, forget its copy labels, and write $v=\val_{\mathrm{SN}}(Y)=f+h$, where $f=\sum_i f_i$ is the number of filler hyperedges and $h$ the number of main hyperedges. For every nonbarrier weight $\alpha$ in the separated first class, let $r_X(\alpha)$ be its source multiplicity and $\mu_X(\alpha)$ the number of selected main hyperedges whose $P_1$-incidence represents $\alpha$; define $r_Y,\mu_Y,r_Z,\mu_Z$ analogously, and let $G_X$ (respectively $G_Y,G_Z$) be the groups whose only potentially live coordinate is the first (respectively second, third) and whose live value is nonbarrier. By Lemma~\ref{lem:separation} these three group sets are pairwise disjoint. The next two lemmas, proved in Appendix~\ref{app:lred-affine}, bound the repeated-value overuse by the missing fillers and repair it; disjointness of $G_X,G_Y,G_Z$ is the only point where one-live separation is used, and it is decisive, because it lets each quantity $12-f_i$ be charged exactly once.

\begin{lemma}[Overuse is paid by missing fillers]\label{lem:overuse-bound}
With $E_X=\sum_\alpha\pos{\mu_X(\alpha)-r_X(\alpha)}$ and $E_Y,E_Z$ defined analogously,
\begin{equation}\label{eq:total-overuse-lred}
 E_X+E_Y+E_Z\le12n-f.
\end{equation}
\end{lemma}

\begin{lemma}[Polynomial overuse repair]\label{lem:repair}
From the $h$ selected main hyperedges one can delete at most $E_X+E_Y+E_Z$ hyperedges and assign the survivors injectively to labeled separated numerical items. The survivors form a feasible separated \MaxNthreeDM matching.
\end{lemma}

\begin{theorem}[Exact symmetric affine identity]\label{thm:symmetric-affine}
For the separated numerical instance with $n=3m$ groups,
\begin{equation}\label{eq:sym-affine}
 \OPT_{\mathrm{SN}}=12n+\OPT_{\mathrm{N}}=36m+\OPT_{\mathrm{N}},
\end{equation}
and every symmetric solution of value $v$ decodes in polynomial time to a numerical matching of value at least $\max\{0,v-36m\}$.
\end{theorem}

Combining Theorems~\ref{thm:compiler-identity} and~\ref{thm:symmetric-affine} gives the exact destination optimum
\begin{equation}\label{eq:full-affine}
 \OPT_{\mathrm{SN}}=36m+r+k^\star.
\end{equation}

\subsection{The L-Reduction and Proof of Theorem~\ref{thm:main-lred}}\label{subsec:lred-final}

Define the instance map $f$ as the pipeline source $\to$ pair compiler $\to$ padding $\to$ one-live separation $\to$ symmetric construction, and put $\Gamma=36m+r$, so that \eqref{eq:full-affine} reads $\OPT_{\mathrm{SN}}=\Gamma+k^\star$. For the first L-inequality, $m\le3p$, $r\le p$, and $p\le7k^\star$ give
\begin{equation}\label{eq:alpha764}
 \OPT_{\mathrm{SN}}=36m+r+k^\star\le109p+k^\star\le764k^\star,
\end{equation}
so \eqref{eq:lred1} holds with $\alpha=764$. For the second, given a symmetric solution $Y$ of value $v$, the combined decoder first applies Theorem~\ref{thm:symmetric-affine} and then Lemma~\ref{lem:complete-pair-decoder}, returning a source matching of value $k_Y\ge\max\{0,v-\Gamma\}$; a two-case computation (Appendix~\ref{app:lred-main}) then yields
\begin{equation}\label{eq:beta1}
 k^\star-k_Y\le\OPT_{\mathrm{SN}}-v,
\end{equation}
which is \eqref{eq:lred2} with $\beta=1$: the two fixed offsets cancel exactly. The empty source ($E=\varnothing$, $k^\star=0$) is handled by a separate fixed image, which is necessary because an affine construction with a positive fixed scaffold cannot satisfy \eqref{eq:lred1} at source optimum zero. All encoded weights in the pipeline are $O(p^{48})$ on $O(p)$ items, so the construction and the two-stage decoder are polynomial and the image is unary-polynomial. Appendix~\ref{app:lred-main} assembles these ingredients into the proof of Theorem~\ref{thm:main-lred} and derives two consequences: an explicit PTAS transfer (a $(1-\delta)$-approximate symmetric solution decodes to a $(1-764\delta)$-approximate source solution), and, with Proposition~\ref{prop:apx-membership}, the APX-completeness of \MaxSNthreeDM stated in Theorem~\ref{thm:main-lred}.

\subsection{Why the APX-completeness statement uses PTAS-reductions}
\label{subsec:apx28-reduction-convention}

The APX-completeness conclusion of Theorem~\ref{thm:main-lred} is stated for PTAS-reductions. It cannot be strengthened to L-reductions unless $\mathrm{P}=\mathrm{NP}$.

\begin{proposition}[Obstruction to APX-hardness under L-reductions]
\label{prop:NoLRed}
If \MaxSNthreeDM is APX-hard under the L-reductions of
Definition~\ref{def:lred}, then $\mathrm{P}=\mathrm{NP}$.  The implication
holds for both unary and binary encodings of the numerical data, and already
holds if the source class is restricted to APX maximization problems with
polynomially bounded positive integer objectives.
\end{proposition}

The proof (Appendix~\ref{app:lred-nolred}) uses both L-inequalities: the first maps a source instance with bounded optimum to a destination instance with bounded optimum, which can be solved by enumeration, and the second makes an optimal destination solution decode to an optimal source solution. It depends neither on symmetry nor on the particular construction.

\subsection{Three-Dimensional Matching and Triangle Packing}\label{subsec:lred-graph}

Theorem~\ref{thm:graph-apx} is proved in Appendix~\ref{app:graph-apx}. Its proof is the L-reduction for \MaxSNthreeDM with the numerical layers removed, and it shows the role of one-live-port separation in its simplest form. Let $H=(U,V,W;E)$ be an instance of \MaxThreeDMThree without isolated vertices, with $p$ edges and optimum $k^\star$. Every source vertex becomes the single live port of its own group; the two other ports of the group are new vertices that lie in no main edge. With $n=|U|+|V|+|W|$ groups, the hypergraph $\mathcal{H}'$ consists of the edges of $H$ and of the nine filler patterns of every group. In a multiset of edges of $\mathcal{H}'$ with all degrees at most three, let $f_i$ be the number of fillers of group $i$ and $\mu_i$ the number of main edges at its live port. The local inequality of Corollary~\ref{cor:one-port-deficit} gives $\pos{\mu_i-1}\le12-f_i$: every main edge beyond the first at a port is paid for by a missing filler of the same group, and, because a group has only one live port, no missing filler is charged twice. Deleting the excess main edges leaves a matching of $H$, which proves the identity
\[
 \OPT\bigl(\mathcal{H}'^{(3)}\bigr)=12n+k^\star
\]
together with a decoder that loses at most the offset $12n$. For triangle packing, the prism gadget adds a second exact offset: a prism contributes six triangles plus the multiplicity of its hyperedge, so that $\OPT(G^{(3)})=6|\mathcal{H}'|+12n+k^\star$. Since $n\le3p$, $|\mathcal{H}'|=9n+p$, and $p\le7k^\star$ (Lemma~\ref{lem:pbound}), the two optima are at most $253k^\star$ and $1429k^\star$, which gives the constants of Theorem~\ref{thm:graph-apx}.

For $k\ge4$ identical classes, an L-reduction, like a gap, would require a defect analysis of the doubling gadget, and APX-hardness remains open (Section~\ref{subsec:gap-others}).

\section{Conclusion}\label{sec:conclusion}

\leavevmode{}Class symmetry, the requirement that all classes of a multidimensional matching instance carry the same data, arises naturally in applications. It also removes the visible asymmetry on which classical hardness proofs rely. We have shown that, for the five problems studied here, it nevertheless changes neither the complexity nor the kind of approximability in any case that we settle. In particular, Theorem~\ref{thm:main-exact} answers the open problem on the complexity of \SNthreeDM that we posed in~\cite{ChenHallVehicle2026}. For \SNthreeDM, our proofs of exact hardness, the perfect-completeness gap, and the L-reduction require different reverse invariants: exact feasibility, defect stability, and solution-by-solution error from the actual optimum. The same mechanisms extend to $k$ identical classes and to three-dimensional matching and triangle packing with a common compatibility graph. They settle the conjectured strong NP-hardness \cite{KovalevChalamonCollignon2021} of job rotation with time-invariant risks, and we show that the known EPTAS for this problem cannot be improved to an FPTAS unless $\mathrm{P}=\mathrm{NP}$. Through the transfer principle, they also show that 3-Partition remains hard when the input consists of three copies of one multiset.

These mechanisms also indicate how to approach other class-symmetric problems: the reductions of this paper share a common set of proof obligations, which we record as a checklist for symmetry-preserving reductions.
\begin{enumerate}
\item \textbf{Goal.} State whether the goal is exact hardness, a direct gap, or an L-reduction, and identify the natural upper bound. These goals are not interchangeable, and a transferred no-PTAS claim requires a source without a PTAS.
\item \textbf{Roles.} Identify the asymmetric source roles that must survive identical catalogues, represent them by ports and role codes, and give a finite certificate that no unintended pattern attains the target.
\item \textbf{Locality and degree budgets.} Prove that private items cannot combine across groups, with a second moment if one coordinate is insufficient, and solve the integral degree equations to determine the incidences left for main tuples.
\item \textbf{Repeated values, labels, and encoding.} Argue with occurrence multiplicities rather than indices, restore the class labels by edge coloring, and verify positivity, absence of carries, and unary size.
\item \textbf{Stability and offsets.} For a gap, bound the source defect by a constant multiple of the destination defect. For an L-reduction, prove an exact optimum identity with a polynomial decoder, and make sure that no local deficit is charged twice.
\end{enumerate}
Appendix~\ref{app:examples} tests these obligations on worked yes- and no-instances.

\leavevmode{}Several questions remain open. Theorem~\ref{th:arity} leaves open the arities outside $\mathcal{K}$, beginning with $k=5$, and with them job rotation with five periods. With our method, approximation hardness for $k\ge4$ identical classes would need a defect bound for the doubling gadget. Can the gadgets be simplified? Can the grouped construction of Section~\ref{sec:gap} support an exact affine error bound as well as the gap? Finally, the problems of Theorem~\ref{th:graph} are open for structured compatibility graphs, such as interval graphs. The same holds for other class-symmetric problems, for instance geometric three-dimensional assignment with identical point sets. 

\section*{Statements and Declarations}

\textbf{Competing interests.} 
The authors have no competing interests.

\noindent \textbf{Data and code availability.} No datasets were generated or analysed in this study. All verification codes used in the analysis will be made available.

\noindent \textbf{Use of large language models.} Large language models were used in deriving and checking some of the technical results. The authors are responsible for the final verification and for the correctness of all results.

\newpage

\begin{appendices}

		\section{\SNthreeDM}\label{app:exact}
		
		This appendix proves the lemmas of Sections~\ref{subsec:exact-overview}--\ref{subsec:exact-size} in the order in which they are stated there and then Theorem~\ref{thm:main-exact}.
		
		\subsection{Proof of Lemma~\ref{lem:copy-forgetting} (Copy-Forgetting and Recoloring)}\label{app:exact-forgetting}
		
		\begin{proof}[Proof of Lemma~\ref{lem:copy-forgetting}]
			Suppose first that the symmetric instance has a feasible matching. In every matching triple, forget the superscripts $X,Y,Z$ and retain only the underlying occurrences in $S$. Each triple becomes a three-incidence hyperedge of weight $K$. Since the $X$-, $Y$-, and $Z$-copy of every $s\in S$ is used exactly once, the resulting incidence degree of $s$ is three.
			
			Conversely, suppose that $\mathcal{H}$ satisfies (a) and (b). Construct the incidence bipartite multigraph $G$ whose left vertices are the occurrences in $S$ and whose right vertices are the hyperedges of $\mathcal{H}$, placing \emph{one edge for each incidence-slot}: a hyperedge that fills $k$ of its three slots with the same occurrence $s$ contributes $k$ parallel edges between $s$ and that hyperedge. With this convention each right vertex (a hyperedge) has degree three, since it has three slots, and each left vertex $s$ has degree $\degH(s)=3$ by condition (b). Hence the two sides have equal cardinality and $G$ is a $3$-regular bipartite multigraph (a multigraph is \emph{$k$-regular} if every vertex has degree exactly $k$, that is, exactly $k$ edge-ends meet at each vertex, parallel edges counted with multiplicity).
			
			A $k$-regular bipartite multigraph has a perfect matching for the following reason. Let $N(U)$ be the \emph{neighborhood} of a vertex set $U$, that is, the set of all vertices adjacent to at least one vertex of $U$. Given any vertex set $U$ on one side, the $k|U|$ incident edges of $U$ all enter $N(U)$, and they form a subset of all $k|N(U)|$ edges incident to the vertices in $N(U)$. This means that $k|N(U)|\ge k|U|$, so Hall's inequality \cite{Hall1935} $|N(U)|\ge|U|$ holds. Removing a perfect matching preserves regularity with degree reduced by one. Applying this argument three times decomposes the edge set of $G$ into three perfect matchings; color them $X,Y,Z$.
			
			At every item vertex, its three incidences now have distinct colors, and the same is true at every hyperedge vertex. Replace an incidence of color $R\in\{X,Y,Z\}$ at item $s$ by the copy $s^R$. Each resulting triple contains exactly one item from each labeled class, every copy is used exactly once, and every triple still has weight $K$. This is a feasible symmetric \NthreeDM matching.
		\end{proof}
		
		The following example illustrates the recoloring procedure, and in particular the role of parallel edges. Let $S=\{s_1,\ldots,s_5\}$ with weights $q(s_i)=i$ and target $K=9$; the output classes $S^X,S^Y,S^Z$ are the labeled copies. Consider the multiset of five hyperedges
		\[
		\begin{gathered}
		e_1=e_2=\mset{s_1,s_3,s_5},\quad
		e_3=\mset{s_1,s_4,s_4},\\
		e_4=\mset{s_2,s_2,s_5},\quad
		e_5=\mset{s_2,s_3,s_4},
		\end{gathered}
		\]
		with $e_1$ and $e_2$ two parallel copies of the same hyperedge. Here $e_3$ reuses $s_4$ and $e_4$ reuses $s_2$. Each hyperedge has $q$-weight $9$, and each occurrence has total incidence degree three (for instance $s_3$ appears once each in $e_1,e_2,e_5$, and $s_4$ appears twice in $e_3$ and once in $e_5$). Building $G$ with one edge per incidence-slot gives a $3$-regular bipartite multigraph, and decomposing it into three perfect matchings $X,Y,Z$ yields, as one valid coloring,
		\begin{align*}
			e_1&\mapsto(s_{3,X},s_{5,Y},s_{1,Z}), &
			e_2&\mapsto(s_{5,X},s_{1,Y},s_{3,Z}), &
			e_3&\mapsto(s_{1,X},s_{4,Y},s_{4,Z}),\\
			e_4&\mapsto(s_{2,X},s_{2,Y},s_{5,Z}), &
			e_5&\mapsto(s_{4,X},s_{3,Y},s_{2,Z}). & &
		\end{align*}
		Each class then lists every occurrence exactly once ($S^X$ receives $s_3,s_5,s_1,s_2,s_4$; $S^Y$ receives $s_5,s_1,s_4,s_2,s_3$; $S^Z$ receives $s_1,s_3,s_4,s_5,s_2$), and each triple sums to $9$, so this is a feasible symmetric matching produced directly by the proof's procedure. The decomposition is not unique, so this is one coloring the algorithm may produce, not the only one. The reused occurrences illustrate why parallel edges are load-bearing rather than a technical convenience: the two $s_4$-edges of $e_3$ are parallel edges at one hyperedge vertex, so a proper coloring is forced to give them different colors ($Y$ and $Z$), turning $\mset{s_1,s_4,s_4}$ into the legitimate triple $(s_{1,X},s_{4,Y},s_{4,Z})$; likewise the two $s_2$-edges of $e_4$ receive colors $X$ and $Y$. Multiplicity in the intermediate object becomes distinctness in the output.
		
		\subsection{Proof of Lemma~\ref{lem:role-filter} (Role Filter)}\label{app:exact-role-filter}
		
		\begin{proof}[Proof of Lemma~\ref{lem:role-filter}]
			Direct addition shows that every pattern listed in \eqref{eq:role-patterns} has role-code sum $300$. Conversely, there are only $\binom{13+3-1}{3}=455$ unordered role triples with repetition, and Table~\ref{tab:complements} is an exhaustive certificate: for each role $R$, it lists every unordered role pair $\{R',R''\}$ satisfying $\rho_R+\rho_{R'}+\rho_{R''}=300$. Checking the displayed additions is immediate. Since every unordered triple has at least one role that can be selected as $R$, any triple with total code $300$ must, after one of its roles is fixed, appear as a complementary pair in that role's row; the absence of any additional pair certifies that no unintended role triple passes the role coordinate. The table yields exactly the ten patterns $F_0,\ldots,F_9$ and no others. (The same allowed triple appears in three rows, once for each of its roles; this redundancy makes the certificate symmetric and easy to audit. Since the codes and the certificate are fixed independently of the source instance, this check contributes only constant-size logic to the reduction.)
		\end{proof}
		
		\begin{table}[t]
			\caption{All complementary role pairs for target role sum $300$.\label{tab:complements} For each role $R$ in a row, subtracting $\rho_R$ from $300$ leaves the amount that the listed pairs supply. For example, after choosing $\rho_{P_1}=31$, the only completing pairs are $\{P_2,P_3\}$ and $\{Q_1,Q_2\}$, whose codes each sum to $269$; these produce exactly the patterns $F_0$ and $F_1$ involving $P_1$.}
\centering
\small
				\resizebox{\linewidth}{!}{%
\begin{tabular}{@{}c l@{\qquad\qquad}c l@{}}
					\toprule
					$R$ & Pairs $\{R',R''\}$ completing $R$ to $300$ & $R$ & Pairs $\{R',R''\}$ completing $R$ to $300$ \\
					\midrule
					$P_1$ & $\{P_2,P_3\}$; $\{Q_1,Q_2\}$ & $Q_6$ & $\{P_3,Q_5\}$; $\{Q_9,Q_{10}\}$ \\
					$P_2$ & $\{P_1,P_3\}$; $\{Q_3,Q_4\}$ & $Q_7$ & $\{Q_1,Q_8\}$; $\{Q_2,Q_9\}$; $\{Q_3,Q_{10}\}$ \\
					$P_3$ & $\{P_1,P_2\}$; $\{Q_5,Q_6\}$ & $Q_8$ & $\{Q_1,Q_7\}$; $\{Q_4,Q_{10}\}$; $\{Q_5,Q_9\}$ \\
					$Q_1$ & $\{P_1,Q_2\}$; $\{Q_7,Q_8\}$ & $Q_9$ & $\{Q_2,Q_7\}$; $\{Q_5,Q_8\}$; $\{Q_6,Q_{10}\}$ \\
					$Q_2$ & $\{P_1,Q_1\}$; $\{Q_7,Q_9\}$ & $Q_{10}$ & $\{Q_3,Q_7\}$; $\{Q_4,Q_8\}$; $\{Q_6,Q_9\}$ \\
					$Q_3$ & $\{P_2,Q_4\}$; $\{Q_7,Q_{10}\}$ & & \\
					$Q_4$ & $\{P_2,Q_3\}$; $\{Q_8,Q_{10}\}$ & & \\
					$Q_5$ & $\{P_3,Q_6\}$; $\{Q_8,Q_9\}$ & & \\
					\bottomrule
			\end{tabular}}
		\end{table}
		
\subsection{The Encoding and the Filler Identities}\label{app:exact-encoding}

This subsection gives the details of the encoding of Section~\ref{subsubsec:encoding} and the coordinate identities of the filler patterns.

The occurrences of $S$ carry four-dimensional weights $\omegavec(R_i)$, which we now encode as ordinary positive integers. We index the four coordinates by $r=0,1,2,3$, corresponding to the role, source, group, and group-square coordinates. Some source and group coordinates in \eqref{eq:vector-weight} may be negative, so we first shift each coordinate to be nonnegative: for each coordinate $r$, choose a shift $D_r\ge\max\{0,-\min_{u\in S}\omegavec_r(u)\}$ and define the \emph{shifted weight} and shifted target by
\begin{equation}\label{eq:shifts}
 \overline{\omegavec}_r(u)=\omegavec_r(u)+D_r,
 \qquad
 \overline{K}_r=K_r+3D_r
 \qquad (r=0,1,2,3).
\end{equation}
Uniform shifting preserves triple equalities because every candidate triple contains exactly three items. The role coordinate needs no shift, so $D_0=0$; the other shifts depend on the instance. Choose an integer base
\begin{equation}\label{eq:base-choice}
 L>\max_{0\le r\le 3}\Bigl\{\overline{K}_r,\;3\max_{u\in S}\overline{\omegavec}_r(u)\Bigr\},
\end{equation}
and define the ordinary item weight and target by
\begin{equation}\label{eq:mixed-radix}
 W(u)=\sum_{r=0}^3 \overline{\omegavec}_r(u)\,L^{r},
 \qquad
 K^\star=\sum_{r=0}^3 \overline{K}_r\,L^{r}.
\end{equation}

Every $W(u)$ is positive because its role digit is positive. For each role $R$ in Table~\ref{tab:role-data}, the complete scalar formula is
\begin{equation}\label{eq:explicit-weights}
\begin{split}
 W(R_i)&=\rho_R+(\eta_{R,i}+D_1)L\\
 &\qquad+(h_Ri+D_2)L^2+(h_Ri^2+D_3)L^3.
\end{split}
\end{equation}
The target is $K^\star=300+(3t+3D_1)L+3D_2L^2+3D_3L^3$. The output $I^\star=(X^\star,Y^\star,Z^\star,W,K^\star)$ has the same weight multiset $\mset{W(u):u\in S}$ in every class.

In base-$L$ arithmetic, a \emph{carry} occurs when the sum in one digit position reaches at least $L$. A carry would be dangerous here because an excess in one logical coordinate could then alter the digit representing the next coordinate and conceal a mismatch. The inequality \eqref{eq:base-choice} makes every sum of three item digits strictly smaller than $L$, so each coordinate can be compared independently, exactly as if the four coordinates were still written separately. This is the content of Lemma~\ref{lem:no-carry}, proved next.

\begin{table}[t]
\caption{Coordinate identities for the filler patterns.\label{tab:pattern-identities} In every row the role-code sum is $300$, the source-coordinate sum is $3t$, and the listed group coefficients sum to zero.}
\centering
\small
\begin{tabular}{@{}c l c@{\qquad\qquad}c l c@{}}
\toprule
Pattern & Roles & Group coeff. & Pattern & Roles & Group coeff. \\
\midrule
$F_1$ & $P_1,Q_1,Q_2$ & $0,2,-2$ & $F_6$ & $Q_3,Q_7,Q_{10}$ & $-2,1,1$ \\
$F_2$ & $P_2,Q_3,Q_4$ & $0,-2,2$ & $F_7$ & $Q_4,Q_8,Q_{10}$ & $2,-3,1$ \\
$F_3$ & $P_3,Q_5,Q_6$ & $0,2,-2$ & $F_8$ & $Q_5,Q_8,Q_9$ & $2,-3,1$ \\
$F_4$ & $Q_1,Q_7,Q_8$ & $2,1,-3$ & $F_9$ & $Q_6,Q_9,Q_{10}$ & $-2,1,1$ \\
$F_5$ & $Q_2,Q_7,Q_9$ & $-2,1,1$ & & & \\
\bottomrule
\end{tabular}
\end{table}

		\subsection{Proof of Lemma~\ref{lem:no-carry} (No-Carry Encoding)}\label{app:exact-no-carry}
		
		\begin{proof}[Proof of Lemma~\ref{lem:no-carry}]
			By \eqref{eq:base-choice}, every digit of the sum of three encoded item weights lies in $\{0,\ldots,L-1\}$, as does every target digit. Hence no carry occurs in any coordinate, and equality of the encoded integers is equivalent to coordinatewise equality of the shifted vectors. Subtracting $3D_r$ in coordinates $r=1,2,3$ gives the original vector equality.
		\end{proof}
		
		\subsection{Degree Budget of the Forward Construction}\label{app:exact-forward}
		
\begin{proof}[Proof of Lemma~\ref{lem:exact-forward}]
Assume that the source instance has a feasible matching, so there are index triples $\mathcal{M}=\{(i_r,j_r,k_r):r=1,\ldots,n\}$ such that each index in every source class occurs exactly once and
\begin{equation}\label{eq:source-solution}
 a_{i_r}+b_{j_r}+c_{k_r}=t
 \qquad (r=1,\ldots,n).
\end{equation}
We construct a $3$-regular target-sum triple system $\mathcal{H}$ on $S$. For every group $i$, include two parallel copies of each of $F_1(i,i,i)$, $F_2(i,i,i)$, and $F_3(i,i,i)$, and one copy of each of $F_4(i,i,i),\ldots,F_9(i,i,i)$. For every source matching triple $(i_r,j_r,k_r)$, include the main hyperedge $F_0(i_r,j_r,k_r)=(P_{1,i_r},P_{2,j_r},P_{3,k_r})$. Every filler edge has vector sum $\Kvec$ by Table~\ref{tab:pattern-identities}, and every main edge has vector sum $\Kvec$ by \eqref{eq:source-solution} and \eqref{eq:main-equivalence}. By Lemma~\ref{lem:no-carry}, every edge has ordinary weight $K^\star$.

It remains to check degrees. Each port occurs twice in its corresponding local filler edges and once in the unique main edge selected by the source solution, hence has degree three. For the private items, Table~\ref{tab:forward-ledger} lists, for each $Q_{\ell,i}$, the filler triples that contain it and the number of copies of each; the incidences always total three. (Where a private item appears in ``two copies'' of a pattern, these are two distinct hyperedge occurrences (parallel edges), not two copies of the item inside one hyperedge.) Thus $\mathcal{H}$ satisfies the conditions of Lemma~\ref{lem:copy-forgetting}, and recoloring its incidence graph produces a feasible matching among $X^\star,Y^\star,Z^\star$. Therefore $I^\star$ is a yes-instance.
\end{proof}

\begin{table}[t]
\caption{Incidence ledger of the forward construction.\label{tab:forward-ledger} For each private item $Q_{\ell,i}$, the table records the local filler triples containing it, with the number of copies, and its total incidence degree.}
\centering
\small
\resizebox{\linewidth}{!}{%
\begin{tabular}{@{}c l c@{\qquad\quad}c l c@{}}
\toprule
Item & Filler triples containing it (copies) & Total & Item & Filler triples containing it (copies) & Total \\
\midrule
$Q_{1,i}$ & $F_1$ (two copies), $F_4$ & $3$ & $Q_{6,i}$ & $F_3$ (two copies), $F_9$ & $3$ \\
$Q_{2,i}$ & $F_1$ (two copies), $F_5$ & $3$ & $Q_{7,i}$ & $F_4$, $F_5$, $F_6$ & $3$ \\
$Q_{3,i}$ & $F_2$ (two copies), $F_6$ & $3$ & $Q_{8,i}$ & $F_4$, $F_7$, $F_8$ & $3$ \\
$Q_{4,i}$ & $F_2$ (two copies), $F_7$ & $3$ & $Q_{9,i}$ & $F_5$, $F_8$, $F_9$ & $3$ \\
$Q_{5,i}$ & $F_3$ (two copies), $F_8$ & $3$ & $Q_{10,i}$ & $F_6$, $F_7$, $F_9$ & $3$ \\
\bottomrule
\end{tabular}}
\end{table}

\begin{figure}[t]
			\centering
\begin{tikzpicture}[
					slot/.style={draw,rounded corners=1pt,minimum width=10mm,minimum height=7.5mm,fill=gray!7},
					item/.style={anchor=east,font=\small},
					font=\small
					]
					\node[font=\small\bfseries] at (1.05,2.0) {three incidence slots};
					\node[item] at (-0.7,1.25) {$P_{1,i}$};
					\node[item] at (-0.7,0.45) {$P_{2,i}$};
					\node[item] at (-0.7,-0.35) {$P_{3,i}$};
					\node[item] at (-0.7,-1.15) {$Q_{1,i},\ldots,Q_{10,i}$};
					\foreach \y in {1.25,0.45,-0.35}{
						\node[slot] at (0,\y) {L};
						\node[slot] at (1.05,\y) {L};
						\node[slot,fill=black!4] at (2.10,\y) {M};
					}
					\node[slot] at (0,-1.15) {L};
					\node[slot] at (1.05,-1.15) {L};
					\node[slot] at (2.10,-1.15) {L};
					\node[anchor=west,align=left,font=\small] at (3.0,0.65)
					{$L$: incidence in a local filler edge\\[2pt]
						$M$: incidence in a main edge};
			\end{tikzpicture}
\caption{Degree budget of one source group.\label{fig:degree-budget} In the canonical forward solution, every port has the pattern $L,L,M$ and every private item $L,L,L$. In an arbitrary feasible solution the private-degree equations force $L,L,L$ at every private item and, for each source value, two filler uses and one main use \emph{per port of that value on average}; an individual port may deviate when its value repeats. The letters describe functions, not predetermined class labels; edge coloring later decides which of the three physical copies supplies each slot.}
		\end{figure}
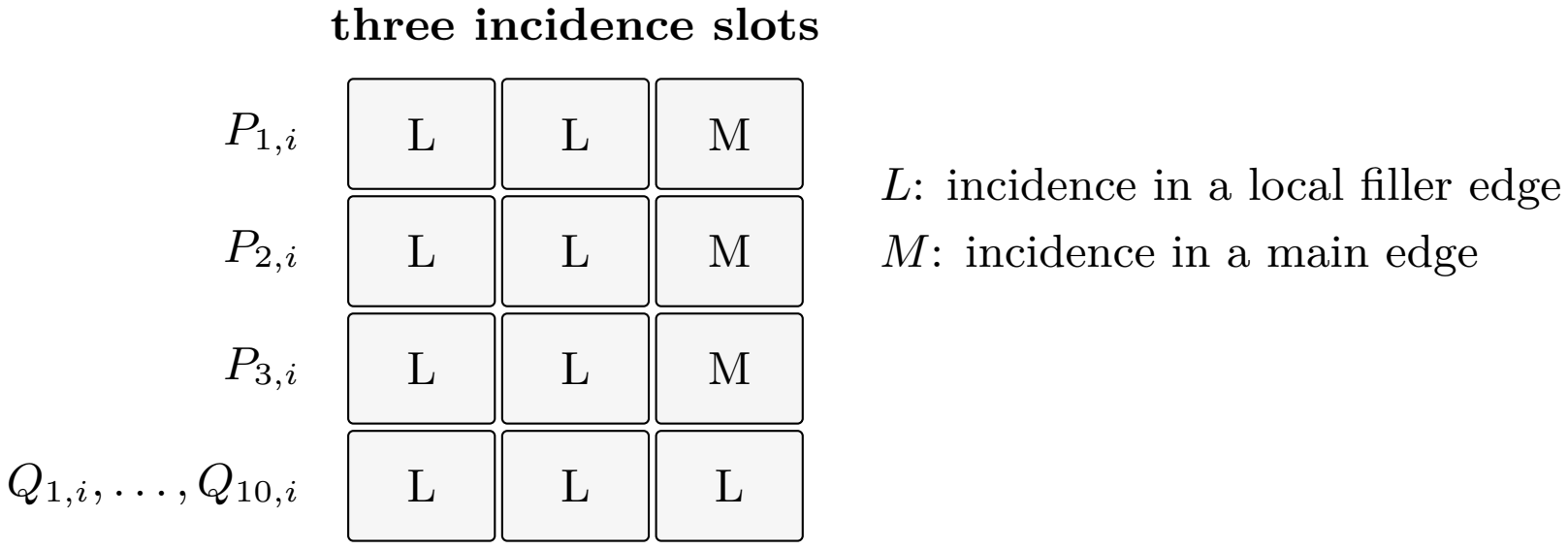

		Figure~\ref{fig:degree-budget} depicts the degree budget of the forward construction used in the proof of Lemma~\ref{lem:exact-forward}: two local filler incidences and one main incidence at every port, and three local filler incidences at every private item.
		
\subsection{Proof of Lemma~\ref{lem:two-moments} (Two Moments)}\label{app:exact-two-moments}

\begin{proof}[Proof of Lemma~\ref{lem:two-moments}]
After permuting the terms and multiplying all coefficients by $-1$ if necessary, assume $\alpha,\beta>0$ and $\gamma=-(\alpha+\beta)$. The first equation gives $k=(\alpha i+\beta j)/(\alpha+\beta)$. Substituting into the second equation gives
\[
 0=\alpha i^2+\beta j^2-(\alpha+\beta)k^2
  =\frac{\alpha\beta}{\alpha+\beta}(i-j)^2.
\]
Hence $i=j$, and the first equation then yields $k=i$.
\end{proof}

		\subsection{Proof of Lemma~\ref{lem:exact-reverse} (Reverse Direction)}\label{app:exact-reverse}
		
		Assume that the constructed symmetric instance $I^\star$ is feasible. By Lemma~\ref{lem:copy-forgetting}, after forgetting the outer class labels we obtain a multiset $\mathcal{H}$ of target-sum triples on $S$ such that every occurrence of $S$ has degree three, and by Lemma~\ref{lem:no-carry}, every hyperedge has vector sum $\Kvec$. The proof now follows the five steps outlined in Section~\ref{subsec:exact-correctness}.
		
		\subsubsection{Every edge has an intended role pattern}
		The first coordinate of every edge sums to $300$. Lemma~\ref{lem:role-filter} therefore implies that every edge has one of the role patterns $F_0,F_1,\ldots,F_9$. An $F_0$-edge is called a \emph{main edge}; all other edges are \emph{filler edges}. In particular, no private $Q$-item can occur in a main edge, and each port type $P_r$ can occur only in $F_0$ or its corresponding filler pattern $F_r$.
		
		\subsubsection{The group coordinates synchronize private items}
		Recall Lemma~\ref{lem:two-moments}, proved in Appendix~\ref{app:exact-two-moments}. 
		In an $F_1$-edge (which is a hyperedge whose three role types are $P_1,Q_1,Q_2$), the \emph{private occurrences} are the two $Q$-type occurrences; before the group coordinates are analyzed, the three occurrences may in principle carry different group indices. Consider an $F_1$-edge with private occurrences $Q_{1,i}$ and $Q_{2,j}$. Its group coordinate is $2i-2j$, so equality to zero implies $i=j$. The same argument applies to the private pairs in $F_2$ and $F_3$. For each of $F_4,\ldots,F_9$, the three nonzero group coefficients are one of $(2,1,-3)$, $(-2,1,1)$, $(2,-3,1)$, up to ordering, and Lemma~\ref{lem:two-moments} forces all three private occurrences of such an edge to have one common group index. Consequently, every filler edge has all of its private $Q$-items in a uniquely determined group. In $F_1,F_2,F_3$, the port index is not yet forced to equal that group index; this is controlled by the source coordinate in Section~\ref{app:exact-port-values}.
		
		\subsubsection{Private degrees force the filler multiplicities}\label{app:exact-multiplicities}
		Given the arbitrary feasible solution $\mathcal{H}$ under analysis, fix a group $i$ and a filler pattern $F_r$ with $r\in\{1,\ldots,9\}$, and let
		\[
		x_{r,i}
		=\bigl|\{e\in\mathcal{H}:
		e \text{ has pattern } F_r \text{ and all private items of } e
		\text{ lie in group } i\}\bigr|.
		\]
		Three remarks make this definition unambiguous. It counts \emph{edges}, not incidences: a single $F_r$-edge contributes $1$ to $x_{r,i}$, no matter how many private items it contains (two for $F_1,F_2,F_3$, three for $F_4,\ldots,F_9$). The condition asks that \emph{all} of an edge's private items lie in group $i$, which is meaningful because the group coordinates force every filler edge's private items to share a single common group index, so each filler edge is localized at exactly one group. For $F_1,F_2,F_3$ the condition constrains only the two private items; the port of such an edge may belong to a different group. The counts $x_{r,i}$ are not known in advance (they are properties of the given solution) and the point of this step is that the degree constraints force them to unique values.
		
		Each private occurrence has total degree three, and by the role filter each private role appears in exactly the patterns recorded in Table~\ref{tab:forward-ledger}, occupying exactly one slot in each pattern containing it. Writing the degree-balance equation of each private occurrence therefore gives
		\begin{align}
			x_{1,i}+x_{4,i}&=3, & x_{1,i}+x_{5,i}&=3,\label{eq:q12}\\
			x_{2,i}+x_{6,i}&=3, & x_{2,i}+x_{7,i}&=3,\label{eq:q34}\\
			x_{3,i}+x_{8,i}&=3, & x_{3,i}+x_{9,i}&=3,\label{eq:q56}\\
			x_{4,i}+x_{5,i}+x_{6,i}&=3,\label{eq:q7}\\
			x_{4,i}+x_{7,i}+x_{8,i}&=3,\label{eq:q8}\\
			x_{5,i}+x_{8,i}+x_{9,i}&=3,\label{eq:q9}\\
			x_{6,i}+x_{7,i}+x_{9,i}&=3.\label{eq:q10}
		\end{align}
		Equations \eqref{eq:q12}--\eqref{eq:q56} are the balances for $Q_1,Q_2$, then $Q_3,Q_4$, then $Q_5,Q_6$; equations \eqref{eq:q7}--\eqref{eq:q10} are the balances for $Q_7,Q_8,Q_9,Q_{10}$. Because the role filter excludes every other use of a private item, these lines contain all ten private-degree constraints and no hidden terms, and no source value appears: this is a purely combinatorial locking system. The paired equations imply $x_{4,i}=x_{5,i}=:a$, $x_{6,i}=x_{7,i}=:b$, and $x_{8,i}=x_{9,i}=:c$, whereupon \eqref{eq:q7}--\eqref{eq:q10} become
		\[
		2a+b=3,\qquad a+b+c=3,\qquad a+2c=3,\qquad 2b+c=3.
		\]
		Subtracting the second equation from the first gives $a=c$, and subtracting the second from the third gives $c=b$; hence $a=b=c=1$. Returning to \eqref{eq:q12}--\eqref{eq:q56} yields the forced multiplicities \eqref{eq:forced-multiplicities}. Thus every group consumes exactly two filler incidences of each port type and all three incidences of every private item, precisely as depicted in Figure~\ref{fig:degree-budget}.
		
		\subsubsection{The source coordinate identifies the port values}\label{app:exact-port-values}
		The preceding step fixed how many filler edges of each type are localized at each group, but not which port each port-bearing edge uses: an $F_1$-edge has pattern $(P_1,Q_1,Q_2)$ with its private items pinned to a group $i$, while its port could a priori come from a different group $j$. Consider an $F_1$-edge whose private items come from group $i$. Their source-coordinate sum is
		\begin{equation}\label{eq:f1-private-sum}
			\eta_{Q_1,i}+\eta_{Q_2,i}
			=-3b_i+(3t-3a_i+3b_i)
			=3t-3a_i.
		\end{equation}
		If the port in this edge is $P_{1,j}$, the total source coordinate equals $3t$ if and only if $3a_j+(3t-3a_i)=3t$, that is, if and only if $a_j=a_i$. This equivalence acts as a filter, not a choice: if $a_j\ne a_i$, the edge's source coordinate differs from $3t$, so by Lemma~\ref{lem:no-carry} its scalar weight differs from $K^\star$ and the edge cannot appear in $\mathcal{H}$ at all. Similarly,
		\begin{equation}\label{eq:f23-private-sums}
			\eta_{Q_3,i}+\eta_{Q_4,i}=3t-3b_i,
			\qquad
			\eta_{Q_5,i}+\eta_{Q_6,i}=3t-3c_i,
		\end{equation}
		so an $F_2$-edge associated with group $i$ can use only a port $P_{2,j}$ with $b_j=b_i$, and an $F_3$-edge associated with group $i$ can use only a port $P_{3,j}$ with $c_j=c_i$. Note that $a_j=a_i$ is an equality of \emph{values}, not of indices: if the source has repeated values, a group-$i$ filler edge may legitimately use an equal-valued port from another group, which is harmless because \NthreeDM feasibility depends only on the multiset of values; the next step accordingly counts with value multiplicities.
		
		\subsubsection{The main edges recover the source matching}
		Everything so far has concerned filler edges; this final step shows that what the fillers leave behind is exactly a source matching. Recall that $A=\mset{a_1,\ldots,a_n}$ is the multiset of source $A$-values, and that the $P_1$-ports carry precisely these values (similarly $P_2\leftrightarrow B$ and $P_3\leftrightarrow C$). Fix any source value $\alpha$, and let $r_A(\alpha)=|\{i\in[n]:a_i=\alpha\}|$ be the number of groups whose $A$-value equals $\alpha$; because the previous step pinned only a port's value and not its group, we count per value rather than per group.
		
		\emph{Incidences available.} There are $r_A(\alpha)$ ports $P_1$ of value $\alpha$, each of degree three, so they supply $3r_A(\alpha)$ incidences of value $\alpha$ in total.
		
		\emph{Incidences consumed by fillers.} A $P_1$-port can appear only in an $F_1$-edge or in the main pattern $F_0$ (role filter). Each value-$\alpha$ group contributes exactly two $F_1$-edges (the forced multiplicity $x_{1,i}=2$ of \eqref{eq:forced-multiplicities}), and by \eqref{eq:f1-private-sum} each of those edges uses a $P_1$-port of value $\alpha$. So filler edges consume $2r_A(\alpha)$ incidences of value $\alpha$.
		
		\emph{Incidences left for main edges.} Thus $3r_A(\alpha)-2r_A(\alpha)=r_A(\alpha)$ incidences of value-$\alpha$ $P_1$-ports remain for main edges. Since this holds for every value $\alpha$, the multiset of $A$-values in the $P_1$ positions of the main edges is exactly $A$; the identical count with $(F_2,P_2)$ and $(F_3,P_3)$ shows that the $P_2$ positions contain exactly $B$ and the $P_3$ positions exactly $C$.
		
		\emph{Reading off the matching.} In particular, there are exactly $n$ main edges, each of the form $F_0(i,j,k)=(P_{1,i},P_{2,j},P_{3,k})$, whose source-coordinate equation $3a_i+3b_j+3c_k=3t$ gives $a_i+b_j+c_k=t$. The $n$ main edges therefore use the source multisets $A,B,C$ exactly once each and meet the common target, so they form a feasible matching of the source \NthreeDM instance. If a value repeats, its equal-valued labeled occurrences may be assigned to the corresponding main-edge slots in any way; the per-value counts guarantee that the numbers agree. This completes the proof of Lemma~\ref{lem:exact-reverse}.\hfill
		
		\subsection{Proof of Lemma~\ref{lem:exact-size} (Polynomial Unary Size)}\label{app:exact-size}
		
		\begin{proof}[Proof of Lemma~\ref{lem:exact-size}]
			The role coordinate is bounded by an absolute constant. Every source-coordinate expression in Table~\ref{tab:role-data} has magnitude $O(U)$. Since $|h_R|\le 3$ and $i\le n$, the group and group-square coordinates have magnitudes $O(n)$ and $O(n^2)$, respectively. The shifts $D_r$ and the base $L$ in \eqref{eq:base-choice} can therefore be chosen with $D_r=O(U+n^2)$ and $L=O(U+n^2)$. Every encoded item weight and the encoded target are smaller than $L^4$, hence bounded by $O((U+n^2)^4)$. The common occurrence set has $13n$ elements, and the output lists three copies, for $39n$ item occurrences in total; its unary length is therefore $O(n(U+n^2)^4)$, which is polynomial in the unary length of the source instance because both $n$ and $U$ are bounded by that length. All shifts, base choices, and encoded weights can be computed in polynomial time.
		\end{proof}
		
\subsection{Proof of Theorem~\ref{thm:main-exact}}\label{app:exact-main}

\begin{proof}[Proof of Theorem~\ref{thm:main-exact}]
Membership in NP is immediate. By Lemmas~\ref{lem:exact-forward} and~\ref{lem:exact-reverse}, $I$ is feasible if and only if $I^\star$ is feasible, and by Lemma~\ref{lem:exact-size} the map $I\mapsto I^\star$ is a polynomial-time reduction between the unary-encoded problems. Hence unary \NthreeDM reduces in polynomial time to unary \SNthreeDM, and the latter is unary NP-complete.
\end{proof}

If the source values are pairwise distinct within each of $A$, $B$, and $C$, then the weights in $S$ are pairwise distinct. In base $L$, the weight $W(R_i)$ has the four digits $\rho_R$, $\eta_{R,i}+D_1$, $h_Ri+D_2$, and $h_Ri^2+D_3$, each in $\{0,\ldots,L-1\}$. Occurrences of different roles differ in the first digit, because the role codes in Table~\ref{tab:role-data} are pairwise distinct. Two private occurrences of the same role differ in the group digit, because $h_R\neq0$ for every private role, and two ports of the same role differ in the source digit, because their source values differ.

Such sources remain hard. In Numerical Matching with Target Sums, the input consists of positive integers $a_1,\ldots,a_n$, $b_1,\ldots,b_n$, $c_1,\ldots,c_n$ with $\sum_ia_i+\sum_ib_i=\sum_ic_i$, and the question is whether they can be partitioned into $n$ triples $(a_i,b_j,c_k)$ with $a_i+b_j=c_k$. This problem is strongly NP-hard when all $3n$ numbers are distinct \cite[Corollary~8]{HulettWillWoeginger2008}. Put $t=1+\max_kc_k+\max_i\max\{a_i,b_i\}$ and $c'_k=t-c_k$. Then $a_i+b_j+c'_k=t$ exactly when $a_i+b_j=c_k$, so the \NthreeDM instance with classes $\mset{a_i}$, $\mset{b_i}$, $\mset{c'_i}$ and target $t$ is equivalent to the given instance, and it satisfies $\sum_i(a_i+b_i+c'_i)=nt$. Its numbers are positive and polynomially bounded. They are pairwise distinct, because the $c'_k$ are distinct and each of them exceeds every $a_i$ and every $b_i$. Hence \NthreeDM remains strongly NP-complete when all $3n$ numbers are distinct, and Theorem~\ref{thm:main-exact} holds even when the common class is a set.

		\section{Proofs for Section~\ref{sec:gap}: \MaxSNthreeDM}\label{app:gap}
		
		This appendix proves the results of Sections~\ref{subsec:3dm-gap}--\ref{subsec:gap-transfer} in the order in which they are stated there.
		
\subsection{Proofs for the Gap Chain}\label{app:gap-chain}

\begin{proof}[Proof of Lemma~\ref{lem:cyclic-equalization}]
Start with an instance $G=(X,Y,Z;E)$ from Theorem~\ref{thm:petrank} and put $q=|X|+|Y|+|Z|$. Construct three vertex-disjoint cyclic copies of $G$: in copy $0$, map $(x,y,z)$ to $(x^0,y^0,z^0)\in U\times V\times W$; in copy $1$, to $(z^1,x^1,y^1)$; in copy $2$, to $(y^2,z^2,x^2)$. Consequently, $U=X^0\uplusm Z^1\uplusm Y^2$, $V=Y^0\uplusm X^1\uplusm Z^2$, and $W=Z^0\uplusm Y^1\uplusm X^2$, so all three new parts have cardinality $q$, and the maximum degree remains at most three.

In the YES case, there is a family $F\subseteq E$ in which every original vertex occurs exactly once; such a family is a perfect matching in $G$, and its three cyclic copies form a perfect matching of size $q$ in $H$. In the NO case, let $M_j$ be the restriction of any matching $M$ of $H$ to cyclic copy $j$. Under the inverse copy map, $M_j$ is a matching in $G$, and its selected edges make exactly $3|M_j|$ original vertices occur once. Hence $3|M_j|\le\max_{F\subseteq E}\operatorname{sat}_G(F)\le(1-\gamma)q$. Summing over the three disjoint copies gives $|M|=|M_0|+|M_1|+|M_2|\le(1-\gamma)q$; the factor three in $3|M_j|$ is canceled by the three cyclic copies, leaving the same relative gap $\gamma$. The construction is polynomial.
\end{proof}

We first give the construction behind Theorem~\ref{thm:n3dm-gap} and the statements of its four lemmas; their proofs follow.

The symmetric construction expects a numerical instance, so we next compile the equal-part gap into \MaxNthreeDM through numerical four-dimensional matching. Let $H=(U,V,W;E)$ be an instance from Lemma~\ref{lem:cyclic-equalization} with $U=\{u_1,\ldots,u_q\}$, $V=\{v_1,\ldots,v_q\}$, $W=\{z_1,\ldots,z_q\}$; %
if $H$ has an isolated vertex, it cannot be a YES-instance and is mapped to the fixed \MaxNthreeDM instance $A=B=\mset{1,1}$, $C=\mset{1,3}$, $t=4$. This instance has no legal triple (its triple sums are $3$ and $5$), so its optimum is zero and it satisfies the NO condition for every gap width in $(0,1]$. Its total item weight is $2+2+4=2t$. Thus we may assume every vertex has degree at least one. Put $p=|E|$ and $R=q+1$; the degree bound gives
\begin{equation}\label{eq:p-bounds}
 q\le p\le3q.
\end{equation}
For every vertex, choose one incident edge $\tau_U(u_i)$, $\tau_V(v_j)$, $\tau_W(z_k)$. For every edge $e=(u_i,v_j,z_k)\in E$, create items $A_e,B_e,C_e,D_e$ in four classes $\mathcal{A},\mathcal{B},\mathcal{C},\mathcal{D}$, each of size $p$, with weights
\begin{equation}\label{eq:n4-weights}
\begin{aligned}
 \wt(A_e)&=iR^2+2R^3\,\mathbf{1}[e=\tau_U(u_i)], &
 \wt(B_e)&=jR+R^3\,\mathbf{1}[e\ne\tau_V(v_j)],\\
 \wt(C_e)&=k+R^3\,\mathbf{1}[e\ne\tau_W(z_k)], &
 \wt(D_e)&=2R^3-iR^2-jR-k,
\end{aligned}
\end{equation}
and use target $T_4=4R^3$. The item $A_{\tau_U(u_i)}$ is the \emph{actual} $A$-item representing $u_i$; all other $A$-items representing $u_i$ are \emph{dummy} items, and actual and dummy $B$- and $C$-items are defined analogously. The powers $1,R,R^2$ record the three endpoint indices, the $R^3$ digit distinguishes actual from dummy behavior, $D_e$ contains the additive complement of the endpoint indices of $e$, %
and since every index lies in $\{1,\ldots,q\}$ and $R=q+1$, a comparison modulo $R$, $R^2$, and $R^3$ shows that a target quadruple cannot splice together unrelated endpoints. The next two lemmas make this precise: an actual target quadruple records a selected source edge, and a dummy target quadruple disposes of an unselected edge without consuming another actual occurrence of its endpoints.

\begin{lemma}[Target-quadruple characterization]\label{lem:n4-characterization}
Every target quadruple containing $D_e$, where $e=(u_i,v_j,z_k)$, uses an $A$-item representing $u_i$, a $B$-item representing $v_j$, and a $C$-item representing $z_k$. Moreover, the quadruple is either all actual or all dummy: it contains the three chosen actual endpoint items, or it contains three dummy endpoint items.
\end{lemma}

\begin{lemma}[Completeness and defect recovery in four dimensions]\label{lem:n4-gap}
(a) If $H$ has a perfect matching of size $q$, the numerical four-dimensional instance has a perfect matching of size $p$. (b) If the numerical four-dimensional instance has a matching of size $p-d$, then $H$ has a matching of size at least $\max\{0,q-d\}$.
\end{lemma}

The second compiler eliminates the fourth dimension. Let $\Pairset$ be the set of admissible role-ordered pairs $(C,D)\in\mathcal{C}\times\mathcal{D}$ for which some $A\in\mathcal{A}$ and $B\in\mathcal{B}$ complete a target quadruple; for $P=(C,D)\in\Pairset$ write $\sigma(P)=\wt(C)+\wt(D)$, and put $r=|\Pairset|$. Pairing each $D_e$ with the actual $C$-item of the $W$-endpoint of $e$ is admissible, and by Lemma~\ref{lem:n4-characterization} at most three $C$-items are admissible with each $D_e$, so
\begin{equation}\label{eq:r-bounds}
 p\le r\le3p.
\end{equation}
For every $P\in\Pairset$, create two pair items $L_P$ and $R_P$, and create a filler set $F$ of cardinality $r-p$. Define the three classes $X_N=\mathcal{A}\uplusm\{L_P\}$, $Y_N=\mathcal{B}\uplusm\mathcal{C}\uplusm F$, and $Z_N=\mathcal{D}\uplusm\{R_P\}$, each of size
\begin{equation}\label{eq:N-size}
 N=p+r.
\end{equation}
Assign every item a role code $\rho$ and numerical coordinate $\eta$ per Table~\ref{tab:compiler-role-data}, and encode the two coordinates by
\begin{equation}\label{eq:n3-compile-weight}
 W_N(x)=\rho(x)+300\,\eta(x),
 \qquad
 T_N'=100+300\,T_4.
\end{equation}
All item weights are positive; in particular, admissibility of $P$ implies $T_4-\sigma(P)=\wt(A)+\wt(B)>0$ for some $A,B$. The role row is a small finite filter: among the twelve class-transversal type combinations, only three sum to $100$, and the numerical row then gives those three patterns complementary meanings: the $(A,B,R)$ triple records the left half of a quadruple, the $(L,C,D)$ triple records the right half, and the $(L,F,R)$ triple pairs unused indices. This is the content of the next lemma.

\begin{table}[t]
\caption{Role and numerical coordinates in the four-to-three-dimensional compiler.\label{tab:compiler-role-data}}
\centering
\small
\begin{tabular}{@{}c|rrrrrrr@{}}
\toprule
Type & $A$ & $L$ & $B$ & $C$ & $F$ & $D$ & $R$\\
\midrule
$\rho$ & 20 & 1 & 70 & 30 & 89 & 69 & 10\\
$\eta$ & $\wt(A)$ & $T_4-\sigma(P)$ & $\wt(B)$ & $\wt(C)$ & 0 & $\wt(D)$ & $\sigma(P)$\\
\bottomrule
\end{tabular}
\end{table}

\begin{lemma}[Allowed compiled triples]\label{lem:compiled-patterns}
A class-transversal triple has weight $T_N'$ if and only if it has one of the following type patterns and satisfies the displayed numerical condition:
\begin{align*}
 (A,B,R_P)&:\ \wt(A)+\wt(B)+\sigma(P)=T_4;\\
 (L_P,C,D)&:\ \wt(C)+\wt(D)=\sigma(P);\\
 (L_P,F,R_{P'})&:\ \sigma(P)=\sigma(P').
\end{align*}
\end{lemma}

\begin{lemma}[Completeness and defect recovery in three dimensions]\label{lem:n3-compile-gap}
(a) If the numerical four-dimensional instance has a perfect matching of size $p$, the compiled \NthreeDM instance has a perfect matching of size $N$. (b) If the compiled \NthreeDM instance has a matching of size $N-d$, the numerical four-dimensional instance has a matching of size at least $\max\{0,p-d\}$.
\end{lemma}

\begin{proof}[Proof of Lemma~\ref{lem:n4-characterization}]
Consider a quadruple consisting of $D_e$, an $A$-item with index $i'$, a $B$-item with index $j'$, and a $C$-item with index $k'$, and write $\epsilon_A=1$ if the $A$-item is actual and $0$ otherwise, and $\epsilon_B,\epsilon_C=1$ if the $B$-, $C$-item is dummy and $0$ otherwise. By \eqref{eq:n4-weights}, the quadruple has weight $T_4=4R^3$ if and only if
\[
 (i'-i)R^2+(j'-j)R+(k'-k)+R^3\bigl(2\epsilon_A+\epsilon_B+\epsilon_C-2\bigr)=0 .
\]
Since all indices lie in $\{1,\ldots,q\}$ and $R=q+1$, each of $|i'-i|,|j'-j|,|k'-k|$ is at most $R-2$, so $|(i'-i)R^2+(j'-j)R+(k'-k)|\le(R-2)(R^2+R+1)<R^3$; the left-hand side is a multiple of $R^3$ only if this part vanishes. Reducing it modulo $R$ gives $k'=k$; dividing by $R$ and reducing modulo $R$ gives $j'=j$; dividing again gives $i'=i$. The remaining equation $2\epsilon_A+\epsilon_B+\epsilon_C=2$ has exactly the two solutions $(\epsilon_A,\epsilon_B,\epsilon_C)=(1,0,0)$ and $(0,1,1)$, which are the all-actual and all-dummy cases. (Note that $D_e=R^3+(R-1-i)R^2+(R-1-j)R+(R-k)$ in base $R$, so its lower digits do carry when the endpoint items are added; the modular argument avoids any digitwise reading.)
\end{proof}

\begin{proof}[Proof of Lemma~\ref{lem:n4-gap}]
For part (a), let $M$ be a perfect matching of $H$. For each vertex, assign its actual endpoint item to its unique incident edge in $M$, and assign the remaining dummy items bijectively to the incident edges outside $M$; make the analogous independent assignments for the $V$- and $W$-vertices. Every edge in $M$ receives three actual items, and every edge outside $M$ receives three dummy items. With its $D_e$ item, each edge forms a target quadruple by Lemma~\ref{lem:n4-characterization}, and all items are used exactly once.

For part (b), a matching of size $p-d$ leaves exactly $d$ items unused in each class. There are $q$ actual $A$-items, so at least $q-d$ of them are used when $d<q$. By Lemma~\ref{lem:n4-characterization}, every quadruple containing an actual $A$-item is all actual. The corresponding edges of $H$ are pairwise disjoint because distinct quadruples use distinct actual items for all three source parts, so they form a matching of size at least $q-d$. The assertion is trivial when $d\ge q$.
\end{proof}

\begin{proof}[Proof of Lemma~\ref{lem:compiled-patterns}]
Every class-transversal role sum in Table~\ref{tab:compiler-role-data} lies strictly between $0$ and $300$. Hence equality in \eqref{eq:n3-compile-weight} forces the role sum to be exactly $100$ and the numerical-coordinate sum to be exactly $T_4$. Checking the twelve possible combinations of an $X_N$-type, a $Y_N$-type, and a $Z_N$-type shows that the role sum is $100$ only for $(A,B,R)$, $(L,C,D)$, and $(L,F,R)$. Substitution of the $\eta$-coordinates gives the stated conditions.
\end{proof}

\begin{proof}[Proof of Lemma~\ref{lem:n3-compile-gap}]
For part (a), for every quadruple $(A,B,C,D)$ in a perfect four-dimensional matching, let $P=(C,D)$ and select $(A,B,R_P)$ and $(L_P,C,D)$. The $p$ quadruples use $p$ distinct pair indices. For every unused $P\in\Pairset$, choose a distinct filler $f\in F$ and select $(L_P,f,R_P)$. This gives $2p+(r-p)=p+r=N$ disjoint target triples.

For part (b), group the selected triples by their pair sum $s$. Let $u_s,v_s,f_s$ be the numbers of selected triples of types $(A,B,R)$, $(L,C,D)$, and $(L,F,R)$ with pair sum $s$, and let $r_s$ be the number of pair indices $P$ with $\sigma(P)=s$. Capacity of the $R$-items and $L$-items gives $u_s+f_s\le r_s$ and $v_s+f_s\le r_s$; consequently,
\begin{equation}\label{eq:min-pair-bound}
 \min\{u_s,v_s\}\ge u_s+v_s+f_s-r_s.
\end{equation}
(For a fixed pair sum $s$, the $R$-items limit the combined number of left-half and filler triples, the $L$-items limit the combined number of right-half and filler triples, and the same filler count appears in both inequalities, so subtracting the available pair indices $r_s$ leaves a guaranteed overlap between left and right halves.) Pair arbitrarily $\min\{u_s,v_s\}$ triples of the first two types for every $s$. Each pair yields a valid four-dimensional quadruple because $\wt(A)+\wt(B)=T_4-s$ and $\wt(C)+\wt(D)=s$, and the recovered quadruples are item-disjoint. Summing \eqref{eq:min-pair-bound} over $s$ yields at least $(N-d)-r=p-d$ quadruples, unless this expression is negative, in which case the empty matching proves the stated maximum with zero.
\end{proof}

\begin{proof}[Proof of Theorem~\ref{thm:n3dm-gap}]
In the YES case, Lemmas~\ref{lem:n4-gap} and~\ref{lem:n3-compile-gap} give a perfect compiled numerical matching. Suppose the bounded source $H$ is a NO-instance and the compiled instance has a matching of size $N-d$. If $d<q$, Lemmas~\ref{lem:n3-compile-gap} and~\ref{lem:n4-gap} recover a matching of $H$ of size at least $q-d$; therefore $d\ge\gamma q$, since otherwise the recovered matching would have size greater than $(1-\gamma)q$. If $d\ge q$, the same inequality follows because $0<\gamma\le1$. By \eqref{eq:p-bounds}, \eqref{eq:r-bounds}, and \eqref{eq:N-size}, $N=p+r\le4p\le12q$, so $d\ge\gamma q\ge(\gamma/12)N$, which proves the gap with $\varepsilon_{\mathrm{N}}=\gamma/12$.

The bounded source has $O(q)$ edges, the four-dimensional weights are $O(q^3)$, and the compiled three-dimensional weights remain $O(q^3)$ on $O(q)$ items, so the construction has polynomial length even when every number is written in unary. The constant $\varepsilon_{\mathrm{N}}=\gamma/12$ compares a source defect of at least $\gamma q$ with the destination upper bound $N\le12q$; the factor twelve is a size-expansion bound, not a property of numerical magnitudes.
\end{proof}

		\subsection{Proofs of Lemmas~\ref{lem:target-structure}, \ref{lem:partial-recoloring}, and~\ref{lem:forward-partial}}\label{app:gap-structure}
		
		\begin{proof}[Proof of Lemma~\ref{lem:target-structure}]
			By Lemma~\ref{lem:no-carry}, a target equality holds coordinatewise, so the role-code sum of every target triple is $300$, and Lemma~\ref{lem:role-filter} restricts the pattern to $F_0,\ldots,F_9$. Part (a) is \eqref{eq:main-equivalence}. Part (b) is the group-coordinate argument of Appendix~\ref{app:exact-reverse}: for $F_1,F_2,F_3$ the two private coefficients are $\pm2$, forcing equal indices, and for $F_4,\ldots,F_9$ the coefficient triples $(2,1,-3)$, $(-2,1,1)$, $(2,-3,1)$ satisfy the hypotheses of Lemma~\ref{lem:two-moments}. Part (c) is the port-value computation \eqref{eq:f1-private-sum}--\eqref{eq:f23-private-sums}. Part (d) is the target-identity verification of Table~\ref{tab:pattern-identities} together with Lemma~\ref{lem:no-carry}. None of these arguments uses a degree assumption; they apply to each target triple individually.
		\end{proof}
		
		\begin{proof}[Proof of Lemma~\ref{lem:partial-recoloring}]
			Part (a) is immediate: an underlying occurrence has only the three copies $s^X,s^Y,s^Z$, each used at most once. For part (b), form the incidence bipartite multigraph whose left vertices are occurrences of $S$, whose right vertices are hyperedge occurrences, and whose edges are incidences. Its maximum degree is at most three, and every hyperedge vertex has degree exactly three. By K\H{o}nig's line-coloring theorem for bipartite multigraphs \cite{LovaszPlummer1986,Alon2003}, its edges admit a proper coloring with three colors $X,Y,Z$. At every hyperedge vertex the three incidences receive distinct colors, and at every item vertex no color is repeated. Replacing an incidence of color $R$ at $s$ by the physical copy $s^R$ produces a class-transversal partial matching using every physical item at most once. Note that the exact proof of Lemma~\ref{lem:copy-forgetting} needs only the regular degree-three case; approximation hardness needs the nonregular case because omitted triples create vertices of degree zero, one, or two, and K\H{o}nig's theorem covers exactly this generality, so the deficit analysis may be carried out after labels are forgotten and lifted back without additional loss.
		\end{proof}
		
		\begin{proof}[Proof of Lemma~\ref{lem:forward-partial}]
			For every group $i$, include two copies of each local pattern $F_1(i,i,i),F_2(i,i,i),F_3(i,i,i)$ and one copy of each of $F_4(i,i,i),\ldots,F_9(i,i,i)$. These are $12n$ legal filler hyperedges by Lemma~\ref{lem:target-structure}(d). Every private item then has degree three, and every port has degree two. Add one main hyperedge for every triple in the source matching; source item-disjointness implies that no port receives more than one main incidence, so the maximum incidence degree is at most three. Apply Lemma~\ref{lem:partial-recoloring}(b).
		\end{proof}
		
\subsection{Proofs of Lemma~\ref{lem:four-certificates} and Corollary~\ref{cor:one-port-deficit}}\label{app:gap-local}

Fix a group $i$ in a partial symmetric matching and define $x_{r,i}$ and $f_i$ as in Section~\ref{subsec:local-filler}. Reading the private-item incidences directly from \eqref{eq:role-patterns}, and using capacity three at each private occurrence, gives
\begin{equation}\label{eq:capacity-system}
\begin{aligned}
 &C_1:\ x_1+x_4\le3, &\; &C_2:\ x_1+x_5\le3, &\; &C_3:\ x_2+x_6\le3,\\
 &C_4:\ x_2+x_7\le3, & &C_5:\ x_3+x_8\le3, & &C_6:\ x_3+x_9\le3,\\
 &C_7:\ x_4+x_5+x_6\le3, & &C_8:\ x_4+x_7+x_8\le3, & &C_9:\ x_5+x_8+x_9\le3,\\
 &C_{10}:\ x_6+x_7+x_9\le3,
\end{aligned}
\end{equation}
with the group subscript $i$ suppressed. Lemma~\ref{lem:four-certificates} is proved by four explicit nonnegative linear combinations of $C_1,\ldots,C_{10}$, recorded in Table~\ref{tab:multiplier-certificates} as exact multiplier certificates that can be verified by direct multiplication.

\begin{table}[t]
\caption{Exact multiplier certificates for the local filler inequalities.\label{tab:multiplier-certificates} Each row is a complete, checkable proof certificate: multiply the ten capacity inequalities \eqref{eq:capacity-system} by the multipliers in the second column and add.}
\centering
\footnotesize
\begin{tabular}{@{}l l l r@{}}
\toprule
Derived inequality & Multipliers on $(C_1,\ldots,C_{10})$ & Coefficients on $(x_1,\ldots,x_9)$ & RHS\\
\midrule
$f_i\le12$ & $\frac13(2,1,1,2,2,1,1,0,1,1)$ & $(1,1,1,1,1,1,1,1,1)$ & 12\\
$f_i-x_1\le10$ & $\frac13(0,0,1,2,1,2,2,1,1,0)$ & $(0,1,1,1,1,1,1,1,1)$ & 10\\
$f_i-x_2\le10$ & $\frac13(1,2,0,0,2,1,1,1,0,2)$ & $(1,0,1,1,1,1,1,1,1)$ & 10\\
$f_i-x_3\le10$ & $\frac13(2,1,2,1,0,0,0,1,2,1)$ & $(1,1,0,1,1,1,1,1,1)$ & 10\\
\bottomrule
\end{tabular}
\end{table}

\begin{proof}[Proof of Lemma~\ref{lem:four-certificates}]
Multiply $C_1,\ldots,C_{10}$ by the nonnegative coefficient vectors in Table~\ref{tab:multiplier-certificates} and sum. The table records the resulting coefficient of every $x_j$ and the resulting right-hand side, so every displayed inequality is a direct nonnegative linear combination of valid capacity inequalities; no optimization result is quoted, and verifying the displayed products directly proves the four inequalities.
\end{proof}

\begin{proof}[Proof of Corollary~\ref{cor:one-port-deficit}]
By $f_i\le12$, the right-hand side of \eqref{eq:key-local} is nonnegative. If $x_{r,i}\ge2$, the left-hand side is zero. If $x_{r,i}<2$, the appropriate inequality $f_i-x_{r,i}\le10$ gives $12-f_i\ge2-x_{r,i}$.
\end{proof}

\subsection{Proof of Lemma~\ref{lem:defect-stability} (Defect Stability)}\label{app:gap-stability}

\begin{proof}[Proof of Lemma~\ref{lem:defect-stability}]
Forget the outer labels $X,Y,Z$ as in Lemma~\ref{lem:partial-recoloring}. We obtain a multiset $\mathcal{H}$ of $13n-d$ target hyperedges on $S$, with incidence degree at most three at every occurrence. Define the item deficit $\delta(s)=3-\degH(s)$ for $s\in S$. The available incidence capacity is $3|S|=39n$, whereas the selected hyperedges use $3(13n-d)=39n-3d$ incidences; hence
\begin{equation}\label{eq:total-deficit}
 \Delta:=\sum_{s\in S}\delta(s)=3d.
\end{equation}
By Lemma~\ref{lem:target-structure}, every selected hyperedge has a permitted main or filler pattern, every filler hyperedge is group-local on its private items, and the port-value restrictions hold edge by edge.

\emph{Local filler equations with deficits.} Fix a group $i$. For $r=1,\ldots,9$, let $x_{r,i}$ be the number of filler hyperedges of pattern $F_r$ whose private items lie in group $i$, and put $\delta_{\ell,i}=\delta(Q_{\ell,i})$ and $\Delta_i=\sum_{\ell=1}^{10}\delta_{\ell,i}$. The private-item incidence equations follow directly by counting the patterns in \eqref{eq:role-patterns}: each left-hand side is the degree of the corresponding private occurrence, namely three minus its deficit.
\begin{equation}\label{eq:deficit-system}
\begin{aligned}
 x_{1,i}+x_{4,i}&=3-\delta_{1,i}, &\qquad x_{1,i}+x_{5,i}&=3-\delta_{2,i},\\
 x_{2,i}+x_{6,i}&=3-\delta_{3,i}, & x_{2,i}+x_{7,i}&=3-\delta_{4,i},\\
 x_{3,i}+x_{8,i}&=3-\delta_{5,i}, & x_{3,i}+x_{9,i}&=3-\delta_{6,i},\\
 x_{4,i}+x_{5,i}+x_{6,i}&=3-\delta_{7,i}, & x_{4,i}+x_{7,i}+x_{8,i}&=3-\delta_{8,i},\\
 x_{5,i}+x_{8,i}+x_{9,i}&=3-\delta_{9,i}, & x_{6,i}+x_{7,i}+x_{9,i}&=3-\delta_{10,i}.
\end{aligned}
\end{equation}
\emph{Local filler shortfall.} Put $f_i=\sum_{r=1}^9x_{r,i}$. Nonnegativity of the deficits in \eqref{eq:deficit-system} gives the capacity inequalities \eqref{eq:capacity-system}. Applying Lemma~\ref{lem:four-certificates} and Corollary~\ref{cor:one-port-deficit}, proved in Appendix~\ref{app:gap-local}, yields
\begin{equation}\label{eq:local-positive-bound}
 f_i\le12,
 \qquad
 \pos{2-x_{r,i}}\le12-f_i
 \qquad(r=1,2,3).
\end{equation}
Moreover, multiplying the first six equations of \eqref{eq:deficit-system} by $\tfrac12$ and the last four by $\tfrac14$ and adding, every variable $x_{r,i}$ receives total coefficient one (a port-attaching pattern meets two of $Q_{1,i},\ldots,Q_{6,i}$, and a private-only pattern meets one of $Q_{1,i},\ldots,Q_{6,i}$ and two of $Q_{7,i},\ldots,Q_{10,i}$), so
\begin{equation}\label{eq:global-filler-bounds}
 12-f_i=\tfrac12\sum_{\ell=1}^{6}\delta_{\ell,i}+\tfrac14\sum_{\ell=7}^{10}\delta_{\ell,i}\le\tfrac12\Delta_i .
\end{equation}
Let $\Delta_Q=\sum_{i=1}^n\Delta_i$ be the total deficit on private items, let $f=\sum_if_i$ be the number of filler hyperedges, and put $g=12n-f=\sum_i(12-f_i)$; then $0\le g\le\tfrac12\Delta_Q$.

\emph{The number of main hyperedges.} Every selected hyperedge is either a main hyperedge or a filler hyperedge, and by Lemma~\ref{lem:target-structure}(b) every filler hyperedge is localized at exactly one group, so the number $h$ of main hyperedges satisfies
\begin{equation}\label{eq:h-lower}
 h=(13n-d)-f=n-d+g .
\end{equation}

\emph{Bounding repeated-value overuse.} For a numerical value $\alpha$, let $r_A(\alpha)$ be its multiplicity in the source multiset $A$, and let $\mu_A(\alpha)$ be the number of selected main hyperedges whose $P_1$-incidence represents $\alpha$. By the value-locality statement in Lemma~\ref{lem:target-structure}(c), every selected $F_1$ filler incidence attached to a private group with $a_i=\alpha$ uses a $P_1$-port of the same value. Capacity over all $P_1$-ports of value $\alpha$ gives $\mu_A(\alpha)+\sum_{i:a_i=\alpha}x_{1,i}\le3r_A(\alpha)$; subtracting $r_A(\alpha)$ and taking positive parts yields
\[
 \pos{\mu_A(\alpha)-r_A(\alpha)}\le\sum_{i:a_i=\alpha}\pos{2-x_{1,i}} .
\]
Summing over $\alpha$ and applying \eqref{eq:local-positive-bound}, the total $A$-value overuse satisfies
\begin{equation}\label{eq:EA-bound}
 E_A:=\sum_\alpha\pos{\mu_A(\alpha)-r_A(\alpha)}
 \le\sum_i\pos{2-x_{1,i}}
 \le\sum_i(12-f_i)=g,
\end{equation}
and the identical argument for $(P_2,F_2)$ and $(P_3,F_3)$ gives $E_B\le g$ and $E_C\le g$, so $E_A+E_B+E_C\le3g$. (A main hyperedge records numerical values, whereas a source matching uses labeled occurrences; the quantities $E_A,E_B,E_C$ control source-value capacity overuse, and bounding them is what turns a value-level decoding into an occurrence-level matching.  A group may contribute to all three overuse sums, which accounts for the factor three in this bound.)

\emph{Repairing the main hyperedges.} Starting with the selected main hyperedges, repeatedly choose a role-value pair whose current multiplicity exceeds its multiplicity in the corresponding source multiset, and delete one main hyperedge containing that role-value pair. A deletion does not increase any overuse and reduces the total overuse by at least one, so at most $E_A+E_B+E_C$ main hyperedges are deleted. By \eqref{eq:h-lower}, $g\le\tfrac12\Delta_Q\le\tfrac12\Delta$, and \eqref{eq:total-deficit}, the number of surviving main hyperedges is at least
\begin{equation}\label{eq:surviving-main}
 h-(E_A+E_B+E_C)\ge n-d+g-3g=n-d-2g\ge n-d-\Delta=n-4d .
\end{equation}
In the surviving family, every numerical value is used no more often in each role than it occurs in the corresponding source multiset, so equal-valued main incidences can be assigned injectively to labeled source occurrences of that value. Every surviving main hyperedge satisfies the source target equation by Lemma~\ref{lem:target-structure}(a), and the assigned triples are pairwise source-item-disjoint, forming a feasible \NthreeDM matching. If $n-4d<0$, the empty matching gives the stated maximum with zero. Classification, counting, deletion, and assignment are all polynomial-time operations.
\end{proof}

\subsection{Proof of Theorem~\ref{thm:main-gap}}\label{app:gap-main}

\begin{proof}[Proof of Theorem~\ref{thm:main-gap}]
Take an instance from Theorem~\ref{thm:n3dm-gap} with $n$ items in each source class and apply the symmetric construction; the output has $M=13n$ items in each class. If the source is a YES-instance, it has a perfect numerical matching, so Lemma~\ref{lem:forward-partial} gives $\OPT_{\mathrm{SN}}=13n=M$. Suppose the source is a NO-instance, so $\OPT_{\mathrm{N}}\le(1-\varepsilon_{\mathrm{N}})n$. %
If the symmetric instance had a matching of size $13n-d$ with $d<(\varepsilon_{\mathrm{N}}/4)n$, then Lemma~\ref{lem:defect-stability} would recover a source matching of size $n-4d>(1-\varepsilon_{\mathrm{N}})n$, a contradiction. Therefore $d\ge(\varepsilon_{\mathrm{N}}/4)n$, and since $M=13n$,
\[
 \OPT_{\mathrm{SN}}\le13n-\frac{\varepsilon_{\mathrm{N}}}{4}n=\Bigl(1-\frac{\varepsilon_{\mathrm{N}}}{52}\Bigr)M,
\]
so one may take $\varepsilon_{\mathrm{SN}}=\varepsilon_{\mathrm{N}}/52=\gamma/624$, as in \eqref{eq:epsilon-SN}.

It remains to verify the numerical size. The source instances from Theorem~\ref{thm:n3dm-gap} have $n=O(q)$ and largest number $O(q^3)$. In the symmetric construction, the role coordinate is constant, the source coordinate is $O(q^3)$, and the two group coordinates are $O(n)$ and $O(n^2)$; the shifts and the no-carry base $L$ may therefore be chosen as $O(q^3)$. Each encoded item weight and the target are $O(L^4)=O(q^{12})$, and there are $O(q)$ items. Thus the unary output length and the construction time are polynomial in $q$.
\end{proof}

		\subsection{Proofs of Corollary~\ref{cor:no-ptas} and Proposition~\ref{prop:apx-membership}}\label{app:gap-transfer}

		\begin{proof}[Proof of Corollary~\ref{cor:no-ptas}]
			Suppose a PTAS exists. Run it with an accuracy parameter $\delta$ satisfying $0<\delta<\varepsilon_{\mathrm{SN}}$. On a YES-instance of Theorem~\ref{thm:main-gap}, it returns a matching of size at least $(1-\delta)M>(1-\varepsilon_{\mathrm{SN}})M$; on a NO-instance, no matching exceeds $(1-\varepsilon_{\mathrm{SN}})M$. Comparing the returned value with this threshold solves the NP-hard promise problem in polynomial time. Hence no PTAS exists unless $\mathrm{P}=\mathrm{NP}$, and in particular there is a constant $\rho>1$ for which no polynomial-time $\rho$-approximation exists unless $\mathrm{P}=\mathrm{NP}$.
		\end{proof}
		
		\begin{proof}[Proof of Proposition~\ref{prop:apx-membership}]
			Enumerate all class-transversal triples whose weights sum to the target, and greedily construct any maximal family $\mathcal{M}_G$ of pairwise item-disjoint legal triples. Let $\mathcal{M}^\star$ be an optimum matching. By maximality, every triple in $\mathcal{M}^\star$ intersects at least one triple in $\mathcal{M}_G$; charge it to one such greedy triple. A greedy triple has three items, and because $\mathcal{M}^\star$ is a matching, at most one optimum triple can contain each item, so at most three optimum triples are charged to a greedy triple, giving $|\mathcal{M}^\star|\le3|\mathcal{M}_G|$. There are at most $M^3$ candidate triples, so the algorithm is polynomial.
		\end{proof}
		
		\section{Proofs for Section~\ref{sec:lred}: \MaxSNthreeDM}\label{app:lred}
		
		This appendix proves the exact affine behavior of the separated symmetric construction (Lemmas~\ref{lem:overuse-bound} and~\ref{lem:repair} and Theorem~\ref{thm:symmetric-affine}) and assembles the proof of Theorem~\ref{thm:main-lred} with its consequences. It begins with the proofs for the source normalization, the pair compiler, and the separation, and it ends with the proof of Proposition~\ref{prop:NoLRed}.
		
\subsection{Proofs for the Source Normalization, the Pair Compiler, and the Separation}\label{app:lred-compiler}

\begin{proof}[Proof of Lemma~\ref{lem:pbound}]
Take any maximal source matching $M$. Every unselected edge intersects at least one edge of $M$, or else it could be added. A selected edge $e=(u,v,w)$ intersects at most $(\deg(u)-1)+(\deg(v)-1)+(\deg(w)-1)\le6$ other edges, so it accounts for itself and at most six unselected edges. The $|M|$ selected edges account for all $p$ edges, whence $p\le7|M|\le7k^\star$. (Conflicting edges may be counted more than once, so the proof only overestimates $p$; tightness is irrelevant, since the L-reduction needs only a constant independent of the instance.)
\end{proof}

The weights of the pair compiler of Section~\ref{subsec:lred-compiler} are as follows.

Weights are assigned as six-dimensional signed vectors in the coordinate order $(\lambda,u,u^2,v,v^2,w)$ with vector target $\mathbf{0}$, per Table~\ref{tab:compiler-vectors}. The first coordinate is a role filter: among the twelve class-respecting role combinations, exactly the three intended types have zero $\lambda$-sum (the full audit is Table~\ref{tab:compiler-role-audit}). The remaining coordinates synchronize the indices by the same two-moment principle as Lemma~\ref{lem:two-moments} and identify the chosen source edge.

\begin{table}[t]
\caption{Six-coordinate pair compiler.\label{tab:compiler-vectors}}
\centering
\small
\begin{tabular}{@{}c c c@{\qquad\qquad}c c c@{}}
\toprule
Item & Class & Vector & Item & Class & Vector\\
\midrule
$A_i$ & $X_N$ & $(0,-i,-i^2,0,0,0)$ & $F_{ij}$ & $Y_N$ & $(-1,-2i,-2i^2,-2j,-2j^2,0)$\\
$L_{ij}$ & $X_N$ & $(1,i,i^2,j,j^2,0)$ & $R_{ij}$ & $Z_N$ & $(0,i,i^2,j,j^2,0)$\\
$B_j$ & $Y_N$ & $(0,0,0,-j,-j^2,0)$ & $D_{ijk}$ & $Z_N$ & $(-2,-i,-i^2,-j,-j^2,-k)$\\
$C_k$ & $Y_N$ & $(1,0,0,0,0,k)$ & & & \\
\bottomrule
\end{tabular}
\end{table}

\begin{lemma}[Exact vector triple characterization]\label{lem:compiler-characterization}
A class-transversal compiler triple has vector sum $\mathbf{0}$ if and only if it is one of the triples in \eqref{eq:intended-triples}.
\end{lemma}

\begin{table}[t]
\caption{Audit of all twelve class-respecting role combinations of the pair compiler.\label{tab:compiler-role-audit} A zero role ($\lambda$-coordinate) sum occurs exactly for the three intended types.}
\centering
\small
\resizebox{\linewidth}{!}{%
\begin{tabular}{@{}ccc r c@{\qquad}ccc r c@{}}
\toprule
$X_N$ & $Y_N$ & $Z_N$ & Role sum & Status & $X_N$ & $Y_N$ & $Z_N$ & Role sum & Status\\
\midrule
$A$&$B$&$R$&$0$&intended left & $L$&$B$&$R$&$1$&excluded\\
$A$&$B$&$D$&$-2$&excluded & $L$&$B$&$D$&$-1$&excluded\\
$A$&$C$&$R$&$1$&excluded & $L$&$C$&$R$&$2$&excluded\\
$A$&$C$&$D$&$-1$&excluded & $L$&$C$&$D$&$0$&intended right\\
$A$&$F$&$R$&$-1$&excluded & $L$&$F$&$R$&$0$&intended fallback\\
$A$&$F$&$D$&$-3$&excluded & $L$&$F$&$D$&$-2$&excluded\\
\bottomrule
\end{tabular}}
\end{table}

The vectors are scalarized by coordinate shifts and a no-carry base exactly as in Section~\ref{subsubsec:encoding}. For each coordinate $q\in\{0,1,\ldots,5\}$, choose $D_q\ge\max\{0,-\min_s\omegavec_q(s)\}$ over all compiler items $s$, define shifted digits $\overline{\omegavec}_q(s)=\omegavec_q(s)+D_q$ and shifted target digits $3D_q$, and choose an integer base
\begin{equation}\label{eq:compiler-base}
 L_N>\max_q\{3D_q,\ 3\max_s\overline{\omegavec}_q(s)\},
\end{equation}
setting $W_N(s)=\sum_{q=0}^{5}\overline{\omegavec}_q(s)L_N^q$ and $T_N=\sum_{q=0}^{5}3D_qL_N^q$. Choosing $D_0$ one unit larger than necessary makes every least-significant digit, and hence every item weight, positive.

\begin{lemma}[Compiler no-carry equivalence]\label{lem:compiler-no-carry}
For every class-transversal triple $(x,y,z)$, $W_N(x)+W_N(y)+W_N(z)=T_N$ if and only if $\omegavec(x)+\omegavec(y)+\omegavec(z)=\mathbf{0}$.
\end{lemma}

With $q_0=\max\{a,b,c,p\}$, every signed coordinate in Table~\ref{tab:compiler-vectors} has magnitude $O(q_0^2)$, the shifts and $L_N$ are $O(q_0^2)$, and every encoded weight and the target are $O(L_N^6)=O(q_0^{12})$; because isolated vertices were deleted, $q_0\le p$ for a nonempty source, so the compiler is polynomial under unary encoding. 

\begin{proof}[Proof of Lemma~\ref{lem:compiler-characterization}]
By Table~\ref{tab:compiler-role-audit}, only the role types $(A,B,R)$, $(L,C,D)$, and $(L,F,R)$ can have zero first coordinate. For $(A_i,B_j,R_{i'j'})$, the next four coordinates give $-i+i'=0$, $-i^2+(i')^2=0$, $-j+j'=0$, $-j^2+(j')^2=0$, so $i=i'$ and $j=j'$, giving exactly $T^L_{ij}$. For $(L_{ij},C_k,D_{i'j'k'})$, the coordinate equations give $i=i'$, $j=j'$, and $k=k'$, with the square coordinates providing an independent check; this is exactly $T^R_{ijk}$ for an existing edge item $D_{ijk}$.

Finally, consider $(L_{ij},F_{i'j'},R_{i''j''})$. The two $u$-coordinates give $i-2i'+i''=0$ and $i^2-2(i')^2+(i'')^2=0$. The first equality says $i+i''=2i'$; hence
\[
 (i-i')^2+(i''-i')^2
 =i^2+(i'')^2-2i'(i+i'')+2(i')^2
 =2(i')^2-4(i')^2+2(i')^2=0.
\]
Both squares vanish, so $i=i'=i''$, and the same argument in the $v$-coordinates gives $j=j'=j''$; the triple is exactly $T^F_{ij}$. (The linear equation $i+i''=2i'$ alone permits different indices in arithmetic progression; the square equation rules out that splicing by forcing zero variance, by the same two-moment principle as Lemma~\ref{lem:two-moments}.) Direct addition verifies that every intended triple has vector sum zero.
\end{proof}

\begin{proof}[Proof of Lemma~\ref{lem:compiler-no-carry}]
Every sum of three shifted item digits and every target digit is strictly smaller than $L_N$ by \eqref{eq:compiler-base}, so no carry occurs; equality of the scalar integers is equivalent to equality in all six shifted coordinates, and subtracting $3D_q$ recovers the signed vector equations.
\end{proof}

\begin{proof}[Proof of Lemma~\ref{lem:compiler-forward}]
For every selected edge $(u_i,v_j,w_k)$, select $T^L_{ij}$ and $T^R_{ijk}$. For every represented pair $(i,j)$ not used by a selected source edge, select $T^F_{ij}$. A source matching does not use the same $u_i$, $v_j$, or $w_k$ twice, and it cannot contain two edges with the same pair $(i,j)$, so all selected compiler items are disjoint. There are $2k$ triples for completed pairs and $r-k$ fallback triples, for a total of $r+k$.
\end{proof}

\begin{proof}[Proof of Lemma~\ref{lem:complete-pair-decoder}]
By Lemma~\ref{lem:compiler-characterization}, every selected triple is associated with a unique represented pair. For a fixed pair, the shared item $R_{ij}$ prevents selecting two left triples, the shared item $L_{ij}$ prevents selecting two right triples, and the fallback triple uses both $L_{ij}$ and $R_{ij}$ and therefore cannot coexist with either side. Thus a pair contributes at most two selected triples, and it contributes two exactly when it is complete. Let $c$ be the number of complete pairs and $a'$ the number of pairs contributing at least one triple; then $s=a'+c\le r+c$, so $c\ge s-r$. For each complete pair, output the source edge identified by its right triple. Distinct complete pairs use distinct $A_i$ and $B_j$ items in their left triples and distinct $C_k$ items in their right triples, so the decoded source edges are pairwise vertex-disjoint.
\end{proof}

\begin{proof}[Proof of Theorem~\ref{thm:compiler-identity}]
Lemma~\ref{lem:compiler-forward} gives $\OPT_{\mathrm{N}}\ge r+k^\star$. If a numerical solution has size $s$, Lemma~\ref{lem:complete-pair-decoder} gives a source matching of size at least $s-r$, so $s-r\le k^\star$ and $s\le r+k^\star$. Taking the maximum over $s$ proves equality.
\end{proof}

\begin{proof}[Proof of Lemma~\ref{lem:separation}]
A class-transversal triple containing an occurrence of weight $\barrier=T_N+1$ has total weight greater than $T_N$, because all other weights are positive. Therefore every legal separated triple uses one original nonbarrier item from each numerical class, and those triples are exactly the legal triples of the padded compiler instance; conversely, every compiler triple appears unchanged among the separated nonbarrier items, so the optimum is preserved. Equations \eqref{eq:separation} place nonbarrier items in only one coordinate of each group; a group generated from a padding item may have no coordinate that can occur in a legal triple.
\end{proof}

		\subsection{Proofs of Lemmas~\ref{lem:overuse-bound}--\ref{lem:repair} and Theorem~\ref{thm:symmetric-affine}}\label{app:lred-affine}
		
		\begin{proof}[Proof of Lemma~\ref{lem:overuse-bound}]
			Fix a first-class value $\alpha$. By the value-locality part of Lemma~\ref{lem:target-structure}(c), every $F_1$ filler localized at a group in $G_X$ with first value $\alpha$ uses a $P_1$-port of value $\alpha$. The total incidence capacity of those $r_X(\alpha)$ ports is $3r_X(\alpha)$; hence
			\[
			\mu_X(\alpha)+\sum_{i\in G_X:\,a_i=\alpha}x_{1,i}\le3r_X(\alpha).
			\]
			Subtracting $r_X(\alpha)$, taking positive parts, and using $\pos{\sum_i z_i}\le\sum_i\pos{z_i}$ gives
			\[
			\pos{\mu_X(\alpha)-r_X(\alpha)}\le\sum_{i\in G_X:\,a_i=\alpha}\pos{2-x_{1,i}}.
			\]
			Summing over $\alpha$ and applying Corollary~\ref{cor:one-port-deficit},
			\[
			E_X\le\sum_{i\in G_X}\pos{2-x_{1,i}}\le\sum_{i\in G_X}(12-f_i),
			\]
			and analogously $E_Y\le\sum_{i\in G_Y}(12-f_i)$ and $E_Z\le\sum_{i\in G_Z}(12-f_i)$. The group sets are disjoint by Lemma~\ref{lem:separation}, and every term $12-f_i$ is nonnegative by Lemma~\ref{lem:four-certificates}; therefore
			\[
			E_X+E_Y+E_Z\le\sum_{i\in G_X\cup G_Y\cup G_Z}(12-f_i)\le\sum_{i=1}^{n}(12-f_i)=12n-f.
			\]
			(In the more general grouped construction of Section~\ref{sec:gap}, the same group could appear in all three sums, and its quantity $12-f_i$ could be charged two or three times. Here a group has at most one useful port, so the sets $G_X,G_Y,G_Z$ are disjoint. This is the only point in the proof where one-live separation is used, but it is decisive.)
		\end{proof}
		
		\begin{proof}[Proof of Lemma~\ref{lem:repair}]
			While some role-value pair is used more often than its source multiplicity, delete one main hyperedge containing that role-value pair. Deletion cannot increase any positive overuse and decreases the chosen positive overuse by one, so no more than the initial total $E_X+E_Y+E_Z$ deletions occur. After termination, every value is requested no more often in each role than it occurs in the corresponding source class; assign equal-valued main incidences injectively to the labeled source occurrences. Every surviving main hyperedge satisfies the numerical target equation by Lemma~\ref{lem:target-structure}(a), and no main hyperedge can contain the barrier value $T_N+1$, since all source values are positive and the target is $T_N$. Therefore the assigned triples use only genuine padded-compiler items and form a feasible matching.
		\end{proof}
		
		\begin{proof}[Proof of Theorem~\ref{thm:symmetric-affine}]
			By Lemmas~\ref{lem:overuse-bound} and~\ref{lem:repair}, the number of surviving main hyperedges is at least $h-(E_X+E_Y+E_Z)\ge h-(12n-f)=v-12n$; if this bound is negative, return the empty matching. This proves the decoder bound and implies $v\le12n+\OPT_{\mathrm{N}}$ for every symmetric solution. Conversely, Lemma~\ref{lem:forward-partial} extends every numerical matching of size $s$ to a symmetric matching of size $12n+s$; applying this to an optimum numerical matching proves equality in \eqref{eq:sym-affine}.
		\end{proof}
		
		\subsection{Proof of Theorem~\ref{thm:main-lred} and Consequences}\label{app:lred-main}
		
		\begin{proof}[Proof of Theorem~\ref{thm:main-lred}]
			The instance map is the pipeline of Section~\ref{subsec:lred-final}; it and the combined decoder are polynomial by the construction. The first L-inequality is \eqref{eq:alpha764}: $\OPT_{\mathrm{SN}}=36m+r+k^\star\le108p+p+k^\star=109p+k^\star\le109(7k^\star)+k^\star=764k^\star$, using \eqref{eq:m-bound}, $r\le p$, and Lemma~\ref{lem:pbound}. Table~\ref{tab:constant-ledger} records this substitution chain as a ledger, read from top to bottom: the first rows bound the sizes of the compiler and the symmetric scaffold, the source-size row converts the edge count into a multiple of the source optimum, and the remaining rows substitute those bounds into the destination optimum. The value $764$ is therefore a conservative, transparent constant obtained from earlier inequalities, not an optimized feature of the construction.
			
			\begin{table}[t]
				\centering
				\caption{Constant ledger.}\label{tab:constant-ledger}
				\renewcommand{\arraystretch}{1.15}
				\begin{tabular}{@{}p{0.28\textwidth}p{0.22\textwidth}p{0.42\textwidth}@{}}
					\toprule
					Quantity & Bound or identity & Reason\\
					\midrule
					Represented pairs & $r\le p$ & Every represented pair occurs in at least one edge\\
					Compiler class size & $m\le3p$ & $|X_N|\le2p$, $|Y_N|\le3p$, $|Z_N|\le2p$\\
					Separated groups & $n=3m$ & One first-, one second-, and one third-role group per padded index\\
					Symmetric scaffold & $12n=36m$ & Twelve canonical fillers per separated group\\
					Source size & $p\le7k^\star$ & Maximal matching in degree at most three\\
					Destination optimum & $36m+r+k^\star$ & Two exact affine identities\\
					First L-bound & $\le108p+p+k^\star$ & Substitute $m\le3p$ and $r\le p$\\
					Final first L-bound & $\le764k^\star$ & $109p+k^\star\le109(7k^\star)+k^\star$\\
					Second L-bound & $k^\star-k_Y\le\OPT_{\mathrm{SN}}-v$ & Offset $\Gamma=36m+r$ cancels\\
					\bottomrule
				\end{tabular}
			\end{table}

			For the second inequality, given a symmetric solution $Y$ of value $v$, first apply Theorem~\ref{thm:symmetric-affine} to obtain a padded compiler matching of size $s\ge\max\{0,v-36m\}$, then apply Lemma~\ref{lem:complete-pair-decoder}; the final source matching has value $k_Y\ge\max\{0,v-36m-r\}=\max\{0,v-\Gamma\}$. If $v\ge\Gamma$, then
			\[
			k^\star-k_Y\le k^\star-(v-\Gamma)=\Gamma+k^\star-v=\OPT_{\mathrm{SN}}-v.
			\]
			If $v<\Gamma$, then $k_Y\ge0$ and $k^\star-k_Y\le k^\star<\Gamma+k^\star-v=\OPT_{\mathrm{SN}}-v$. Therefore $k^\star-k_Y\le\OPT_{\mathrm{SN}}-v$ in both cases, which is \eqref{eq:beta1} and gives $\beta=1$.
			
			If $E=\varnothing$, then $k^\star=0$; map the instance to a fixed symmetric instance with one item of weight $1$ in each class and target $4$. Its optimum is zero, the only feasible destination solution is empty, and the decoder returns the empty source matching, so both L-inequalities hold. This separate branch is necessary because an affine construction with a positive fixed scaffold could not satisfy \eqref{eq:lred1} when the source optimum is zero.
			
			For the unary size, the pair compiler uses $O(p)$ items and six coordinates of magnitude $O(p^2)$, so its scalar weights and target are $O(p^{12})$; padding and separation create $n=3m=O(p)$ numerical groups and use only the barrier value $T_N+1=O(p^{12})$. In the symmetric construction, every source-coordinate expression is a fixed linear combination of $a_i,b_i,c_i,t$, hence of magnitude $O(p^{12})$, and the group and group-square coordinates are $O(p)$ and $O(p^2)$, so the symmetric no-carry base can be chosen as $O(p^{12})$ and four digits give final item weights and target of size $O(p^{48})$ on $13n=O(p)$ items per class. The unary output length is therefore polynomial in $p$, and all arithmetic uses polynomially many bits. Thus the displayed maps form the claimed L-reduction with $\alpha=764$ and $\beta=1$. Since \MaxThreeDMThree is MAX SNP-complete under L-reductions, the destination is MAX SNP-hard under L-reductions. The two inequalities also give a PTAS-reduction, so the APX-hardness of the source under PTAS-reductions transfers to the destination. Together with Proposition~\ref{prop:apx-membership}, this gives APX-completeness under PTAS-reductions.
		\end{proof}
		
		\begin{corollary}[Explicit PTAS transfer]\label{cor:ptas-transfer}
			If a polynomial-time algorithm returns, for every $\delta>0$, a symmetric solution of value at least $(1-\delta)\OPT_{\mathrm{SN}}$, then the decoder returns a source solution of value at least $(1-764\delta)k^\star$. Consequently, choosing $\delta=\varepsilon/764$ gives a PTAS-reduction.
		\end{corollary}
		
		\begin{proof}
			By the second L-inequality and then the first, $k^\star-k_Y\le\OPT_{\mathrm{SN}}-v\le\delta\,\OPT_{\mathrm{SN}}\le764\delta k^\star$.
		\end{proof}

\subsection{Proof of Proposition~\ref{prop:NoLRed}}\label{app:lred-nolred}

\begin{proof}[Proof of Proposition~\ref{prop:NoLRed}]
Consider the auxiliary maximization problem $\mathcal Q$ whose instance is
a Boolean formula $\varphi$ in conjunctive normal form.  Every truth
assignment $a$ to its variables is feasible, and its objective is
\begin{equation}\label{eq:apx28-two-valued-source}
 \val_{\mathcal Q}(\varphi,a)=
 \begin{cases}
  2,&\text{if $a$ satisfies $\varphi$},\\
  1,&\text{otherwise}.
 \end{cases}
\end{equation}
Assignments have polynomial length, and feasibility and objective evaluation
are polynomial-time computable.  Returning any assignment gives a
$2$-approximation, since every feasible value is at least $1$ and the optimum
is at most $2$.  Thus $\mathcal Q\in\APX$, even with a constant bound on its
positive integer objective.  Moreover,
\[
 \OPT_{\mathcal Q}(\varphi)=2
 \quad\Longleftrightarrow\quad
 \varphi\text{ is satisfiable}.
\]

Suppose that $\mathcal Q$ has an L-reduction to \MaxSNthreeDM, with instance
map $f$, solution map $g$, and fixed constants $\alpha,\beta>0$.
Write $J=f(\varphi)$.  The first L-inequality, \eqref{eq:lred1}, gives
\begin{equation}\label{eq:apx28-constant-optimum}
 \OPT_{\mathrm{SN}}(J)
 \le \alpha\OPT_{\mathcal Q}(\varphi)
 \le 2\alpha.
\end{equation}
Choose the fixed integer $C=\lceil2\alpha\rceil$.  It is independent of
$\varphi$.

We can find an exact optimum of every such image $J$ in polynomial time.
Indeed, let $M$ be the number of explicitly listed item occurrences in each
class of $J$, and let $\ell$ be the encoding length of $J$.  There are at
most $M^3$ class-transversal triples.  Enumerate them and retain those whose
weights sum to the target.  Next enumerate every subset of at most $C$
retained triples, including the empty subset, and test whether its triples
are pairwise item-disjoint.  Keep a feasible subset of largest cardinality.
This considers at most
\[
 \sum_{j=0}^{C}(M^3)^j
 \le (C+1)(1+M^3)^C
\]
candidates and takes $(M+1)^{O(C)}\operatorname{poly}(\ell)$ time.
Because $C$ is fixed, and $f$ has polynomial output length, this is
polynomial in the encoding length of $\varphi$.  Checking target sums is
polynomial-time even when the weights are binary encoded.  Equal numerical
values do not affect the enumeration: item occurrences retain their
distinct labels.  By \eqref{eq:apx28-constant-optimum}, an optimal matching
has at most $C$ triples, so the procedure returns a true optimum $Y^\star$
of $J$.

Apply the solution map to this optimum.  The second L-inequality,
\eqref{eq:lred2}, implies
\begin{equation}\label{eq:apx28-exact-decoding}
 \begin{split}
 0&\le
 \OPT_{\mathcal Q}(\varphi)
 -\val_{\mathcal Q}\bigl(\varphi,g(\varphi,Y^\star)\bigr)\\
 &\le
 \beta\bigl(\OPT_{\mathrm{SN}}(J)-|Y^\star|\bigr)=0.
 \end{split}
\end{equation}
Consequently, the decoded assignment is optimal for $\mathcal Q$.
Evaluating whether it satisfies $\varphi$ decides satisfiability in
polynomial time.  Since satisfiability is NP-complete
\cite{GareyJohnson1979}, this implies $\mathrm{P}=\mathrm{NP}$.
The source objective already lies in $\{1,2\}$, which proves the assertion
for polynomially bounded source objectives as well.
\end{proof}

\paragraph{Scope of the obstruction}
The enumeration in the proof is polynomial because its exponent depends
only on a fixed reduction constant.  It does not claim a polynomial-time
exact algorithm when the matching optimum is unrestricted.  The argument
uses both requirements of an L-reduction: the first forces a bounded source
optimum to map to a bounded destination optimum, and the second forces an
exact destination solution to decode to an exact source solution.  It does
not depend on symmetry, on an upper bound for the numerical weights, or on
the image family produced by the current construction.  Thus it also
applies to any restricted family of \MaxSNthreeDM instances.  In particular,
neither a different unary encoding nor a different numerical gadget can
avoid the obstruction while retaining the same optimization problem and
the standard L-reduction requirements.

		\section[Proofs for the Other Class-Symmetric Problems]{Proofs for the Other Class-Symmetric Problems}\label{app:sym3part}
		
		This appendix contains the proofs for the transfer principle and the unlabeled problems (Proposition~\ref{prop:transfer}, Lemma~\ref{lem:consistency}, Theorem~\ref{thm:sym3part}, Corollary~\ref{cor:replicas}, and Proposition~\ref{prop:impact-window}), for $k$ identical classes (Theorem~\ref{th:arity}, Lemma~\ref{lem:replication}, and Proposition~\ref{prop:k-approx}), for job rotation and bag constraints (Theorem~\ref{thm:jobrot} and Corollary~\ref{cor:bags}), and for three-dimensional matching and triangle packing (Theorems~\ref{th:graph} and~\ref{thm:graph-apx} and Corollary~\ref{cor:cs3dm}).
		
\subsection{Proof of Proposition~\ref{prop:transfer} (Copies versus Classes)}\label{app:transfer}

\begin{proof}[Proof of Proposition~\ref{prop:transfer}]
(ii)$\Rightarrow$(i): assign the class-$c$ copy of $\alpha_j$ to a distinct one of the $k$ copies of $\alpha_j$ in $X_{(k)}$; item-disjoint class-transversal $k$-tuples then become pairwise disjoint sub-multisets with the same value sums.

(i)$\Rightarrow$(ii): suppose $h$ pairwise disjoint sub-multisets are selected. A value $v$ of multiplicity $m_v$ among $\alpha_1,\ldots,\alpha_n$ has $km_v$ copies in $X_{(k)}$, of which the selection uses some $\mu_v\le km_v$; distribute the used copies among the $m_v$ indices carrying value $v$ so that each index supplies at most $k$ copies, which is possible because $\mu_v\le km_v$. Form the bipartite multigraph $H$ whose left vertices are the indices $j\in\{1,\ldots,n\}$, whose right vertices are the $h$ selected sub-multisets, and which has one edge for every allocated copy. Every right vertex has degree exactly $k$ and every left vertex degree at most $k$, so by K\H{o}nig's line-coloring theorem for bipartite multigraphs \cite{LovaszPlummer1986,Alon2003} the edges of $H$ admit a proper $k$-coloring with colors $\{1,\ldots,k\}$. Properness of the coloring is used at both kinds of vertices, and this is the heart of the argument. At each right vertex, the $k$ incident edges receive $k$ distinct colors, so every selected sub-multiset receives exactly one element of each color and becomes class-transversal. At each left vertex $j$, the incident edges likewise receive pairwise distinct colors, so index $j$ has \emph{at most one} edge of each color $c$; assigning the class-$c$ copy of $\alpha_j$ to the sub-multiset joined to $j$ by its color-$c$ edge is therefore well defined and uses each labeled copy at most once, which is precisely the item-disjointness required in (ii). The resulting $h$ class-transversal $k$-tuples have the same value sums as the sub-multisets they came from. Bipartite edge coloring is polynomial, and so is the whole conversion. For $k=3$, this is Lemma~\ref{lem:partial-recoloring} applied with $S=\{1,\ldots,n\}$ and the allocated triples as target hyperedges; we have given the argument in general form because it does not depend on $k$.
\end{proof}

		\subsection{Proof of Lemma~\ref{lem:consistency}}\label{app:consistency}
		
Call an \SNthreeDM instance with common class multiset $W$ of size $M$ and target $K$ \emph{consistent} if $MK=3\sum_{u}W(u)$; inconsistent instances are trivially infeasible, because a perfect matching sums all occurrences. Under Proposition~\ref{prop:transfer} with $k=3$ and $A:=W$, a consistent \SNthreeDM instance and the \Symthreepart instance on $A$ have the same numbers, the same forced target, and, by the proposition, the same maximal number of disjoint target triples. The proof of Theorem~\ref{thm:sym3part} therefore reduces to showing that the hard instances produced by Theorems~\ref{thm:main-exact}--\ref{thm:main-lred} are, or can be made, consistent. The following lemma isolates the required identity; its proof, a direct computation with Table~\ref{tab:role-data}, follows.

\begin{lemma}[Consistency of the constructions]\label{lem:consistency}
\textnormal{(a)} Let $I^\star$ be the symmetric instance constructed in Section~\ref{subsec:exact-construction} from a numerical instance with groups $(a_i,b_i,c_i)$, $i=1,\ldots,n$, and target $t$. Then
\[
 3\sum_{u\in S}W(u)-13n\,K^\star \;=\; 3L\sum_{i=1}^{n}\bigl(a_i+b_i+c_i-t\bigr),
\]
where $L$ is the encoding base; in particular, $I^\star$ is consistent if and only if the numerical source satisfies $\sum_i(a_i+b_i+c_i)=nt$. \textnormal{(b)} Every compiled \MaxNthreeDM instance of Section~\ref{subsec:n3dm-gap} and Appendix~\ref{app:gap-chain} satisfies $\sum_x W_N(x)=N\,T_N'$, summed over all $3N$ items, for every source hypergraph.
\end{lemma}

		\begin{proof}[Proof of Lemma~\ref{lem:consistency}]
(a) The identity is an equality of integers, and by \eqref{eq:explicit-weights} both sides are linear combinations of the unshifted coordinates and the shifts with the fixed weights $1,L,L^2,L^3$; it therefore suffices to compare, coordinate by coordinate, the total coefficient of each power of $L$ on the two sides. No digit or no-carry property of the global sum is used (the base was chosen for triples, not for sums of $13n$ weights). In the role coordinate, the thirteen role codes of Table~\ref{tab:role-data} sum to $(31+8+261)+(184+85+177+115+23+16+27+89+188+96)=300+1000=1300$ in every group, so $3\sum_u\rho(u)=3\cdot1300n=13n\cdot300$, matching the role digit of $13nK^\star$ exactly. The three shift constants contribute $3\cdot13n\,D_q=13n\cdot3D_q$ in each coordinate and likewise cancel. In the two locality coordinates, the group coefficients of Table~\ref{tab:role-data} sum to $0+\bigl(2-2-2+2+2-2+1-3+1+1\bigr)=0$, so the group and group-square contributions of each group vanish on both sides. In the source coordinate, summing the expressions $\eta_{R,i}$ of Table~\ref{tab:role-data} over the thirteen roles of group $i$ amounts to summing four coefficient columns, displayed in Table~\ref{tab:consistency-coefficients}: the coefficient of each of $a_i$, $b_i$, and $c_i$ is $3$ from the ports and $-2$ from the private items, for a total of $1$, while the coefficient of $t$ is $12$, contributed by the four roles $Q_2,Q_3,Q_6,Q_8$ that each carry $3t$. Hence
			\[
			\sum_{R\in\mathcal{R}}\eta_{R,i}=12t+(a_i+b_i+c_i)=13t+s_i,
			\qquad s_i:=a_i+b_i+c_i-t .
			\]
			Therefore $3\sum_u\eta_1(u)-13n\cdot3t=3\sum_i s_i$, and since the source coordinate carries the factor $L$ in \eqref{eq:explicit-weights}, the difference of the two sides equals $3L\sum_is_i$, as claimed.
			
			\begin{table}[t]
				\caption{Coefficient sums in the source-coordinate computation of Lemma~\ref{lem:consistency}(a).\label{tab:consistency-coefficients} Reading the $\eta$-column of Table~\ref{tab:role-data} in the order $Q_1,\ldots,Q_{10}$: the private $a_i$-coefficients are \\ $0,-3,-2,2,1,-1,2,-2,1,0$, the $b_i$-coefficients are $-3,3,1,-4,-2,2,-1,4,-2,0$, \\ and the $c_i$-coefficients are $0,0,1,-1,-2,-1,-1,1,1,0$, each summing to $-2$.}
\centering
\small
						\renewcommand{\arraystretch}{1.15}
						\begin{tabular*}{0.85\textwidth}{@{\extracolsep{\fill}}l rrrr@{}}
							\toprule
							Contribution & of $a_i$ & of $b_i$ & of $c_i$ & of $t$\\
							\midrule
							Ports $P_1,P_2,P_3$ & $3$ & $3$ & $3$ & $0$\\
							Private items $Q_1,\ldots,Q_{10}$ & $-2$ & $-2$ & $-2$ & $12$\\
							\midrule
							Total per group & $1$ & $1$ & $1$ & $12$\\
							\bottomrule
					\end{tabular*}
				\end{table}
				
				(b) In the compiled instance of Section~\ref{subsec:n3dm-gap}, the role codes of Table~\ref{tab:compiler-role-data} sum, over all items, to
				\[
				20p+1\cdot r+70p+30p+89(r-p)+69p+10r=100p+100r=100N,
				\]
				using $|F|=r-p$. For the numerical coordinates, group the items by source edge $e=(u_i,v_j,z_k)$: by \eqref{eq:n4-weights},
				\begin{align*}
					&\wt(A_e)+\wt(B_e)+\wt(C_e)+\wt(D_e)\\
					&={}2R^3+2R^3\,\mathbf{1}[e=\tau_U(u_i)]\\
					&\quad+R^3\,\mathbf{1}[e\ne\tau_V(v_j)]+R^3\,\mathbf{1}[e\ne\tau_W(z_k)].
				\end{align*}
				
				Summing over the $p$ edges, the indicator terms contribute $2R^3q+R^3(p-q)+R^3(p-q)=2R^3p$, because exactly $q$ edges are chosen actual for their $U$-endpoint and exactly $p-q$ are dummy for their $V$- and $W$-endpoints; hence the edge items contribute $4R^3p=pT_4$ in total. The pair items contribute $\sum_{P\in\Pairset}\bigl[(T_4-\sigma(P))+\sigma(P)\bigr]=rT_4$, and the fillers contribute $0$. Therefore $\sum_x\eta(x)=(p+r)T_4=NT_4$, and with $W_N=\rho+300\eta$ and $T_N'=100+300T_4$,
				\[
				\sum_xW_N(x)=100N+300\,NT_4=N\,T_N'.\qquad
				\]
			\end{proof}
			
\subsection{Proofs of Theorem~\ref{thm:sym3part}(a), (b), (d), Corollary~\ref{cor:replicas}, and Proposition~\ref{prop:impact-window}}\label{app:sym3part-ab}

\begin{proof}[Proof of Theorem~\ref{thm:sym3part}\textnormal{(a)} and \textnormal{(b)}]
Membership in NP is clear, and all maps below leave the numerical values unchanged or polynomially bounded, so unary polynomiality is preserved throughout.

(a) By the forced-target observation after Definition~\ref{def:n3dm}, \NthreeDM remains strongly NP-complete on sources satisfying $\sum_i(a_i+b_i+c_i)=nt$, since all other instances are trivially infeasible. By Lemma~\ref{lem:consistency}(a), the reduction proving Theorem~\ref{thm:main-exact} maps such sources to consistent \SNthreeDM instances, so \SNthreeDM is strongly NP-complete on consistent instances. Given a consistent instance with class multiset $W$ and target $K$, set $A:=W$; then $B=3\sum W/M=K$, and Proposition~\ref{prop:transfer} with $h=M$ shows that the \Symthreepart instance $A$ is a yes-instance if and only if the \SNthreeDM instance is. 

(b) The hard \MaxSNthreeDM instances of Theorem~\ref{thm:main-gap} are symmetric constructions over compiled \MaxNthreeDM instances. By Lemma~\ref{lem:consistency}(b), every compiled instance satisfies $\sum_i(a_i+b_i+c_i)=N\,T_N'$ under any pairing of its classes into groups, so by Lemma~\ref{lem:consistency}(a) the symmetric instances are consistent, with $M=13N$ and forced target $K^\star$. (The only hard instances that are not compiled are the images of sources with an isolated vertex, which Section~\ref{subsec:n3dm-gap} maps to the fixed instance $A=B=\mset{1,1}$, $C=\mset{1,3}$, $t=4$; it satisfies $2+2+4=2t$, so its symmetric image is consistent as well. This source has no target triple, so by Lemma~\ref{lem:target-structure}(a) its symmetric image has no main target triple. By Lemma~\ref{lem:target-structure}(b) and Lemma~\ref{lem:four-certificates}, each of the two groups has at most $12$ fillers, and the canonical fillers of Lemma~\ref{lem:forward-partial} attain $24$ triples. Hence the optimum of the symmetric image is exactly $24=(1-\tfrac1{13})\cdot26\le(1-\varepsilon_{\mathrm{SN}})\cdot26$, because $\varepsilon_{\mathrm{SN}}=\gamma/624<\tfrac1{13}$.) Applying Proposition~\ref{prop:transfer} at every cardinality $h$, the \Symthreepart instance on $A:=W$ has exactly the same maximal number of disjoint target triples as the symmetric instance: equal to $M$ on the yes side and at most $(1-\varepsilon_{\mathrm{SN}})M$ on the no side, by Theorem~\ref{thm:main-gap}. The gap, and hence the no-PTAS consequence exactly as in Corollary~\ref{cor:no-ptas}, transfers verbatim.
\end{proof}

\begin{proof}[{Proof of Theorem~\ref{thm:sym3part}(d) and Proposition~\ref{prop:impact-window}}]
For the window, put $\Delta=B+2\max_j\alpha_j$, replace every $\alpha_j$ by $\alpha_j+\Delta$, and replace $B$ by $B'=B+3\Delta$, which is again the forced average. Then $4(\alpha_j+\Delta)>B'$ and $2(\alpha_j+\Delta)<B'$, because $\Delta>B-4\alpha_j$ and $\Delta>2\alpha_j-B$. Hence every sub-multiset of sum $B'$ has exactly three elements, and the shift is a bijection between target triples, preserving the exact, gap, and L-reduction statements and the unary bounds. For distinct occurrences, all hard instances behind Theorems~\ref{thm:main-exact}--\ref{thm:main-lred} and~\ref{thm:sym3part} are built from the role data of Table~\ref{tab:role-data}, apart from inert padding entries in no target triple. By Lemma~\ref{lem:role-filter}, every target triple has one of the patterns $F_0,\ldots,F_9$, which consist of three different roles, and the role digit separates the values of different roles; so a target triple has three different values, and the added constraint is vacuous, before and after the shift.
\end{proof}

\begin{proof}[Proof of Corollary~\ref{cor:replicas}]
Let $\alpha_1,\ldots,\alpha_n$ be an instance of \Symthreepart in the size window $B/4<\alpha_j<B/2$, and let task $j$ consist of three replicas of size $\alpha_j$. The total load is $nB$, so all $n$ machine loads are equal exactly when every load is $B$; by the window, every machine then holds exactly three replicas. Such a schedule is a partition of the triplicated multiset into triples of sum $B$ in which no triple contains two copies of the same $\alpha_j$, and conversely. By Theorem~\ref{thm:sym3part}(d), deciding the existence of such a partition is strongly NP-complete.
\end{proof}

			\subsection{Consistency Padding and the Proof of Theorem~\ref{thm:sym3part}(c)}\label{app:padding}
			
			The membership half of (c) is Proposition~\ref{prop:apx-membership} verbatim: a maximal collection of disjoint target triples of $X$ is a $3$-approximation, because each of the three elements of a selected triple can block at most one triple of an optimum solution. For APX-hardness we modify the pipeline of Theorem~\ref{thm:main-lred} so that its symmetric image becomes consistent, and then apply Proposition~\ref{prop:transfer}. The modification acts on the separated numerical instance and consists of a scaling followed by inert padding.
			
			\begin{lemma}[Consistency padding]\label{lem:padding}
				Let $J$ be a separated \MaxNthreeDM instance produced by the pipeline of Section~\ref{sec:lred} on a nonempty source: $n=3m$ groups, target $T_N\ge3$, positive entries, at most one live coordinate per group. Then one can construct, in time polynomial in the size of $J$, an instance $J'$ with $n'\le9n+6$ groups and target $T''=9T_N$ such that: \textnormal{(i)} the entries of $J'$ are the entries of $J$ multiplied by $9$, together with the entries of the added groups, all bounded by a polynomial in the size of $J$; \textnormal{(ii)} the added entries occur in no target triple of $J'$, so the feasible solutions of $J'$ and of $J$ are in cardinality-preserving bijection and $\OPT_{\mathrm{N}}(J')=\OPT_{\mathrm{N}}(J)$; \textnormal{(iii)} every group of $J'$ has at most one live coordinate; and \textnormal{(iv)} $J'$ is consistent: its total entry sum equals $n'T''$.
			\end{lemma}
			
			\begin{proof}
				First we record a bound on the entries of $J$. In the scalarization of the pair compiler, every coordinate of Table~\ref{tab:compiler-vectors} has maximum entry at most twice the magnitude of its minimum entry: the first coordinate ranges over $\{-2,\ldots,1\}$, the $u$- and $v$-coordinates over $\{-2i,\ldots,i\}$ and their squares, and the $w$-coordinate over $\{-k,\ldots,k\}$. Hence every shifted digit $\omegavec_q(s)+D_q$ is at most $2D_q+D_q=3D_q$, the corresponding target digit; digitwise domination in a common base gives $W_N(s)\le T_N$ for every compiler item, while padding and barrier entries equal $\barrier=T_N+1$. Therefore every entry of $J$ is at most $T_N+1$, and the total entry sum $\Sigma(J)$ satisfies $0<\Sigma(J)\le3n(T_N+1)$.
				
				Let $J_9$ be $J$ with every entry and the target multiplied by $9$; feasible solutions are unchanged, all entries are $\equiv0\pmod9$, and $T''=9T_N\equiv0\pmod9$. Define the consistency defect $\Delta:=nT''-\Sigma(J_9)=9\bigl(nT_N-\Sigma(J)\bigr)$, a multiple of $9$ with $|\Delta|\le9\cdot3n(T_N+1)+9nT_N\le36n(T_N+1)$.
				
				All added entries will be $\equiv1\pmod9$. A target triple of the padded instance containing one, two, or three added entries has sum $\equiv1,2,3\pmod9$, respectively, and $T''\equiv0\pmod9$; hence added entries occur in no target triple, whatever their sizes, which proves (ii) and, since a group of unusable entries has no live coordinate, also (iii). It remains to choose the added groups so that (iv) holds. Set
				\[
				k:=3\left\lceil\frac{|\Delta|+9}{3(T''-3)}\right\rceil,
				\]
				so that $k\equiv0\pmod3$, $k\ge3$, and $k(T''-3)\ge|\Delta|+9$; append $k-1$ groups $(1,1,1)$ and one group $(1,1,\sigma-2)$, where $\sigma:=kT''+\Delta-3(k-1)$. Then $\sigma-2\ge1$, because $\sigma-3=k(T''-3)+\Delta\ge9$; and $\sigma\equiv3\pmod9$, because $kT''\equiv0$, $\Delta\equiv0$, and $3(k-1)\equiv-3\pmod9$, so the entry $\sigma-2\equiv1\pmod9$ is of the required residue. The total added entry sum is $3(k-1)+\sigma=kT''+\Delta$, so the new defect is $\Delta+kT''-(kT''+\Delta)=0$, which is (iv). Finally, $k\le3+\bigl(|\Delta|+9\bigr)/(T''-3)\le3+\bigl(36n(T_N+1)+9\bigr)/(9T_N-3)\le8n+6$ for $T_N\ge3$, so $n'=n+k\le9n+6$, and $\sigma\le kT''+|\Delta|$ is polynomially bounded.
			\end{proof}
			
			\begin{proof}[Proof of Theorem~\ref{thm:sym3part}(c)]
				As in Theorem~\ref{thm:main-lred}, the empty source ($E=\varnothing$, $k^\star=0$) is handled by a separate fixed image:  map it to the instance $A=\mset{1, 3}$, whose forced target is $B=6$. The attainable triple sums of  $X=\{1,1,1,3,3,3\}$ are 3, 5, 7 and 9, so no feasible triple exists and $\OPT_{\mathrm{Sym}}=0$; both L-inequalities hold. For the remainder of the proof, let $H$ be a nonempty \MaxThreeDMThree source with $p$ edges and optimum $k^\star\ge1$, and let $J$ be its separated instance from the pipeline of Section~\ref{sec:lred}, so that $\OPT_{\mathrm{N}}(J)=r+k^\star$ by Theorem~\ref{thm:compiler-identity} and Lemma~\ref{lem:separation}. Apply Lemma~\ref{lem:padding} to obtain $J'$, and apply the symmetric construction of Section~\ref{subsec:exact-construction} to $J'$, with a base chosen for its numbers, obtaining $I^\star$ with $M=13n'$ items per class and target $K^\star$. The proof of Theorem~\ref{thm:symmetric-affine} applies verbatim to $J'$: it uses only positivity of the entries and the one-live property, both supplied by Lemma~\ref{lem:padding}, and the twelve local filler triples exist in every group because the pattern identities of Table~\ref{tab:pattern-identities} are arithmetic identities in the group data. (In $J'$ the role of the barrier is played by every entry that can occur in no legal triple: read ``nonbarrier'' in Lemmas~\ref{lem:overuse-bound}--\ref{lem:repair} as ``usable,'' i.e., able to occur in some legal triple in its role. Equal-valued entries in one role have the same usability, every unusable value has zero main multiplicity and hence zero overuse, and the added groups have no usable coordinate, so they lie in none of $G_X,G_Y,G_Z$; those sets remain pairwise disjoint and the proofs go through unchanged.) Hence
				\[
				\OPT_{\mathrm{SN}}(I^\star)=12n'+\OPT_{\mathrm{N}}(J')=12n'+r+k^\star=:\Gamma'+k^\star,
				\qquad \Gamma'=12n'+r.
				\]
				By Lemma~\ref{lem:padding}(iv) and Lemma~\ref{lem:consistency}(a), $I^\star$ is consistent, so the \Symthreepart instance $A:=W$ (the common class multiset of $I^\star$) has forced target $B=K^\star$, and Proposition~\ref{prop:transfer} gives $\OPT_{\mathrm{Sym}}(A)=\OPT_{\mathrm{SN}}(I^\star)=\Gamma'+k^\star$, with cardinality-preserving polynomial solution maps in both directions.
				
				For the first L-inequality, $n'\le9n+6\le81p+6$ by \eqref{eq:m-bound}, $r\le p$, and $p\ge1$ give
				\[
				\begin{aligned}\OPT_{\mathrm{Sym}}&=12n'+r+k^\star\le972p+72+p+k^\star\le1045p+k^\star\\&\le\bigl(1045\cdot7+1\bigr)k^\star=7316\,k^\star,\end{aligned}
				\]
				using Lemma~\ref{lem:pbound}. For the second, the decoder composes three polynomial maps: a \MaxSymthreepart solution of value $v$ is recolored into a symmetric matching of value $v$ (Proposition~\ref{prop:transfer}), decoded into a numerical matching of $J'$ of value at least $\max\{0,v-12n'\}$ (Theorem~\ref{thm:symmetric-affine}), transported to $J$ (Lemma~\ref{lem:padding}(ii)), and decoded into a source matching of value $k_Y\ge\max\{0,v-\Gamma'\}$ (Lemma~\ref{lem:complete-pair-decoder}). The two-case computation of Appendix~\ref{app:lred-main}, with $\Gamma'$ in place of $\Gamma$, gives $k^\star-k_Y\le\OPT_{\mathrm{Sym}}-v$, which is the second L-inequality with $\beta=1$. All numbers remain polynomially bounded in $p$ under unary encoding, exactly as in Appendix~\ref{app:lred-main}, with the padded entries bounded by Lemma~\ref{lem:padding}(i). Hence the composed maps form an L-reduction from \MaxThreeDMThree to \MaxSymthreepart with $\alpha\le7316$ and $\beta=1$; APX-hardness follows, and with the $3$-approximation, \MaxSymthreepart is APX-complete.
			\end{proof}
			
			\subsection{Proof of Theorem~\ref{th:arity}}\label{app:impact}\label{app:impact-arity}

For three labeled numerical classes of $n$ occurrences each, with weights $w$ and target $t$, let $\mathcal D_d$ ask for a \emph{degree-$d$ system}: a multiset of class-transversal triples of weight $t$ in which every occurrence lies in exactly $d$ triples. Thus $\mathcal D_1$ is \NthreeDM. An instance is \emph{consistent} if $\sum w=nt$ over all $3n$ occurrences; \NthreeDM stays strongly NP-complete on consistent instances, since the others are infeasible.

\begin{lemma}[Class-preserving doubling]\label{lem:doubling}
For each fixed $d\ge1$, there is a unary-polynomial reduction from $\mathcal D_d$ to $\mathcal D_{2d}$ that preserves consistency and yields $8n$ occurrences per class; every three occurrences of target weight on the output form a class-transversal triple of three different roles.
\end{lemma}

\begin{proof}
Pair the classes into $n$ groups $(a_i,b_i,c_i)$. Each group has three \emph{ports} (roles $0,1,2$) and $21$ \emph{private} occurrences (roles $3,\ldots,23$), private role $r$ corresponding to the $(r-2)$nd edge in the list $(0,2),\allowbreak(0,3),\allowbreak(0,8),\allowbreak(1,7),\allowbreak(1,8),\allowbreak(1,10),\allowbreak(2,5),\allowbreak(2,6),\allowbreak(3,10),\allowbreak(4,7),\allowbreak(4,11),\allowbreak(5,9),\allowbreak(5,11),\allowbreak(7,11),\allowbreak(8,9),\allowbreak(6,12),\allowbreak(10,12),\allowbreak(3,13),\allowbreak(6,13),\allowbreak(4,14),\allowbreak(9,14)$ of a connected graph $J$ on vertices $0,\ldots,14$ that contains the triangle $\{4,7,11\}$. The \emph{filler} at vertex $v$ consists of the roles of the three edges at $v$, except that at $v=12+j$ it consists of port $j$ and the two edges at $v$; the \emph{main} pattern is $(0,1,2)$. Table~\ref{tab:double-roles} gives a tag $\rho_r$, a group coefficient $h_r$, and an output class $\chi_r$ for each role. A finite check of all $2600$ multisets of three roles shows: the multisets of tag sum zero are exactly the $15$ fillers and the main pattern, each with coefficient sum zero and one role of each class; each class has eight roles; $h_r=0$ exactly for the ports; the two private coefficients of a port filler are opposite, and those of every other filler are two of one sign and one of the other.

\begin{table}[htbp]
\caption{Role tags, group coefficients, and output classes for Lemma~\ref{lem:doubling}.\label{tab:double-roles}}
\centering\small
\begin{tabular}{@{}rrrr@{\qquad}rrrr@{\qquad}rrrr@{}}
\toprule
$r$&$\rho_r$&$h_r$&$\chi_r$&$r$&$\rho_r$&$h_r$&$\chi_r$&$r$&$\rho_r$&$h_r$&$\chi_r$\\\midrule
0&$-1099$&0&0&8&$-1438$&$-892$&1&16&$-386$&$-386$&1\\
1&469&0&1&9&$-987$&$-879$&1&17&$-475$&$-475$&1\\
2&630&0&2&10&$-590$&478&2&18&840&$-259$&1\\
3&1577&401&0&11&1179&633&0&19&259&259&2\\
4&$-960$&$-852$&1&12&40&$-482$&0&20&$-219$&219&2\\
5&$-617$&451&2&13&232&232&2&21&$-250$&$-219$&0\\
6&346&868&2&14&833&725&2&22&$-272$&250&1\\
7&1092&24&0&15&154&154&0&23&$-358$&$-250$&0\\
\bottomrule
\end{tabular}
\end{table}

Give the ports of group $i$ the source values $3a_i-t$, $3b_i-t$, $3c_i-t$. As $J$ is connected with an odd cycle, its unsigned incidence matrix has full row rank, so a fixed rational right inverse yields private source values, linear in the port values, for which every filler of group $i$ has source sum zero. After scaling to integers, a main triple with ports from groups $i,j,k$ has source sum zero exactly when $a_i+b_j+c_k=t$. Role $r$ in group $i$ receives the vector $(\rho_r,\sigma_{r,i},h_ri,h_ri^2)$, with $\sigma_{r,i}$ its source value, target zero, and output class $\chi_r$; the vectors are encoded by positive integers as in Section~\ref{subsubsec:encoding}, with one change. The tags $\rho_r$ can be negative and the vector target is zero, so the role coordinate must be shifted as well. Write $\omega_\ell(u)$, $\ell=0,1,2,3$, for the four coordinates of an occurrence $u$, and put $D_0=1439$, $D_\ell=\max\{0,-\min_u\omega_\ell(u)\}$ for $\ell=1,2,3$, $L=1+3\max_{0\le\ell\le3}\max\{D_\ell,\max_u(\omega_\ell(u)+D_\ell)\}$, $W(u)=\sum_{\ell=0}^{3}(\omega_\ell(u)+D_\ell)L^\ell$, and $K^\star=\sum_{\ell=0}^{3}3D_\ell L^\ell$. Since $\min_r\rho_r=-1438$, every role digit $\rho_r+D_0$ is at least one, so every weight is a positive integer. Every digit is nonnegative, and every target digit and every sum of three item digits is less than $L$. Hence the proof of Lemma~\ref{lem:no-carry} applies to all four coordinates: three occurrences have total weight $K^\star$ exactly when their vectors sum to zero. All numbers are polynomial in unary.

By the tag, every target triple has one of the $16$ patterns. The first group coordinate localizes a two-private filler, and Lemma~\ref{lem:two-moments} a three-private one; a port filler localized at group $i$ then needs a port carrying the value of group $i$ in its role (equal values may be exchanged). In a degree-$2d$ output system, let $x_{v,i}$ count the fillers at $v$ localized at group $i$. The private occurrence of role $uv$ in group $i$ gives $x_{u,i}+x_{v,i}=2d$; the triangle forces $x_{v,i}=d$ there, and connectivity everywhere. If $\alpha$ occurs $r_A(\alpha)$ times among the $a_i$, fillers at vertex $12$ use half of the $2d\,r_A(\alpha)$ incidences of role-$0$ ports of value $\alpha$, leaving $d$ per occurrence for main triples, and similarly for roles $1,2$; this yields a degree-$d$ source system. Conversely, a degree-$d$ source system as main triples plus $d$ copies of every local filler has degree $2d$ everywhere. For consistency, summing the $15$ filler equations of a group counts each private source value twice and each port once, so the group's source values sum to half its port values, a multiple of $a_i+b_i+c_i-t$; and since each role lies in two of the $16$ patterns, $\sum_r\rho_r=\sum_rh_r=0$. Thus, for a consistent source, every coordinate sums to zero over the $24n$ occurrences, and the shifted encoding gives $\sum_uW(u)=\sum_{\ell=0}^{3}24nD_\ell L^\ell=8nK^\star$, so the output is consistent.
\end{proof}

\begin{lemma}[Tripling]\label{lem:tripling}
For fixed $d\ge1$, the construction of Section~\ref{subsec:exact-construction} applied to a $\mathcal D_d$ instance yields a catalogue of $13n$ occurrences with an unlabeled degree-$3d$ system of target triples if and only if the source has a degree-$d$ system, and it preserves consistency.
\end{lemma}

\begin{proof}
Lemma~\ref{lem:target-structure} does not involve degrees. With $3d$ in place of $3$, the private equations give $x_4=x_5=:a$, $x_6=x_7=:b$, $x_8=x_9=:c$ and $2a+b=a+b+c=a+2c=2b+c=3d$, so $a=b=c=d$ and $x_1=x_2=x_3=2d$; the per-value ledger of Section~\ref{subsec:exact-correctness} leaves $d\,r_A(\alpha)$ main incidences per value. The converse uses $2d$ copies of $F_1,F_2,F_3$ and $d$ of $F_4,\ldots,F_9$ per group, and Lemma~\ref{lem:consistency}(a) gives consistency.
\end{proof}

\begin{lemma}[Replicated multisets]\label{lem:replication}
For every fixed $d\in\{2^a:a\ge1\}\cup\{3\cdot2^a:a\ge0\}$, partitioning the $d$-fold replication of a multiset into three-element sub-multisets with the forced average sum is strongly NP-complete.
\end{lemma}

\begin{proof}[Proof of Lemma~\ref{lem:replication}]
Membership in NP is clear. From consistent unary \NthreeDM, apply Lemma~\ref{lem:doubling} $a$ times, then Lemma~\ref{lem:tripling} if $d=3\cdot2^a$, and forget the classes. Every target triple consists of three roles, hence of three different values; so, allocating copies as in the proof of Proposition~\ref{prop:transfer}, partitions of the $d$-fold replication into target triples correspond to degree-$d$ systems, which exist exactly when the source is feasible, and consistency makes the target the forced average.
\end{proof}

\begin{proof}[Proof of Theorem~\ref{th:arity}]
Membership in NP is clear. Take the consistent catalogue of $N$ occurrences, weights $w$, and target $T$ from the proof of Lemma~\ref{lem:replication} with $d=k$. Add $D=(k-3)N/3$ entries of weight $1$ (an integer, since $24\mid N$ for $k=2^a$ and $(k-3)/3=2^a-1$ for $k=3\cdot2^a$), replace each $w$ by $L+w$ with $L=k(\max w+1)+T+1$, and set $B=3L+T+k-3$. A $k$-element part with $q$ original entries has sum at least $4L>B$ if $q\ge4$ and less than $3L$ if $q\le2$, so a part of sum $B$ has three original entries of original sum $T$ and $k-3$ new ones. Adding $k-3$ new entries to each of the $kN/3$ triples of a degree-$k$ system uses exactly the $kD$ new copies, and deleting them reverses this. The average part sum is $k(NL+\sum w+D)/(N+D)=3L+T+k-3=B$ because $3\sum w=NT$. Proposition~\ref{prop:transfer} gives the labeled version.
\end{proof}

\begin{proof}[Proof of Proposition~\ref{prop:k-approx}]
For fixed $k$ there are at most $n^k$ class-transversal $k$-tuples, so the tuples of target weight can be listed, and a maximal collection $\mathcal{M}_G$ of pairwise item-disjoint ones can be built greedily, in polynomial time. Let $\mathcal{M}^\star$ be an optimal collection. By maximality, every tuple of $\mathcal{M}^\star$ shares an item with some tuple of $\mathcal{M}_G$; charge it to one such tuple. A tuple of $\mathcal{M}_G$ has $k$ items, and each of them lies in at most one tuple of $\mathcal{M}^\star$, so it is charged at most $k$ times, and $|\mathcal{M}^\star|\le k|\mathcal{M}_G|$. The statement for the unlabeled form follows from Proposition~\ref{prop:transfer}, which converts solutions of the two forms into each other without changing their cardinality.
\end{proof}
\subsection{Proofs of Theorem~\ref{thm:jobrot} and Corollary~\ref{cor:bags}}\label{app:jobrot}

\begin{proof}[Proof of Theorem~\ref{thm:jobrot}]
(a) Let $k=T\in\mathcal{K}$. Consider an instance of \SNkDM with common class $\mset{e_1,\ldots,e_n}$ and target $B$. If $nB\ne k\sum_je_j$, the instance is infeasible, because a perfect solution sums all weights. Otherwise, let the job rotation instance have $n$ workers, $n$ jobs with time-invariant risks $e_1,\ldots,e_n$, and $T$ periods. A job rotation schedule assigns to every worker one job in every period and every job to one worker in every period, so, with the periods as classes, the schedules are exactly the partitions of the $kn$ items into $n$ class-transversal $k$-tuples, and the cumulative risk of a worker is the weight of the worker's tuple. The cumulative risks sum to $k\sum_je_j=nB$. Hence the maximum cumulative risk is at least $B$, and it equals $B$ exactly when every tuple has weight $B$, that is, when the \SNkDM instance is feasible. The map is the identity on the numbers, so it preserves unary encoding. For $T=3$, \SNkDM is \SNthreeDM, which is strongly NP-complete by Theorem~\ref{thm:main-exact}; for the other $T\in\mathcal{K}$, Theorem~\ref{th:arity} applies. Membership of the decision problem in NP is clear. If no worker may perform the same job twice, a tuple may not contain two labeled copies of the same occurrence, and for $T=3$ Proposition~\ref{prop:impact-window} shows that \SNthreeDM remains strongly NP-complete under this restriction.

(b) The optimum is a positive integer and is at most $T\max_je_j$. Suppose that an FPTAS exists, and run it with $\varepsilon=1/(T\max_je_j+1)$. It returns a schedule of value less than the optimum plus one, hence an optimal schedule, in time polynomial in the input length and in $T\max_je_j$, that is, in time polynomial in the unary input length. Comparing the optimum with $T\sum_je_j/n$ then decides the question of part (a), which is strongly NP-complete; hence $\mathrm{P}=\mathrm{NP}$. This is the general argument of Garey and Johnson~\cite{GareyJohnson1978}. The same argument applies to \MinMaxSNkDM, which is the same problem, and to the maximization of the minimum cumulative risk, whose optimum is at most $T\sum_je_j/n$, with equality exactly when the instance of part (a) is a yes-instance.

(c) Given a job rotation instance with risks $e_{jt}$, create $n$ identical machines and, for every period $t$, a bag $B_t$ that contains one job of processing time $e_{jt}$ for every $j$. Since every bag contains exactly $n$ jobs and no machine may receive two jobs of one bag, every feasible schedule gives every machine exactly one job of every bag. The feasible schedules therefore correspond to the job rotation schedules, machines to workers, with the makespan equal to the maximum cumulative risk. The EPTAS of \cite{GrageJansenKlein2019} for makespan scheduling with bag constraints, which allows an arbitrary number of bags, thus yields an EPTAS for job rotation scheduling with $T$ as part of the input.
\end{proof}

\begin{proof}[Proof of Corollary~\ref{cor:bags}]
By the correspondence in the proof of Theorem~\ref{thm:jobrot}(c), a job rotation instance with $T=b$ periods and time-invariant risks is an instance of makespan scheduling with $b$ identical bags of $m=n$ jobs on $m$ machines, with the same optimum. Theorem~\ref{thm:jobrot}(a) and~(b) therefore give the first two statements.
\end{proof}
\subsection{Proof of Theorem~\ref{th:graph}}\label{app:impact-graph}

Membership in NP is clear. Take $H=(U,V,W;E)$ from Lemma~\ref{lem:cyclic-equalization}, with parts of size $q$, maximum degree at most three, and $\OPT_{3\mathrm{DM}}(H)=q$ or $\OPT_{3\mathrm{DM}}(H)\le(1-\gamma)q$. Pair the parts into groups $(u_i,v_i,w_i)$, add private vertices $Q_{1,i},\ldots,Q_{10,i}$, and let $H'$ consist of $E$ and, per group, the fillers $F_1,\ldots,F_9$ of \eqref{eq:role-patterns} with $(P_1,P_2,P_3)=(u_i,v_i,w_i)$. A perfect matching of $H$ with two copies of $F_1,F_2,F_3$ and one of $F_4,\ldots,F_9$ per group gives every vertex of $H'$ degree three. Conversely, given edges of $H'$ with all degrees at most three and total deficit $D$, call a group bad if a private vertex is deficient. In a good group the equations of Lemma~\ref{lem:tripling} with $d=1$ give $x_1=x_2=x_3=2$, so each port lies in at most one main edge, and in exactly one unless deficient. At most $D$ vertices of $U$ lie in bad groups or are deficient; discarding the main edges at ports of bad groups, at most nine per bad group, leaves a matching of $H$ of size at least $q-10D$.

Build $G$ by adding, for each edge $e=(y_1,y_2,y_3)$ of $H'$, vertices $a_1,a_2,a_3,b_1,b_2,b_3$, the triangles $a_1a_2a_3$ and $b_1b_2b_3$, and the edges $a_jb_j,y_ja_j,y_jb_j$ for $j=1,2,3$. Since vertices of $H'$ are pairwise nonadjacent, as are different gadgets, the triangles of $G$ are the two private triangles and the three port triangles $y_ja_jb_j$ of each gadget. Degrees are at most $2\cdot4$ at ports, $6$ at private vertices, and $4$ at gadget vertices. In the yes case, an edge of multiplicity $x_e$ becomes $x_e$ copies of its port triangles and $3-x_e$ of its private triangles, covering every vertex three times, and Lemma~\ref{lem:partial-recoloring}(b) gives $|V(G)|$ disjoint transversal triangles. Conversely, $|V(G)|-f$ disjoint transversal triangles give, by Lemma~\ref{lem:partial-recoloring}(a), triangles of $G$ with total deficit $3f$. In the gadget of $e$, if $x_j$ is the multiplicity of the port triangle at $y_j$ and $\delta_j$ the deficit of $a_j$, then $x_j-\min_lx_l\le\max_l\delta_l$; giving $e$ multiplicity $\min_jx_j$ in $H'$ raises the deficits of its three vertices by at most $2\sum_j\delta_j$, so $D\le6f$ and $H$ has a matching of size at least $q-60f$. In the no case $f\ge\gamma q/60\ge\gamma|V(G)|/5100$, because $|V(G)|\le13q+6(9q+3q)=85q$. Hence $\varepsilon_G=\gamma/5100$ works, and the perfect version is NP-complete.
\begin{proof}[Proof of Corollary~\ref{cor:cs3dm}]
Let $H'$ be the hypergraph of the first paragraph of the proof of Theorem~\ref{th:graph}, on its $13q$ vertices. Every port lies in at most three edges of $E$ and in one filler, and every private vertex lies in at most three fillers, so every vertex lies in at most four edges. By Lemma~\ref{lem:partial-recoloring}, with edges of $H'$ in place of target triples, $H'^{(3)}$ has $13q-f$ pairwise disjoint triples exactly when some multiset of edges of $H'$ has all degrees at most three and total deficit $3f$. That paragraph shows that $H'^{(3)}$ has a perfect matching if $H$ has one, and that $13q-f$ disjoint triples of $H'^{(3)}$ give a matching of $H$ of size at least $q-30f$. Hence the yes- and no-instances of Lemma~\ref{lem:cyclic-equalization} are mapped to instances with optimum $13q$ and with optimum at most $(1-\gamma/390)\,13q$, respectively.
\end{proof}
\subsection{Proof of Theorem~\ref{thm:graph-apx}}\label{app:graph-apx}

For a set $\mathcal{H}$ of three-element subsets of a finite set $S$, call a multiset of edges of $\mathcal{H}$ in which every element of $S$ lies in at most three edges, counted with multiplicity, a \emph{$3$-fold matching} of $\mathcal{H}$, and let $\nu_3(\mathcal{H})$ be the maximum cardinality of a $3$-fold matching. By Lemma~\ref{lem:partial-recoloring}, with edges of $\mathcal{H}$ in place of target triples, the $3$-fold matchings of $\mathcal{H}$ of cardinality $h$ and the sets of $h$ pairwise disjoint triples of $\mathcal{H}^{(3)}$ convert into each other in polynomial time; in particular $\OPT(\mathcal{H}^{(3)})=\nu_3(\mathcal{H})$.

Let $H=(U,V,W;E)$ be a nonempty instance of \MaxThreeDMThree. As in Section~\ref{subsec:lred-source}, delete the isolated vertices, write $p=|E|$ and $k^\star=\OPT_{3\mathrm{DM}}(H)$, and recall $p\le7k^\star$ (Lemma~\ref{lem:pbound}). Put $n=|U|+|V|+|W|$; since every vertex lies in an edge and every edge contains one vertex of each part, $n\le3p$.

\emph{The hypergraph $\mathcal{H}'$.} For every source vertex $y$ create a group $i=i(y)$ of $13$ vertices $P_{1,i},P_{2,i},P_{3,i},Q_{1,i},\ldots,Q_{10,i}$, in which the port $P_{r,i}$ is $y$ itself, where $r=1,2,3$ according to $y\in U$, $y\in V$, $y\in W$; this is the \emph{live} port of the group, and the other $12$ vertices are new. The edges of $\mathcal{H}'$ are the nine fillers $F_1(i,i,i),\ldots,F_9(i,i,i)$ of \eqref{eq:role-patterns} in every group and the edges of $E$, which we call main edges. Thus $\mathcal{H}'$ has $13n$ vertices and $9n+p$ edges; a live port lies in one filler and in at most three main edges, every other port in one filler, and every private vertex in at most three fillers.

\begin{lemma}\label{lem:hprime-affine}
$\nu_3(\mathcal{H}')=12n+k^\star$, and every $3$-fold matching of $\mathcal{H}'$ of cardinality $v$ yields in polynomial time a matching of $H$ of cardinality at least $\max\{0,v-12n\}$.
\end{lemma}

\begin{proof}
Let $M\subseteq E$ be a matching of $H$. Take two copies of each of $F_1,F_2,F_3$ and one copy of each of $F_4,\ldots,F_9$ in every group, and one copy of every edge of $M$. By Table~\ref{tab:forward-ledger} every private vertex has degree three; every port has degree two from the fillers, and a live port has at most one further incidence, from $M$. This is a $3$-fold matching of cardinality $12n+|M|$, so $\nu_3(\mathcal{H}')\ge12n+k^\star$.

Conversely, consider a $3$-fold matching with $f$ fillers and $h$ main edges, $v=f+h$. For a group $i$, let $x_{r,i}$ be the multiplicity of $F_r(i,i,i)$ and $f_i=\sum_{r=1}^9x_{r,i}$. The degree bounds at the private vertices of the group are the inequalities \eqref{eq:capacity-system}, so Lemma~\ref{lem:four-certificates} and Corollary~\ref{cor:one-port-deficit} give $f_i\le12$ and $\pos{2-x_{r,i}}\le12-f_i$ for $r=1,2,3$. Let $y$ be the live port of group $i$, of role $r$, and let $\mu_y$ be the number of main edges containing $y$, counted with multiplicity. The degree bound at $y$ is $x_{r,i}+\mu_y\le3$, so
\[
 \pos{\mu_y-1}\le\pos{2-x_{r,i}}\le12-f_i .
\]
Process the source vertices one by one and, at each vertex $y$ that still lies in more than one of the remaining main edges, delete main edges at $y$ until one remains. At most $\pos{\mu_y-1}$ edges are deleted at $y$. Afterwards every source vertex lies in at most one remaining main edge, so the remaining main edges are distinct and pairwise disjoint and form a matching of $H$. Its cardinality is at least
\[
 h-\sum_y\pos{\mu_y-1}\ \ge\ h-\sum_{i}(12-f_i)=h+f-12n=v-12n,
\]
because every group has exactly one live port. Hence $v\le12n+k^\star$, and the decoder is polynomial.
\end{proof}

\emph{Part} (a). Map $H$ to $\mathcal{H}'^{(3)}$, and map the empty instance to an instance without triples. By Lemma~\ref{lem:hprime-affine}, $\OPT(\mathcal{H}'^{(3)})=12n+k^\star\le36p+k^\star\le253k^\star$, which is \eqref{eq:lred1} with $\alpha=253$. Given $v$ disjoint triples of $\mathcal{H}'^{(3)}$, forget the labels and apply the decoder of Lemma~\ref{lem:hprime-affine}; the resulting matching has cardinality $k_Y\ge v-12n$, so $k^\star-k_Y\le(12n+k^\star)-v$, which is \eqref{eq:lred2} with $\beta=1$. Every vertex of $\mathcal{H}'$ lies in at most four edges.

\emph{Part} (b). Build the graph $G$ from $\mathcal{H}'$ as in the proof of Theorem~\ref{th:graph}: for each edge $e=(y_1,y_2,y_3)$ of $\mathcal{H}'$ add vertices $a_1,a_2,a_3,b_1,b_2,b_3$, the triangles $A_e=a_1a_2a_3$ and $B_e=b_1b_2b_3$, and the edges $a_jb_j$, $y_ja_j$, $y_jb_j$ for $j=1,2,3$. As shown there, the triangles of $G$ are $A_e$, $B_e$, and the three port triangles $T_{e,j}=y_ja_jb_j$ of every gadget, and the maximum degree of $G$ is at most eight. Let $\mathcal{T}$ be the set of triangles of $G$, so that the triangles of $G^{(3)}$ are the triples of $\mathcal{T}^{(3)}$.

\begin{lemma}\label{lem:prism-affine}
$\nu_3(\mathcal{T})=6|\mathcal{H}'|+\nu_3(\mathcal{H}')$, and every $3$-fold matching of $\mathcal{T}$ of cardinality $v$ yields in polynomial time a $3$-fold matching of $\mathcal{H}'$ of cardinality at least $v-6|\mathcal{H}'|$.
\end{lemma}

\begin{proof}
Given a $3$-fold matching of $\mathcal{H}'$ in which the edge $e$ has multiplicity $m_e\le3$, take $m_e$ copies of each port triangle of $e$ and $3-m_e$ copies of each of $A_e$ and $B_e$. Every gadget vertex is covered exactly three times and every vertex $y$ of $\mathcal{H}'$ is covered $\sum_{e\ni y}m_e\le3$ times, and the gadget of $e$ contributes $3m_e+2(3-m_e)=6+m_e$ triangles. Conversely, in a $3$-fold matching of $\mathcal{T}$ let $x_{e,j}$, $\alpha_e$, and $\beta_e$ be the multiplicities of $T_{e,j}$, $A_e$, and $B_e$. The degree bounds at $a_j$ and $b_j$ give $\alpha_e+x_{e,j}\le3$ and $\beta_e+x_{e,j}\le3$ for every $j$, so with $m_e=\min_jx_{e,j}$ the gadget of $e$ contributes at most
\[
 2\bigl(3-\max_jx_{e,j}\bigr)+\sum_jx_{e,j}\ \le\ 6+m_e
\]
triangles, because the sum of the three numbers $x_{e,j}$ minus twice their maximum is at most their minimum. The multiplicities $m_e$ define a $3$-fold matching of $\mathcal{H}'$, since $\sum_{e\ni y}m_e\le\sum_{e\ni y}x_{e,j(e,y)}\le3$, where $j(e,y)$ is the position of $y$ in $e$, and its cardinality is at least $v-6|\mathcal{H}'|$.
\end{proof}

Map $H$ to $G^{(3)}$. By Lemmas~\ref{lem:hprime-affine} and~\ref{lem:prism-affine},
\[
 \OPT(G^{(3)})=6(9n+p)+12n+k^\star=66n+6p+k^\star\le204p+k^\star\le1429k^\star ,
\]
and composing the two decoders turns $v$ disjoint triangles of $G^{(3)}$ into a matching of $H$ of cardinality $k_Y\ge v-6(9n+p)-12n$, so that $k^\star-k_Y\le\OPT(G^{(3)})-v$. This is an L-reduction with $\alpha=1429$ and $\beta=1$. All maps are polynomial.

\emph{Consequences.} \MaxThreeDMThree is MAX SNP-complete \cite{Kann1991}, so both problems are MAX SNP-hard under L-reductions and APX-hard under PTAS-reductions, as in Appendix~\ref{app:lred-main}. A maximal collection of pairwise disjoint triples of $\mathcal{H}^{(3)}$, or of triangles of $G^{(3)}$, is a $3$-approximation by the argument of Proposition~\ref{prop:apx-membership}, so both problems are in \APX.

\subsection{Risk Aggregation and Selective Assembly}\label{app:models}

This subsection supports the remarks of Section~\ref{subsec:res-models}. Complete mixability of the uniform distribution on a loss catalogue \cite{WangWang2016}, which asks for a constant-sum probabilistic coupling, is the linear relaxation of \SNthreeDM, and it is not exact. For the catalogue $\{1,2,3,4,6,7,11,14\}$ and target $18$, weight $3/2$ on each of $\{1,6,11\}$, $\{1,3,14\}$, $\{2,2,14\}$, $\{3,4,11\}$, $\{4,7,7\}$ and weight $1/2$ on $\{6,6,6\}$ cover every value three times; but the only target triple containing $2$ is $\{2,2,14\}$, which uses the three copies of $2$ in pairs, so no eight-scenario table has a constant total. The hardness of Section~\ref{subsec:res-models} is therefore proved specifically for finite scenario tables.

For selective assembly, equal grade counts do not suffice for feasibility: lots with grades $(97,99,104)$ give three stacks of height $300$, whereas lots with grades $(98,102)$, with the same forced target, give none.

\subsection[Structured Common Classes]{Structured Common Classes}\label{app:structured-weights}

Suppose the common multiset is reflection-symmetric, that is, for some $c$ the values $v$ and $2c-v$ have the same multiplicity for every $v$, and let $k$ be even. Pair the classes and sort the two classes of each pair in opposite orders. Corresponding entries then sum to $2c$, so every $k$-tuple formed across the pairs has weight $kc$. Hence, for such classes, \SNkDM with the forced average target is always feasible, and \MinMaxSNkDM is solved; for $k=4$ this contrasts with Theorem~\ref{th:arity}.

Now let three identical classes form an arithmetic progression with $n$ terms and positive common difference, indexed by $i=0,\ldots,n-1$. With the forced average target, a perfect matching exists exactly when $n$ is odd. Every triple must have index sum $3(n-1)/2$, which is not an integer for even $n$. For $n=2q+1$, the triples $(i,j,3q-i-j)$ with $j=(i+q)\bmod n$ form a perfect matching. Classes of consecutive integers are studied in \cite{Haus2015,BelliniKarasanPinar2016}.

Reflection symmetry alone does not suffice for three classes. For the common class $\mset{1,3,4,5,7}$, the forced target is $12$. Every target triple contains the value $4$, because three odd numbers have an odd sum, and the three copies of $4$ support at most three of the five required triples.

			\section{Worked Examples}\label{app:examples}
			
			This appendix presents worked yes- and no-instances for each of the three constructions. %
Within each pair, the two instances share the construction dimensions, base, and filler scaffold and differ only in the source values, so the shared data are stated once; the source-coordinate shift differs between the two one-group instances ($D_1=9$ and $11$), as recorded there. Each example set verifies the forward direction explicitly and identifies exactly where the no-instance fails.
			
			\subsection{Examples for the Exact Reduction}\label{app:examples-exact}
			
			Both examples have four source groups and follow the construction of Section~\ref{subsec:exact-construction} with the role data of Table~\ref{tab:role-data}: for each $i\in\{1,2,3,4\}$, the group $S_i$ contains three ports and ten private items, so $|S|=52$, each output class contains $52$ occurrences, and the full output contains $156$ labeled occurrences with identical weight catalogues in the three classes.
			
			\subsubsection{A yes-instance}
			Take the classical \NthreeDM yes-instance
			\[
			A=\mset{3,4,5,6},\qquad B=\mset{13,11,9,7},\qquad C=\mset{20,21,22,23},
			\]
			indexed in the displayed order. The class sums are $18$, $40$, and $86$, so the common target is forced by total weight: $4t=144$, $t=36$. The diagonal index triples $(i,i,i)$, $i=1,\ldots,4$, form a feasible source matching, with value triples $(3,13,20)$, $(4,11,21)$, $(5,9,22)$, $(6,7,23)$, each summing to $36$. Note that the three source classes are not numerically identical; their asymmetry is represented internally by the port roles, whereas each output class contains a copy of every role.
			
			With $3t=108$, the port source coordinates are $\eta_{P_1,i}=3a_i\in\{9,12,15,18\}$, $\eta_{P_2,i}=3b_i\in\{39,33,27,21\}$, and $\eta_{P_3,i}=3c_i\in\{60,63,66,69\}$, and the private source coordinates are obtained by substituting $(a_i,b_i,c_i)$ into Table~\ref{tab:role-data}; Table~\ref{tab:example-exact-private} lists all forty values. The coordinate minima determine the minimal shifts via \eqref{eq:shifts}: the most negative source coordinate is $-66$, attained by $Q_{4,1}$, and the most negative group and group-square coordinates are $-12$ and $-48$, both attained by $Q_{8,4}$, so $(D_0,D_1,D_2,D_3)=(0,66,12,48)$ and the shifted target digits are $\bar{K}=(300,306,36,144)$. The largest shifted item digits are $(261,240,20,80)$, so the smallest admissible base in \eqref{eq:base-choice} is $L=784>783$, with $L^2=614656$ and $L^3=481890304$, and the encoded target is
			\[
			K^\star=300+306(784)+36(614656)+144(481890304)=69414571596.
			\]
			Table~\ref{tab:ex1-yes-weights} lists all $52$ vector weights, shifted digit vectors, and encoded positive integer weights, and Table~\ref{tab:ex1-yes-identities} verifies the nine local filler identities in every group. (The wide spread of the encoded magnitudes is not an error: for example, $Q_{8,4}$ has shifted digits $(89,213,0,0)$, so $W(Q_{8,4})=89+213(784)=167081$, because both high-order locality digits become zero after shifting.)
			
			\begingroup
			\scriptsize
			\renewcommand{\arraystretch}{0.78}
			\setlength{\tabcolsep}{4pt}
			\begin{longtable}{c c c c c r}
				\caption{All 52 vector weights, shifted digit vectors, and encoded positive integer weights for the ``yes'' instance.}\label{tab:ex1-yes-weights}\\
				\toprule
				$i$ & $(a_i,b_i,c_i)$ & item $u$ & $\omega(u)$ & $\bar\omega(u)$ & $W(u)$ \\
				\midrule
				\endfirsthead
				\caption[]{All 52 vector weights, shifted digit vectors, and encoded positive integer weights for the ``yes'' instance. (continued)}\\
				\toprule
				$i$ & $(a_i,b_i,c_i)$ & item $u$ & $\omega(u)$ & $\bar\omega(u)$ & $W(u)$ \\
				\midrule
				\endhead
				\midrule\multicolumn{6}{r}{\emph{continued on next page}}\\
				\endfoot
				\bottomrule
				\endlastfoot
				1 & $(3,13,20)$ & $P_{1,1}$ & $(31,9,0,0)$ & $(31,75,12,48)$ & {23138169295} \\
				1 & $(3,13,20)$ & $P_{2,1}$ & $(8,39,0,0)$ & $(8,105,12,48)$ & {23138192792} \\
				1 & $(3,13,20)$ & $P_{3,1}$ & $(261,60,0,0)$ & $(261,126,12,48)$ & {23138209509} \\
				1 & $(3,13,20)$ & $Q_{1,1}$ & $(184,-39,2,2)$ & $(184,27,14,50)$ & {24103141736} \\
				1 & $(3,13,20)$ & $Q_{2,1}$ & $(85,138,-2,-2)$ & $(85,204,10,46)$ & {22173260565} \\
				1 & $(3,13,20)$ & $Q_{3,1}$ & $(177,135,-2,-2)$ & $(177,201,10,46)$ & {22173258305} \\
				1 & $(3,13,20)$ & $Q_{4,1}$ & $(115,-66,2,2)$ & $(115,0,14,50)$ & {24103120499} \\
				1 & $(3,13,20)$ & $Q_{5,1}$ & $(23,-63,2,2)$ & $(23,3,14,50)$ & {24103122759} \\
				1 & $(3,13,20)$ & $Q_{6,1}$ & $(16,111,-2,-2)$ & $(16,177,10,46)$ & {22173239328} \\
				1 & $(3,13,20)$ & $Q_{7,1}$ & $(27,-27,1,1)$ & $(27,39,13,49)$ & {23620646027} \\
				1 & $(3,13,20)$ & $Q_{8,1}$ & $(89,174,-3,-3)$ & $(89,240,9,45)$ & {21690783833} \\
				1 & $(3,13,20)$ & $Q_{9,1}$ & $(188,-3,1,1)$ & $(188,63,13,49)$ & {23620665004} \\
				1 & $(3,13,20)$ & $Q_{10,1}$ & $(96,0,1,1)$ & $(96,66,13,49)$ & {23620667264} \\
				2 & $(4,11,21)$ & $P_{1,2}$ & $(31,12,0,0)$ & $(31,78,12,48)$ & {23138171647} \\
				2 & $(4,11,21)$ & $P_{2,2}$ & $(8,33,0,0)$ & $(8,99,12,48)$ & {23138188088} \\
				2 & $(4,11,21)$ & $P_{3,2}$ & $(261,63,0,0)$ & $(261,129,12,48)$ & {23138211861} \\
				2 & $(4,11,21)$ & $Q_{1,2}$ & $(184,-33,4,8)$ & $(184,33,16,56)$ & {26995717576} \\
				2 & $(4,11,21)$ & $Q_{2,2}$ & $(85,129,-4,-8)$ & $(85,195,8,40)$ & {19280682373} \\
				2 & $(4,11,21)$ & $Q_{3,2}$ & $(177,132,-4,-8)$ & $(177,198,8,40)$ & {19280684817} \\
				2 & $(4,11,21)$ & $Q_{4,2}$ & $(115,-57,4,8)$ & $(115,9,16,56)$ & {26995698691} \\
				2 & $(4,11,21)$ & $Q_{5,2}$ & $(23,-60,4,8)$ & $(23,6,16,56)$ & {26995696247} \\
				2 & $(4,11,21)$ & $Q_{6,2}$ & $(16,105,-4,-8)$ & $(16,171,8,40)$ & {19280663488} \\
				2 & $(4,11,21)$ & $Q_{7,2}$ & $(27,-24,2,4)$ & $(27,42,14,52)$ & {25066933947} \\
				2 & $(4,11,21)$ & $Q_{8,2}$ & $(89,165,-6,-12)$ & $(89,231,6,36)$ & {17351920073} \\
				2 & $(4,11,21)$ & $Q_{9,2}$ & $(188,3,2,4)$ & $(188,69,14,52)$ & {25066955276} \\
				2 & $(4,11,21)$ & $Q_{10,2}$ & $(96,0,2,4)$ & $(96,66,14,52)$ & {25066952832} \\
				3 & $(5,9,22)$ & $P_{1,3}$ & $(31,15,0,0)$ & $(31,81,12,48)$ & {23138173999} \\
				3 & $(5,9,22)$ & $P_{2,3}$ & $(8,27,0,0)$ & $(8,93,12,48)$ & {23138183384} \\
				3 & $(5,9,22)$ & $P_{3,3}$ & $(261,66,0,0)$ & $(261,132,12,48)$ & {23138214213} \\
				3 & $(5,9,22)$ & $Q_{1,3}$ & $(184,-27,6,18)$ & $(184,39,18,66)$ & {31815854632} \\
				3 & $(5,9,22)$ & $Q_{2,3}$ & $(85,120,-6,-18)$ & $(85,186,6,30)$ & {14460542965} \\
				3 & $(5,9,22)$ & $Q_{3,3}$ & $(177,129,-6,-18)$ & $(177,195,6,30)$ & {14460550113} \\
				3 & $(5,9,22)$ & $Q_{4,3}$ & $(115,-48,6,18)$ & $(115,18,18,66)$ & {31815838099} \\
				3 & $(5,9,22)$ & $Q_{5,3}$ & $(23,-57,6,18)$ & $(23,9,18,66)$ & {31815830951} \\
				3 & $(5,9,22)$ & $Q_{6,3}$ & $(16,99,-6,-18)$ & $(16,165,6,30)$ & {14460526432} \\
				3 & $(5,9,22)$ & $Q_{7,3}$ & $(27,-21,3,9)$ & $(27,45,15,57)$ & {27477002475} \\
				3 & $(5,9,22)$ & $Q_{8,3}$ & $(89,156,-9,-27)$ & $(89,222,3,21)$ & {10121714489} \\
				3 & $(5,9,22)$ & $Q_{9,3}$ & $(188,9,3,9)$ & $(188,75,15,57)$ & {27477026156} \\
				3 & $(5,9,22)$ & $Q_{10,3}$ & $(96,0,3,9)$ & $(96,66,15,57)$ & {27477019008} \\
				4 & $(6,7,23)$ & $P_{1,4}$ & $(31,18,0,0)$ & $(31,84,12,48)$ & {23138176351} \\
				4 & $(6,7,23)$ & $P_{2,4}$ & $(8,21,0,0)$ & $(8,87,12,48)$ & {23138178680} \\
				4 & $(6,7,23)$ & $P_{3,4}$ & $(261,69,0,0)$ & $(261,135,12,48)$ & {23138216565} \\
				4 & $(6,7,23)$ & $Q_{1,4}$ & $(184,-21,8,32)$ & $(184,45,20,80)$ & {38563552904} \\
				4 & $(6,7,23)$ & $Q_{2,4}$ & $(85,111,-8,-32)$ & $(85,177,4,16)$ & {7712842341} \\
				4 & $(6,7,23)$ & $Q_{3,4}$ & $(177,126,-8,-32)$ & $(177,192,4,16)$ & {7712854193} \\
				4 & $(6,7,23)$ & $Q_{4,4}$ & $(115,-39,8,32)$ & $(115,27,20,80)$ & {38563538723} \\
				4 & $(6,7,23)$ & $Q_{5,4}$ & $(23,-54,8,32)$ & $(23,12,20,80)$ & {38563526871} \\
				4 & $(6,7,23)$ & $Q_{6,4}$ & $(16,93,-8,-32)$ & $(16,159,4,16)$ & {7712828160} \\
				4 & $(6,7,23)$ & $Q_{7,4}$ & $(27,-18,4,16)$ & $(27,48,16,64)$ & {30850851611} \\
				4 & $(6,7,23)$ & $Q_{8,4}$ & $(89,147,-12,-48)$ & $(89,213,0,0)$ & {167081} \\
				4 & $(6,7,23)$ & $Q_{9,4}$ & $(188,15,4,16)$ & $(188,81,16,64)$ & {30850877644} \\
				4 & $(6,7,23)$ & $Q_{10,4}$ & $(96,0,4,16)$ & $(96,66,16,64)$ & {30850865792} \\
			\end{longtable}
			\endgroup
			
			\begin{table}[t]
				\centering
				\scriptsize
				\setlength{\tabcolsep}{5pt}
				\caption{Local filler identities for target source coordinate $3t=108$.}\label{tab:ex1-yes-identities}
				\begin{tabularx}{\textwidth}{@{}c c >{\raggedright\arraybackslash}X c@{}}
					\toprule
					pattern & role-code calculation & source-coordinate calculation & $h$-sum \\
					\midrule
					$F_1$ & $31+184+85=300$ & $3a-3b+(108-3a+3b)=108$ & $0+2-2=0$ \\
					$F_2$ & $8+177+115=300$ & $3b+(108-2a+b+c)+(2a-4b-c)=108$ & $0-2+2=0$ \\
					$F_3$ & $261+23+16=300$ & $3c+(a-2b-2c)+(108-a+2b-c)=108$ & $0+2-2=0$ \\
					$F_4$ & $184+27+89=300$ & $-3b+(2a-b-c)+(108-2a+4b+c)=108$ & $2+1-3=0$ \\
					$F_5$ & $85+27+188=300$ & $(108-3a+3b)+(2a-b-c)+(a-2b+c)=108$ & $-2+1+1=0$ \\
					$F_6$ & $177+27+96=300$ & $(108-2a+b+c)+(2a-b-c)+0=108$ & $-2+1+1=0$ \\
					$F_7$ & $115+89+96=300$ & $(2a-4b-c)+(108-2a+4b+c)+0=108$ & $2-3+1=0$ \\
					$F_8$ & $23+89+188=300$ & $(a-2b-2c)+(108-2a+4b+c)+(a-2b+c)=108$ & $2-3+1=0$ \\
					$F_9$ & $16+188+96=300$ & $(108-a+2b-c)+(a-2b+c)+0=108$ & $-2+1+1=0$ \\
					\bottomrule
				\end{tabularx}
			\end{table}

			\begin{table}[t]
				\caption{Private source-coordinate values $\eta_{Q_\ell,i}$ in the two exact-reduction examples.\label{tab:example-exact-private} For example, in the no-instance's group $2$, where $(a_2,b_2,c_2)=(4,12,21)$: $\eta_{Q_2,2}=108-3(4)+3(12)=132$, $\eta_{Q_4,2}=2(4)-4(12)-21=-61$, and $\eta_{Q_8,2}=108-2(4)+4(12)+21=169$.}
\centering
\scriptsize
					\begin{tabular}{@{}c c rrrrrrrrrr@{}}
						\toprule
						Instance & $i$ / $(a_i,b_i,c_i)$ & $Q_1$ & $Q_2$ & $Q_3$ & $Q_4$ & $Q_5$ & $Q_6$ & $Q_7$ & $Q_8$ & $Q_9$ & $Q_{10}$ \\
						\midrule
						yes & $1$ / $(3,13,20)$ & $-39$ & $138$ & $135$ & $-66$ & $-63$ & $111$ & $-27$ & $174$ & $-3$ & $0$ \\
						yes & $2$ / $(4,11,21)$ & $-33$ & $129$ & $132$ & $-57$ & $-60$ & $105$ & $-24$ & $165$ & $3$ & $0$ \\
						yes & $3$ / $(5,9,22)$ & $-27$ & $120$ & $129$ & $-48$ & $-57$ & $99$ & $-21$ & $156$ & $9$ & $0$ \\
						yes & $4$ / $(6,7,23)$ & $-21$ & $111$ & $126$ & $-39$ & $-54$ & $93$ & $-18$ & $147$ & $15$ & $0$ \\
						\midrule
						no & $1$ / $(3,13,20)$ & $-39$ & $138$ & $135$ & $-66$ & $-63$ & $111$ & $-27$ & $174$ & $-3$ & $0$ \\
						no & $2$ / $(4,12,21)$ & $-36$ & $132$ & $133$ & $-61$ & $-62$ & $107$ & $-25$ & $169$ & $1$ & $0$ \\
						no & $3$ / $(5,8,22)$ & $-24$ & $117$ & $128$ & $-44$ & $-55$ & $97$ & $-20$ & $152$ & $11$ & $0$ \\
						no & $4$ / $(6,7,23)$ & $-21$ & $111$ & $126$ & $-39$ & $-54$ & $93$ & $-18$ & $147$ & $15$ & $0$ \\
						\bottomrule
				\end{tabular}
			\end{table}
			
			\newpage
			The forward solution follows Lemma~\ref{lem:exact-forward}: for each of the four groups, two parallel copies of $F_1(i,i,i),F_2(i,i,i),F_3(i,i,i)$ and one copy of $F_4(i,i,i),\ldots,F_9(i,i,i)$ ($48$ filler hyperedge occurrences in total), plus the four main hyperedges $F_0(i,i,i)$ selected by the diagonal source matching, for $52$ hyperedges. Every port then has degree three ($L,L,M$), every private item has degree three ($L,L,L$), and recoloring the incidence multigraph as in Appendix~\ref{app:exact-forgetting} produces $52$ legal output triples of weight $K^\star$ using all $156$ labeled occurrences exactly once. The arithmetic of this solution is audited in full in the next four tables: Table~\ref{tab:ex1-yes-local} lists every one of the $36$ distinct local filler pattern instances with its source-coordinate calculation and encoded sum, Table~\ref{tab:ex1-yes-main} audits the four main edges, and Tables~\ref{tab:ex1-recolor-filler} and~\ref{tab:ex1-recolor-main} display one explicit recolored output matching, consisting of the $48$ filler triples and the $4$ main triples, with each row naming one item from each labeled class. Conversely, applying the reverse chain of Appendix~\ref{app:exact-reverse} to this matching recovers exactly the four diagonal source triples.
			
			\begingroup
			\scriptsize
			\setlength{\tabcolsep}{4pt}
			\begin{longtable}{c c l p{5.6cm} r}
				\caption{Every one of the 36 local filler pattern instances for the ``yes'' example.}\label{tab:ex1-yes-local}\\
				\toprule
				$i$ & pattern & occurrences & source-coordinate calculation & encoded sum \\
				\midrule
				\endfirsthead
				\caption[]{Every one of the 36 local filler pattern instances for the ``yes'' example. (continued)}\\
				\toprule
				$i$ & pattern & occurrences & source-coordinate calculation & encoded sum \\
				\midrule
				\endhead
				\midrule\multicolumn{5}{r}{\emph{continued on next page}}\\
				\endfoot
				\bottomrule
				\endlastfoot
				1 & $F_{1}(1)$ & $P_{1,1}$, $Q_{1,1}$, $Q_{2,1}$ & $9 + (-39) + 138=108$ & {69414571596} \\
				1 & $F_{2}(1)$ & $P_{2,1}$, $Q_{3,1}$, $Q_{4,1}$ & $39 + 135 + (-66)=108$ & {69414571596} \\
				1 & $F_{3}(1)$ & $P_{3,1}$, $Q_{5,1}$, $Q_{6,1}$ & $60 + (-63) + 111=108$ & {69414571596} \\
				1 & $F_{4}(1)$ & $Q_{1,1}$, $Q_{7,1}$, $Q_{8,1}$ & $(-39) + (-27) + 174=108$ & {69414571596} \\
				1 & $F_{5}(1)$ & $Q_{2,1}$, $Q_{7,1}$, $Q_{9,1}$ & $138 + (-27) + (-3)=108$ & {69414571596} \\
				1 & $F_{6}(1)$ & $Q_{3,1}$, $Q_{7,1}$, $Q_{10,1}$ & $135 + (-27) + 0=108$ & {69414571596} \\
				1 & $F_{7}(1)$ & $Q_{4,1}$, $Q_{8,1}$, $Q_{10,1}$ & $(-66) + 174 + 0=108$ & {69414571596} \\
				1 & $F_{8}(1)$ & $Q_{5,1}$, $Q_{8,1}$, $Q_{9,1}$ & $(-63) + 174 + (-3)=108$ & {69414571596} \\
				1 & $F_{9}(1)$ & $Q_{6,1}$, $Q_{9,1}$, $Q_{10,1}$ & $111 + (-3) + 0=108$ & {69414571596} \\
				2 & $F_{1}(2)$ & $P_{1,2}$, $Q_{1,2}$, $Q_{2,2}$ & $12 + (-33) + 129=108$ & {69414571596} \\
				2 & $F_{2}(2)$ & $P_{2,2}$, $Q_{3,2}$, $Q_{4,2}$ & $33 + 132 + (-57)=108$ & {69414571596} \\
				2 & $F_{3}(2)$ & $P_{3,2}$, $Q_{5,2}$, $Q_{6,2}$ & $63 + (-60) + 105=108$ & {69414571596} \\
				2 & $F_{4}(2)$ & $Q_{1,2}$, $Q_{7,2}$, $Q_{8,2}$ & $(-33) + (-24) + 165=108$ & {69414571596} \\
				2 & $F_{5}(2)$ & $Q_{2,2}$, $Q_{7,2}$, $Q_{9,2}$ & $129 + (-24) + 3=108$ & {69414571596} \\
				2 & $F_{6}(2)$ & $Q_{3,2}$, $Q_{7,2}$, $Q_{10,2}$ & $132 + (-24) + 0=108$ & {69414571596} \\
				2 & $F_{7}(2)$ & $Q_{4,2}$, $Q_{8,2}$, $Q_{10,2}$ & $(-57) + 165 + 0=108$ & {69414571596} \\
				2 & $F_{8}(2)$ & $Q_{5,2}$, $Q_{8,2}$, $Q_{9,2}$ & $(-60) + 165 + 3=108$ & {69414571596} \\
				2 & $F_{9}(2)$ & $Q_{6,2}$, $Q_{9,2}$, $Q_{10,2}$ & $105 + 3 + 0=108$ & {69414571596} \\
				3 & $F_{1}(3)$ & $P_{1,3}$, $Q_{1,3}$, $Q_{2,3}$ & $15 + (-27) + 120=108$ & {69414571596} \\
				3 & $F_{2}(3)$ & $P_{2,3}$, $Q_{3,3}$, $Q_{4,3}$ & $27 + 129 + (-48)=108$ & {69414571596} \\
				3 & $F_{3}(3)$ & $P_{3,3}$, $Q_{5,3}$, $Q_{6,3}$ & $66 + (-57) + 99=108$ & {69414571596} \\
				3 & $F_{4}(3)$ & $Q_{1,3}$, $Q_{7,3}$, $Q_{8,3}$ & $(-27) + (-21) + 156=108$ & {69414571596} \\
				3 & $F_{5}(3)$ & $Q_{2,3}$, $Q_{7,3}$, $Q_{9,3}$ & $120 + (-21) + 9=108$ & {69414571596} \\
				3 & $F_{6}(3)$ & $Q_{3,3}$, $Q_{7,3}$, $Q_{10,3}$ & $129 + (-21) + 0=108$ & {69414571596} \\
				3 & $F_{7}(3)$ & $Q_{4,3}$, $Q_{8,3}$, $Q_{10,3}$ & $(-48) + 156 + 0=108$ & {69414571596} \\
				3 & $F_{8}(3)$ & $Q_{5,3}$, $Q_{8,3}$, $Q_{9,3}$ & $(-57) + 156 + 9=108$ & {69414571596} \\
				3 & $F_{9}(3)$ & $Q_{6,3}$, $Q_{9,3}$, $Q_{10,3}$ & $99 + 9 + 0=108$ & {69414571596} \\
				4 & $F_{1}(4)$ & $P_{1,4}$, $Q_{1,4}$, $Q_{2,4}$ & $18 + (-21) + 111=108$ & {69414571596} \\
				4 & $F_{2}(4)$ & $P_{2,4}$, $Q_{3,4}$, $Q_{4,4}$ & $21 + 126 + (-39)=108$ & {69414571596} \\
				4 & $F_{3}(4)$ & $P_{3,4}$, $Q_{5,4}$, $Q_{6,4}$ & $69 + (-54) + 93=108$ & {69414571596} \\
				4 & $F_{4}(4)$ & $Q_{1,4}$, $Q_{7,4}$, $Q_{8,4}$ & $(-21) + (-18) + 147=108$ & {69414571596} \\
				4 & $F_{5}(4)$ & $Q_{2,4}$, $Q_{7,4}$, $Q_{9,4}$ & $111 + (-18) + 15=108$ & {69414571596} \\
				4 & $F_{6}(4)$ & $Q_{3,4}$, $Q_{7,4}$, $Q_{10,4}$ & $126 + (-18) + 0=108$ & {69414571596} \\
				4 & $F_{7}(4)$ & $Q_{4,4}$, $Q_{8,4}$, $Q_{10,4}$ & $(-39) + 147 + 0=108$ & {69414571596} \\
				4 & $F_{8}(4)$ & $Q_{5,4}$, $Q_{8,4}$, $Q_{9,4}$ & $(-54) + 147 + 15=108$ & {69414571596} \\
				4 & $F_{9}(4)$ & $Q_{6,4}$, $Q_{9,4}$, $Q_{10,4}$ & $93 + 15 + 0=108$ & {69414571596} \\
			\end{longtable}
			\endgroup
			
			\begin{table}[t]
				\centering
				\small
				\caption{The four main edges and their encoded sums for the ``yes'' example.}\label{tab:ex1-yes-main}
				\begin{tabular}{c l c r}
					\toprule
					edge & occurrences & source values & encoded sum \\
					\midrule
					$M_1$ & $P_{1,1}$, $P_{2,1}$, $P_{3,1}$ & $3+13+20=36$ & {69414571596} \\
					$M_2$ & $P_{1,2}$, $P_{2,2}$, $P_{3,2}$ & $4+11+21=36$ & {69414571596} \\
					$M_3$ & $P_{1,3}$, $P_{2,3}$, $P_{3,3}$ & $5+9+22=36$ & {69414571596} \\
					$M_4$ & $P_{1,4}$, $P_{2,4}$, $P_{3,4}$ & $6+7+23=36$ & {69414571596} \\
					\bottomrule
				\end{tabular}
			\end{table}
			
			\begingroup
			\scriptsize
			\renewcommand{\arraystretch}{0.78}
			\setlength{\tabcolsep}{5pt}
			\begin{longtable}{l c c c r}
				\caption{The 48 recolored filler triples in one explicit feasible output matching for the ``yes'' instance.}\label{tab:ex1-recolor-filler}\\
				\toprule
				unlabeled edge & $X^\star$ occurrence & $Y^\star$ occurrence & $Z^\star$ occurrence & sum \\
				\midrule
				\endfirsthead
				\caption[]{The 48 recolored filler triples in one explicit feasible output matching for the ``yes'' instance. (continued)}\\
				\toprule
				unlabeled edge & $X^\star$ occurrence & $Y^\star$ occurrence & $Z^\star$ occurrence & sum \\
				\midrule
				\endhead
				\midrule\multicolumn{5}{r}{\emph{continued on next page}}\\
				\endfoot
				\bottomrule
				\endlastfoot
				$F_{1}^{(a)}(1)$ & $P^{X}_{1,1}$ & $Q^{Y}_{1,1}$ & $Q^{Z}_{2,1}$ & {69414571596} \\
				$F_{1}^{(b)}(1)$ & $Q^{X}_{1,1}$ & $Q^{Y}_{2,1}$ & $P^{Z}_{1,1}$ & {69414571596} \\
				$F_{2}^{(a)}(1)$ & $Q^{X}_{4,1}$ & $P^{Y}_{2,1}$ & $Q^{Z}_{3,1}$ & {69414571596} \\
				$F_{2}^{(b)}(1)$ & $Q^{X}_{3,1}$ & $Q^{Y}_{4,1}$ & $P^{Z}_{2,1}$ & {69414571596} \\
				$F_{3}^{(a)}(1)$ & $Q^{X}_{6,1}$ & $P^{Y}_{3,1}$ & $Q^{Z}_{5,1}$ & {69414571596} \\
				$F_{3}^{(b)}(1)$ & $P^{X}_{3,1}$ & $Q^{Y}_{5,1}$ & $Q^{Z}_{6,1}$ & {69414571596} \\
				$F_{4}(1)$ & $Q^{X}_{7,1}$ & $Q^{Y}_{8,1}$ & $Q^{Z}_{1,1}$ & {69414571596} \\
				$F_{5}(1)$ & $Q^{X}_{2,1}$ & $Q^{Y}_{7,1}$ & $Q^{Z}_{9,1}$ & {69414571596} \\
				$F_{6}(1)$ & $Q^{X}_{10,1}$ & $Q^{Y}_{3,1}$ & $Q^{Z}_{7,1}$ & {69414571596} \\
				$F_{7}(1)$ & $Q^{X}_{8,1}$ & $Q^{Y}_{10,1}$ & $Q^{Z}_{4,1}$ & {69414571596} \\
				$F_{8}(1)$ & $Q^{X}_{5,1}$ & $Q^{Y}_{9,1}$ & $Q^{Z}_{8,1}$ & {69414571596} \\
				$F_{9}(1)$ & $Q^{X}_{9,1}$ & $Q^{Y}_{6,1}$ & $Q^{Z}_{10,1}$ & {69414571596} \\
				$F_{1}^{(a)}(2)$ & $Q^{X}_{2,2}$ & $P^{Y}_{1,2}$ & $Q^{Z}_{1,2}$ & {69414571596} \\
				$F_{1}^{(b)}(2)$ & $Q^{X}_{1,2}$ & $Q^{Y}_{2,2}$ & $P^{Z}_{1,2}$ & {69414571596} \\
				$F_{2}^{(a)}(2)$ & $P^{X}_{2,2}$ & $Q^{Y}_{4,2}$ & $Q^{Z}_{3,2}$ & {69414571596} \\
				$F_{2}^{(b)}(2)$ & $Q^{X}_{3,2}$ & $P^{Y}_{2,2}$ & $Q^{Z}_{4,2}$ & {69414571596} \\
				$F_{3}^{(a)}(2)$ & $P^{X}_{3,2}$ & $Q^{Y}_{5,2}$ & $Q^{Z}_{6,2}$ & {69414571596} \\
				$F_{3}^{(b)}(2)$ & $Q^{X}_{5,2}$ & $Q^{Y}_{6,2}$ & $P^{Z}_{3,2}$ & {69414571596} \\
				$F_{4}(2)$ & $Q^{X}_{7,2}$ & $Q^{Y}_{1,2}$ & $Q^{Z}_{8,2}$ & {69414571596} \\
				$F_{5}(2)$ & $Q^{X}_{9,2}$ & $Q^{Y}_{7,2}$ & $Q^{Z}_{2,2}$ & {69414571596} \\
				$F_{6}(2)$ & $Q^{X}_{10,2}$ & $Q^{Y}_{3,2}$ & $Q^{Z}_{7,2}$ & {69414571596} \\
				$F_{7}(2)$ & $Q^{X}_{4,2}$ & $Q^{Y}_{8,2}$ & $Q^{Z}_{10,2}$ & {69414571596} \\
				$F_{8}(2)$ & $Q^{X}_{8,2}$ & $Q^{Y}_{9,2}$ & $Q^{Z}_{5,2}$ & {69414571596} \\
				$F_{9}(2)$ & $Q^{X}_{6,2}$ & $Q^{Y}_{10,2}$ & $Q^{Z}_{9,2}$ & {69414571596} \\
				$F_{1}^{(a)}(3)$ & $Q^{X}_{1,3}$ & $Q^{Y}_{2,3}$ & $P^{Z}_{1,3}$ & {69414571596} \\
				$F_{1}^{(b)}(3)$ & $P^{X}_{1,3}$ & $Q^{Y}_{1,3}$ & $Q^{Z}_{2,3}$ & {69414571596} \\
				$F_{2}^{(a)}(3)$ & $P^{X}_{2,3}$ & $Q^{Y}_{4,3}$ & $Q^{Z}_{3,3}$ & {69414571596} \\
				$F_{2}^{(b)}(3)$ & $Q^{X}_{3,3}$ & $P^{Y}_{2,3}$ & $Q^{Z}_{4,3}$ & {69414571596} \\
				$F_{3}^{(a)}(3)$ & $Q^{X}_{5,3}$ & $P^{Y}_{3,3}$ & $Q^{Z}_{6,3}$ & {69414571596} \\
				$F_{3}^{(b)}(3)$ & $Q^{X}_{6,3}$ & $Q^{Y}_{5,3}$ & $P^{Z}_{3,3}$ & {69414571596} \\
				$F_{4}(3)$ & $Q^{X}_{7,3}$ & $Q^{Y}_{8,3}$ & $Q^{Z}_{1,3}$ & {69414571596} \\
				$F_{5}(3)$ & $Q^{X}_{2,3}$ & $Q^{Y}_{7,3}$ & $Q^{Z}_{9,3}$ & {69414571596} \\
				$F_{6}(3)$ & $Q^{X}_{10,3}$ & $Q^{Y}_{3,3}$ & $Q^{Z}_{7,3}$ & {69414571596} \\
				$F_{7}(3)$ & $Q^{X}_{4,3}$ & $Q^{Y}_{10,3}$ & $Q^{Z}_{8,3}$ & {69414571596} \\
				$F_{8}(3)$ & $Q^{X}_{8,3}$ & $Q^{Y}_{9,3}$ & $Q^{Z}_{5,3}$ & {69414571596} \\
				$F_{9}(3)$ & $Q^{X}_{9,3}$ & $Q^{Y}_{6,3}$ & $Q^{Z}_{10,3}$ & {69414571596} \\
				$F_{1}^{(a)}(4)$ & $P^{X}_{1,4}$ & $Q^{Y}_{1,4}$ & $Q^{Z}_{2,4}$ & {69414571596} \\
				$F_{1}^{(b)}(4)$ & $Q^{X}_{1,4}$ & $Q^{Y}_{2,4}$ & $P^{Z}_{1,4}$ & {69414571596} \\
				$F_{2}^{(a)}(4)$ & $Q^{X}_{3,4}$ & $P^{Y}_{2,4}$ & $Q^{Z}_{4,4}$ & {69414571596} \\
				$F_{2}^{(b)}(4)$ & $Q^{X}_{4,4}$ & $Q^{Y}_{3,4}$ & $P^{Z}_{2,4}$ & {69414571596} \\
				$F_{3}^{(a)}(4)$ & $P^{X}_{3,4}$ & $Q^{Y}_{6,4}$ & $Q^{Z}_{5,4}$ & {69414571596} \\
				$F_{3}^{(b)}(4)$ & $Q^{X}_{5,4}$ & $P^{Y}_{3,4}$ & $Q^{Z}_{6,4}$ & {69414571596} \\
				$F_{4}(4)$ & $Q^{X}_{7,4}$ & $Q^{Y}_{8,4}$ & $Q^{Z}_{1,4}$ & {69414571596} \\
				$F_{5}(4)$ & $Q^{X}_{2,4}$ & $Q^{Y}_{9,4}$ & $Q^{Z}_{7,4}$ & {69414571596} \\
				$F_{6}(4)$ & $Q^{X}_{10,4}$ & $Q^{Y}_{7,4}$ & $Q^{Z}_{3,4}$ & {69414571596} \\
				$F_{7}(4)$ & $Q^{X}_{8,4}$ & $Q^{Y}_{4,4}$ & $Q^{Z}_{10,4}$ & {69414571596} \\
				$F_{8}(4)$ & $Q^{X}_{9,4}$ & $Q^{Y}_{5,4}$ & $Q^{Z}_{8,4}$ & {69414571596} \\
				$F_{9}(4)$ & $Q^{X}_{6,4}$ & $Q^{Y}_{10,4}$ & $Q^{Z}_{9,4}$ & {69414571596} \\
			\end{longtable}
			\endgroup
			
			\begin{table}[t]
				\centering
				\small
				\caption{The 4 recolored main triples in one explicit feasible output matching for the ``yes'' instance.}\label{tab:ex1-recolor-main}
				\begin{tabular}{l c c c r}
					\toprule
					unlabeled edge & $X^\star$ occurrence & $Y^\star$ occurrence & $Z^\star$ occurrence & sum \\
					\midrule
					$M1=F_0(1,1,1)$ & $P^{X}_{2,1}$ & $P^{Y}_{1,1}$ & $P^{Z}_{3,1}$ & {69414571596} \\
					$M2=F_0(2,2,2)$ & $P^{X}_{1,2}$ & $P^{Y}_{3,2}$ & $P^{Z}_{2,2}$ & {69414571596} \\
					$M3=F_0(3,3,3)$ & $P^{X}_{3,3}$ & $P^{Y}_{1,3}$ & $P^{Z}_{2,3}$ & {69414571596} \\
					$M4=F_0(4,4,4)$ & $P^{X}_{2,4}$ & $P^{Y}_{1,4}$ & $P^{Z}_{3,4}$ & {69414571596} \\
					\bottomrule
				\end{tabular}
			\end{table}

			\subsubsection{A no-instance}
			Now change only the middle class:
			\[
			A=\mset{3,4,5,6},\qquad B=\mset{13,12,8,7},\qquad C=\mset{20,21,22,23}.
			\]
			The class sums remain $18$, $40$, $86$, so the target is again forced to $t=36$. The complete list of ordered index triples with $a_i+b_j+c_k=36$ is
			\[
			(1,1,1),\quad(1,2,2),\quad(2,2,1),\quad(3,3,4),\quad(4,3,3),\quad(4,4,4).
			\]
			This source instance has no feasible matching: the occurrence $a_2=4$ appears only in the triple $(2,2,1)$, and $a_3=5$ appears only in $(3,3,4)$, so any perfect matching would have to select both; but after selecting $(2,2,1)$, the two possible triples containing $a_1=3$ are both blocked: $(1,1,1)$ reuses $c_1$, while $(1,2,2)$ reuses $b_2$. Hence $a_1$ cannot be matched, and no four-triple source matching exists. The occurrence construction is unchanged ($52$ underlying occurrences, identical output catalogues; the changed private coordinates are in Table~\ref{tab:example-exact-private}), and so is the encoding: the extreme coordinates are again $-66$, $-12$, and $-48$, so the same shifts $(0,66,12,48)$, target digits $(300,306,36,144)$, base $L=784$, and encoded target $K^\star=69414571596$ apply. Table~\ref{tab:ex1-no-weights} lists all $52$ encoded weights of the no-instance, and Table~\ref{tab:ex1-no-identities} verifies its local filler identities. The $48$ local filler hyperedges remain available exactly as before, and by Theorem~\ref{thm:main-exact} the constructed symmetric instance is infeasible: the reverse argument shows that any feasible output matching would force the filler multiplicities \eqref{eq:forced-multiplicities} and leave four disjoint main edges recovering a source matching, which does not exist.
			
			\begingroup
			\scriptsize
			\renewcommand{\arraystretch}{0.78}
			\setlength{\tabcolsep}{4pt}
			\begin{longtable}{c c c c c r}
				\caption{All 52 vector weights, shifted digit vectors, and encoded positive integer weights for the ``no'' instance.}\label{tab:ex1-no-weights}\\
				\toprule
				$i$ & $(a_i,b_i,c_i)$ & item $u$ & $\omega(u)$ & $\bar\omega(u)$ & $W(u)$ \\
				\midrule
				\endfirsthead
				\caption[]{All 52 vector weights, shifted digit vectors, and encoded positive integer weights for the ``no'' instance. (continued)}\\
				\toprule
				$i$ & $(a_i,b_i,c_i)$ & item $u$ & $\omega(u)$ & $\bar\omega(u)$ & $W(u)$ \\
				\midrule
				\endhead
				\midrule\multicolumn{6}{r}{\emph{continued on next page}}\\
				\endfoot
				\bottomrule
				\endlastfoot
				1 & $(3,13,20)$ & $P_{1,1}$ & $(31,9,0,0)$ & $(31,75,12,48)$ & {23138169295} \\
				1 & $(3,13,20)$ & $P_{2,1}$ & $(8,39,0,0)$ & $(8,105,12,48)$ & {23138192792} \\
				1 & $(3,13,20)$ & $P_{3,1}$ & $(261,60,0,0)$ & $(261,126,12,48)$ & {23138209509} \\
				1 & $(3,13,20)$ & $Q_{1,1}$ & $(184,-39,2,2)$ & $(184,27,14,50)$ & {24103141736} \\
				1 & $(3,13,20)$ & $Q_{2,1}$ & $(85,138,-2,-2)$ & $(85,204,10,46)$ & {22173260565} \\
				1 & $(3,13,20)$ & $Q_{3,1}$ & $(177,135,-2,-2)$ & $(177,201,10,46)$ & {22173258305} \\
				1 & $(3,13,20)$ & $Q_{4,1}$ & $(115,-66,2,2)$ & $(115,0,14,50)$ & {24103120499} \\
				1 & $(3,13,20)$ & $Q_{5,1}$ & $(23,-63,2,2)$ & $(23,3,14,50)$ & {24103122759} \\
				1 & $(3,13,20)$ & $Q_{6,1}$ & $(16,111,-2,-2)$ & $(16,177,10,46)$ & {22173239328} \\
				1 & $(3,13,20)$ & $Q_{7,1}$ & $(27,-27,1,1)$ & $(27,39,13,49)$ & {23620646027} \\
				1 & $(3,13,20)$ & $Q_{8,1}$ & $(89,174,-3,-3)$ & $(89,240,9,45)$ & {21690783833} \\
				1 & $(3,13,20)$ & $Q_{9,1}$ & $(188,-3,1,1)$ & $(188,63,13,49)$ & {23620665004} \\
				1 & $(3,13,20)$ & $Q_{10,1}$ & $(96,0,1,1)$ & $(96,66,13,49)$ & {23620667264} \\
				2 & $(4,12,21)$ & $P_{1,2}$ & $(31,12,0,0)$ & $(31,78,12,48)$ & {23138171647} \\
				2 & $(4,12,21)$ & $P_{2,2}$ & $(8,36,0,0)$ & $(8,102,12,48)$ & {23138190440} \\
				2 & $(4,12,21)$ & $P_{3,2}$ & $(261,63,0,0)$ & $(261,129,12,48)$ & {23138211861} \\
				2 & $(4,12,21)$ & $Q_{1,2}$ & $(184,-36,4,8)$ & $(184,30,16,56)$ & {26995715224} \\
				2 & $(4,12,21)$ & $Q_{2,2}$ & $(85,132,-4,-8)$ & $(85,198,8,40)$ & {19280684725} \\
				2 & $(4,12,21)$ & $Q_{3,2}$ & $(177,133,-4,-8)$ & $(177,199,8,40)$ & {19280685601} \\
				2 & $(4,12,21)$ & $Q_{4,2}$ & $(115,-61,4,8)$ & $(115,5,16,56)$ & {26995695555} \\
				2 & $(4,12,21)$ & $Q_{5,2}$ & $(23,-62,4,8)$ & $(23,4,16,56)$ & {26995694679} \\
				2 & $(4,12,21)$ & $Q_{6,2}$ & $(16,107,-4,-8)$ & $(16,173,8,40)$ & {19280665056} \\
				2 & $(4,12,21)$ & $Q_{7,2}$ & $(27,-25,2,4)$ & $(27,41,14,52)$ & {25066933163} \\
				2 & $(4,12,21)$ & $Q_{8,2}$ & $(89,169,-6,-12)$ & $(89,235,6,36)$ & {17351923209} \\
				2 & $(4,12,21)$ & $Q_{9,2}$ & $(188,1,2,4)$ & $(188,67,14,52)$ & {25066953708} \\
				2 & $(4,12,21)$ & $Q_{10,2}$ & $(96,0,2,4)$ & $(96,66,14,52)$ & {25066952832} \\
				3 & $(5,8,22)$ & $P_{1,3}$ & $(31,15,0,0)$ & $(31,81,12,48)$ & {23138173999} \\
				3 & $(5,8,22)$ & $P_{2,3}$ & $(8,24,0,0)$ & $(8,90,12,48)$ & {23138181032} \\
				3 & $(5,8,22)$ & $P_{3,3}$ & $(261,66,0,0)$ & $(261,132,12,48)$ & {23138214213} \\
				3 & $(5,8,22)$ & $Q_{1,3}$ & $(184,-24,6,18)$ & $(184,42,18,66)$ & {31815856984} \\
				3 & $(5,8,22)$ & $Q_{2,3}$ & $(85,117,-6,-18)$ & $(85,183,6,30)$ & {14460540613} \\
				3 & $(5,8,22)$ & $Q_{3,3}$ & $(177,128,-6,-18)$ & $(177,194,6,30)$ & {14460549329} \\
				3 & $(5,8,22)$ & $Q_{4,3}$ & $(115,-44,6,18)$ & $(115,22,18,66)$ & {31815841235} \\
				3 & $(5,8,22)$ & $Q_{5,3}$ & $(23,-55,6,18)$ & $(23,11,18,66)$ & {31815832519} \\
				3 & $(5,8,22)$ & $Q_{6,3}$ & $(16,97,-6,-18)$ & $(16,163,6,30)$ & {14460524864} \\
				3 & $(5,8,22)$ & $Q_{7,3}$ & $(27,-20,3,9)$ & $(27,46,15,57)$ & {27477003259} \\
				3 & $(5,8,22)$ & $Q_{8,3}$ & $(89,152,-9,-27)$ & $(89,218,3,21)$ & {10121711353} \\
				3 & $(5,8,22)$ & $Q_{9,3}$ & $(188,11,3,9)$ & $(188,77,15,57)$ & {27477027724} \\
				3 & $(5,8,22)$ & $Q_{10,3}$ & $(96,0,3,9)$ & $(96,66,15,57)$ & {27477019008} \\
				4 & $(6,7,23)$ & $P_{1,4}$ & $(31,18,0,0)$ & $(31,84,12,48)$ & {23138176351} \\
				4 & $(6,7,23)$ & $P_{2,4}$ & $(8,21,0,0)$ & $(8,87,12,48)$ & {23138178680} \\
				4 & $(6,7,23)$ & $P_{3,4}$ & $(261,69,0,0)$ & $(261,135,12,48)$ & {23138216565} \\
				4 & $(6,7,23)$ & $Q_{1,4}$ & $(184,-21,8,32)$ & $(184,45,20,80)$ & {38563552904} \\
				4 & $(6,7,23)$ & $Q_{2,4}$ & $(85,111,-8,-32)$ & $(85,177,4,16)$ & {7712842341} \\
				4 & $(6,7,23)$ & $Q_{3,4}$ & $(177,126,-8,-32)$ & $(177,192,4,16)$ & {7712854193} \\
				4 & $(6,7,23)$ & $Q_{4,4}$ & $(115,-39,8,32)$ & $(115,27,20,80)$ & {38563538723} \\
				4 & $(6,7,23)$ & $Q_{5,4}$ & $(23,-54,8,32)$ & $(23,12,20,80)$ & {38563526871} \\
				4 & $(6,7,23)$ & $Q_{6,4}$ & $(16,93,-8,-32)$ & $(16,159,4,16)$ & {7712828160} \\
				4 & $(6,7,23)$ & $Q_{7,4}$ & $(27,-18,4,16)$ & $(27,48,16,64)$ & {30850851611} \\
				4 & $(6,7,23)$ & $Q_{8,4}$ & $(89,147,-12,-48)$ & $(89,213,0,0)$ & {167081} \\
				4 & $(6,7,23)$ & $Q_{9,4}$ & $(188,15,4,16)$ & $(188,81,16,64)$ & {30850877644} \\
				4 & $(6,7,23)$ & $Q_{10,4}$ & $(96,0,4,16)$ & $(96,66,16,64)$ & {30850865792} \\
			\end{longtable}
			\endgroup
			
			\begin{table}[t]
				\centering
				\scriptsize
				\setlength{\tabcolsep}{5pt}
				\caption{Local filler identities for target source coordinate $3t=108$.}\label{tab:ex1-no-identities}
				\begin{tabularx}{\textwidth}{@{}c c >{\raggedright\arraybackslash}X c@{}}
					\toprule
					pattern & role-code calculation & source-coordinate calculation & $h$-sum \\
					\midrule
					$F_1$ & $31+184+85=300$ & $3a-3b+(108-3a+3b)=108$ & $0+2-2=0$ \\
					$F_2$ & $8+177+115=300$ & $3b+(108-2a+b+c)+(2a-4b-c)=108$ & $0-2+2=0$ \\
					$F_3$ & $261+23+16=300$ & $3c+(a-2b-2c)+(108-a+2b-c)=108$ & $0+2-2=0$ \\
					$F_4$ & $184+27+89=300$ & $-3b+(2a-b-c)+(108-2a+4b+c)=108$ & $2+1-3=0$ \\
					$F_5$ & $85+27+188=300$ & $(108-3a+3b)+(2a-b-c)+(a-2b+c)=108$ & $-2+1+1=0$ \\
					$F_6$ & $177+27+96=300$ & $(108-2a+b+c)+(2a-b-c)+0=108$ & $-2+1+1=0$ \\
					$F_7$ & $115+89+96=300$ & $(2a-4b-c)+(108-2a+4b+c)+0=108$ & $2-3+1=0$ \\
					$F_8$ & $23+89+188=300$ & $(a-2b-2c)+(108-2a+4b+c)+(a-2b+c)=108$ & $2-3+1=0$ \\
					$F_9$ & $16+188+96=300$ & $(108-a+2b-c)+(a-2b+c)+0=108$ & $-2+1+1=0$ \\
					\bottomrule
				\end{tabularx}
			\end{table}

			\subsection{Examples for the Gap Construction}\label{app:examples-gap}
			
			The two one-group examples ($n=1$; the group index is suppressed) isolate the mechanism of the gap analysis: the twelve filler triples form a fixed local scaffold present in both instances, and the single main triple is present if and only if the source target equation holds. Here $S=\{P_1,P_2,P_3,Q_1,\ldots,Q_{10}\}$, the output classes are $S^X,S^Y,S^Z$ with $13$ items each, and since the only group index is $i=1$, the last two vector coordinates of a role $R$ are both $h_R$.
			
			Both examples use the same incidence coloring, shown in Table~\ref{tab:example-coloring}: two parallel copies of $F_1,F_2,F_3$, one copy of $F_4,\ldots,F_9$, and, in the yes-instance only, one copy of $F_0$. Across the thirteen rows, every role appears exactly once in each class column; if the $F_0$ row is deleted, every private $Q$-copy is still used, while precisely $P_1^X,P_2^Y,P_3^Z$ remain unused.
			
			\begin{table}[t]
				\caption{An explicit incidence coloring for the one-group examples.\label{tab:example-coloring} The row $F_0$ is used only in the yes-instance. Superscripts denote physical output classes, not new numerical roles; reading each row gives one legal class-transversal triple.}
\centering
\small
					\resizebox{\linewidth}{!}{%
\begin{tabular}{@{}c c c c@{\qquad}c c c c@{}}
						\toprule
						Hyperedge & from $S^X$ & from $S^Y$ & from $S^Z$ & Hyperedge & from $S^X$ & from $S^Y$ & from $S^Z$\\
						\midrule
						$F_0$   & $P_1^X$ & $P_2^Y$ & $P_3^Z$ & $F_4$ & $Q_8^X$ & $Q_7^Y$ & $Q_1^Z$\\
						$F_1^a$ & $Q_1^X$ & $P_1^Y$ & $Q_2^Z$ & $F_5$ & $Q_9^X$ & $Q_2^Y$ & $Q_7^Z$\\
						$F_1^b$ & $Q_2^X$ & $Q_1^Y$ & $P_1^Z$ & $F_6$ & $Q_7^X$ & $Q_{10}^Y$ & $Q_3^Z$\\
						$F_2^a$ & $P_2^X$ & $Q_3^Y$ & $Q_4^Z$ & $F_7$ & $Q_4^X$ & $Q_8^Y$ & $Q_{10}^Z$\\
						$F_2^b$ & $Q_3^X$ & $Q_4^Y$ & $P_2^Z$ & $F_8$ & $Q_5^X$ & $Q_9^Y$ & $Q_8^Z$\\
						$F_3^a$ & $P_3^X$ & $Q_5^Y$ & $Q_6^Z$ & $F_9$ & $Q_{10}^X$ & $Q_6^Y$ & $Q_9^Z$\\
						$F_3^b$ & $Q_6^X$ & $P_3^Y$ & $Q_5^Z$ & & & & \\
						\bottomrule
				\end{tabular}}
			\end{table}
			
			\subsubsection{A yes-instance}
			Take $A=\{1\}$, $B=\{2\}$, $C=\{3\}$, $t=6$; the unique source triple satisfies $1+2+3=6$, so $\OPT_{\mathrm{N}}=1$. The unshifted source coordinates are
			\[
			\begin{array}{c|rrrrrrrrrrrrr}
				R&P_1&P_2&P_3&Q_1&Q_2&Q_3&Q_4&Q_5&Q_6&Q_7&Q_8&Q_9&Q_{10}\\
				\hline
				\eta_R&3&6&9&-6&21&21&-9&-9&18&-3&27&0&0
			\end{array}
			\]
			The smallest source coordinate is $-9$ and the smallest group coefficient is $-3$, so choose $D_1=9$ and $D_2=D_3=3$; the shifted target digits are $(300,45,9,9)$. The largest role digit is $261$, and $3\cdot261=783$, so $L=784$ satisfies the no-carry requirement in every coordinate, giving the target
			\[
			K^\star_{\mathrm{yes}}=300+45L+9L^2+9L^3=4342580220.
			\]
			Table~\ref{tab:ex2-yes-weights} lists all thirteen encoded item weights; for example, $W(Q_1)=184+3L+5L^2+5L^3=2412527336$, and the small value of $W(Q_8)$ is not an error, since its two group digits are zero after shifting. Tables~\ref{tab:ex2-pattern-audit} and~\ref{tab:ex2-scalar-audit} then verify every permitted pattern at the vector and scalar levels: because $n=1$, the group and group-square sums coincide, so the coordinate table records their common check and the scalar table records the packed integer equality for each of the ten patterns.
			
			{\small
				\begin{longtable}{@{}c r r r r@{}}
					\caption{All encoded weights in the one-group yes-instance.}\label{tab:ex2-yes-weights}\\
					\toprule
					Role & $\rho_R$ & $\eta_R$ & shifted pair $(\eta_R+9,h_R+3)$ & $W(R)$\\
					\midrule
					\endfirsthead
					\toprule
					Role & $\rho_R$ & $\eta_R$ & shifted pair $(\eta_R+9,h_R+3)$ & $W(R)$\\
					\midrule
					\endhead
					$P_1$&31&$3$&$(12,3)$&$1447524319$\\
					$P_2$&8&$6$&$(15,3)$&$1447526648$\\
					$P_3$&261&$9$&$(18,3)$&$1447529253$\\
					$Q_1$&184&$-6$&$(3,5)$&$2412527336$\\
					$Q_2$&85&$21$&$(30,1)$&$482528565$\\
					$Q_3$&177&$21$&$(30,1)$&$482528657$\\
					$Q_4$&115&$-9$&$(0,5)$&$2412524915$\\
					$Q_5$&23&$-9$&$(0,5)$&$2412524823$\\
					$Q_6$&16&$18$&$(27,1)$&$482526144$\\
					$Q_7$&27&$-3$&$(6,4)$&$1930024571$\\
					$Q_8$&89&$27$&$(36,0)$&$28313$\\
					$Q_9$&188&$0$&$(9,4)$&$1930027084$\\
					$Q_{10}$&96&$0$&$(9,4)$&$1930026992$\\
					\bottomrule
			\end{longtable}}
			
			{\small
				\begin{longtable}{@{}c l l l@{}}
					\caption{Coordinate audit for the ten permitted patterns in the one-group yes-instance.}\label{tab:ex2-pattern-audit}\\
					\toprule
					Pattern & role-code sum & source-coordinate sum & group-coefficient sum\\
					\midrule
					\endfirsthead
					\toprule
					Pattern & role-code sum & source-coordinate sum & group-coefficient sum\\
					\midrule
					\endhead
					$F_0$&$31+8+261=300$&$3+6+9=18$&$0+0+0=0$\\
					$F_1$&$31+184+85=300$&$3-6+21=18$&$0+2-2=0$\\
					$F_2$&$8+177+115=300$&$6+21-9=18$&$0-2+2=0$\\
					$F_3$&$261+23+16=300$&$9-9+18=18$&$0+2-2=0$\\
					$F_4$&$184+27+89=300$&$-6-3+27=18$&$2+1-3=0$\\
					$F_5$&$85+27+188=300$&$21-3+0=18$&$-2+1+1=0$\\
					$F_6$&$177+27+96=300$&$21-3+0=18$&$-2+1+1=0$\\
					$F_7$&$115+89+96=300$&$-9+27+0=18$&$2-3+1=0$\\
					$F_8$&$23+89+188=300$&$-9+27+0=18$&$2-3+1=0$\\
					$F_9$&$16+188+96=300$&$18+0+0=18$&$-2+1+1=0$\\
					\bottomrule
			\end{longtable}}
			
			\begingroup
			\small
			\setlength{\LTcapwidth}{\textwidth}
			\renewcommand{\arraystretch}{1.25}
			\begin{longtable}{@{}c l@{}}
				\caption{Ordinary encoded target-sum audit for the one-group yes-instance.}\label{tab:ex2-scalar-audit}\\
				\toprule
				Pattern & encoded equality\\
				\midrule
				\endfirsthead
				\toprule
				Pattern & encoded equality\\
				\midrule
				\endhead
				$F_0$&$1447524319+1447526648+1447529253=K^\star_{\rm yes}$\\
				$F_1$&$1447524319+2412527336+482528565=K^\star_{\rm yes}$\\
				$F_2$&$1447526648+482528657+2412524915=K^\star_{\rm yes}$\\
				$F_3$&$1447529253+2412524823+482526144=K^\star_{\rm yes}$\\
				$F_4$&$2412527336+1930024571+28313=K^\star_{\rm yes}$\\
				$F_5$&$482528565+1930024571+1930027084=K^\star_{\rm yes}$\\
				$F_6$&$482528657+1930024571+1930026992=K^\star_{\rm yes}$\\
				$F_7$&$2412524915+28313+1930026992=K^\star_{\rm yes}$\\
				$F_8$&$2412524823+28313+1930027084=K^\star_{\rm yes}$\\
				$F_9$&$482526144+1930027084+1930026992=K^\star_{\rm yes}$\\
				\bottomrule
			\end{longtable}
			\endgroup
			
			The thirteen triples of Table~\ref{tab:example-coloring} (including $F_0$, legal since $3\cdot1+3\cdot2+3\cdot3=18=3t$) form a perfect symmetric matching, so $\OPT_{\mathrm{SN}}=13=13n$, confirming Lemma~\ref{lem:forward-partial}.
			
			\subsubsection{A no-instance}
			Now take $A=\{1\}$, $B=\{2\}$, $C=\{4\}$, $t=6$; the unique class-transversal source triple has sum $1+2+4=7\ne6$, so $\OPT_{\mathrm{N}}=0$. The source coordinates become
			\[
			\begin{array}{c|rrrrrrrrrrrrr}
				R&P_1&P_2&P_3&Q_1&Q_2&Q_3&Q_4&Q_5&Q_6&Q_7&Q_8&Q_9&Q_{10}\\
				\hline
				\eta_R&3&6&12&-6&21&22&-10&-11&17&-4&28&1&0
			\end{array}
			\]
			Choose $D_1=11$, $D_2=D_3=3$, so the shifted target digits are $(300,51,9,9)$; the same base $L=784$ remains valid, and $K^\star_{\mathrm{no}}=300+51L+9L^2+9L^3=4342584924$. Table~\ref{tab:ex2-no-weights} lists the thirteen encoded weights of the no-instance.
			{\small
				\begin{longtable}{@{}c r r r r@{}}
					\caption{All encoded weights in the one-group no-instance.}\label{tab:ex2-no-weights}\\
					\toprule
					Role & $\rho_R$ & $\eta_R$ & shifted pair $(\eta_R+11,h_R+3)$ & $W(R)$\\
					\midrule
					\endfirsthead
					\toprule
					Role & $\rho_R$ & $\eta_R$ & shifted pair $(\eta_R+11,h_R+3)$ & $W(R)$\\
					\midrule
					\endhead
					$P_1$&31&$3$&$(14,3)$&$1447525887$\\
					$P_2$&8&$6$&$(17,3)$&$1447528216$\\
					$P_3$&261&$12$&$(23,3)$&$1447533173$\\
					$Q_1$&184&$-6$&$(5,5)$&$2412528904$\\
					$Q_2$&85&$21$&$(32,1)$&$482530133$\\
					$Q_3$&177&$22$&$(33,1)$&$482531009$\\
					$Q_4$&115&$-10$&$(1,5)$&$2412525699$\\
					$Q_5$&23&$-11$&$(0,5)$&$2412524823$\\
					$Q_6$&16&$17$&$(28,1)$&$482526928$\\
					$Q_7$&27&$-4$&$(7,4)$&$1930025355$\\
					$Q_8$&89&$28$&$(39,0)$&$30665$\\
					$Q_9$&188&$1$&$(12,4)$&$1930029436$\\
					$Q_{10}$&96&$0$&$(11,4)$&$1930028560$\\
					\bottomrule
			\end{longtable}}
			The twelve filler triples of Table~\ref{tab:example-coloring} remain legal, so $\OPT_{\mathrm{SN}}\ge12$. Conversely, a perfect matching of all thirteen triples is impossible: since the main triple fails the source coordinate, all thirteen hyperedges would have to be fillers, but the exact degree system \eqref{eq:q12}--\eqref{eq:q10} has the unique solution with total $2+2+2+1+1+1+1+1+1=12$, contradicting thirteen filler hyperedges. Hence $\OPT_{\mathrm{SN}}=12=12n+\OPT_{\mathrm{N}}$.
			
			The defect ledger of Lemma~\ref{lem:defect-stability} reads as follows on this instance: $n=1$, $v=12$, $d=13n-v=1$; after forgetting labels, the three ports have degree two and the ten private items degree three, so $\delta(P_1)=\delta(P_2)=\delta(P_3)=1$, $\delta(Q_\ell)=0$, $\Delta=3=3d$, and $\Delta_Q=0$. The guaranteed source matching size is $\max\{0,n-4d\}=0$, which is correct; the bound is deliberately conservative on this tiny instance, and its role in the theorem is to remain linear and uniform over arbitrarily large instances. The examples make three points visible: the twelve filler triples are a fixed local scaffold consuming all private copies; the thirteenth triple is present exactly when the source equation holds; and a missing symmetric triple creates three missing incidences, which is the identity $\Delta=3d$ at the start of the quantitative reverse proof.
			
			\subsection{Examples for the L-Reduction}\label{app:examples-lred}
			
			The two examples use the same vertex sets ($|U|=|V|=|W|=2$), the same number of source edges ($p=3$, $r=3$), and the same encoding parameters; only one source edge changes, and the destination optimum changes by exactly one unit.
			
			\subsubsection{Common parameters}
			For the six-coordinate compiler, the indices are only $1$ and $2$. Use shifts $(D_0,\ldots,D_5)=(3,4,8,4,8,2)$ and base $L_N=37$; the shifted target digits are $(9,12,24,12,24,6)$, so
			\[
			T_N=9+12(37)+24(37^2)+12(37^3)+24(37^4)+6(37^5)=461684751,
			\]
			and the barrier value is $\barrier=T_N+1=461684752$. (Audit of the base: after shifting, the largest item digits are $4,6,12,6,12,4$, so the sums of three item digits are at most $12,18,36,18,36,12$, all strictly below $37$, as is every target digit; the scalar calculations are genuinely coordinatewise.) After padding, both examples have compiler class size $m=7$, so one-live separation creates $n=3m=21$ groups, a canonical filler scaffold of $12n=252$ triples, and symmetric classes of $13n=273$ items each; the fixed offset is
			\[
			\Gamma=36m+r=252+3=255.
			\]
			For the symmetric encoding, an exact calculation over the $21$ separated groups gives $\min_{R,i}\eta_{R,i}=-2000645026$ and $\max_{R,i}\eta_{R,i}=3385699279$; use $D_1=2000645026$, $D_2=63$, $D_3=1323$. The largest shifted source digit is $5386344305$, so the largest sum of three source digits is $16159032915$, and $L_S=16159032916$ is a valid base; the four target digits are $(300,\,7386989331,\,189,\,3969)$, giving the symmetric target
			\[
			K_S=16746621154576131373554069341030904.
			\]
			The large decimal representation is not a source of complexity: it contains only four base-$L_S$ digits and is polynomially bounded in the source size.
			
			\subsubsection{A yes-instance (\texorpdfstring{$k^\star=2$}{k*=2})}
			Let $U=\{u_1,u_2\}$, $V=\{v_1,v_2\}$, $W=\{w_1,w_2\}$, and
			\[
			E_Y=\{(u_1,v_1,w_1),\,(u_2,v_2,w_2),\,(u_1,v_2,w_2)\}.
			\]
			The first two edges are disjoint, so $M_Y=\{(u_1,v_1,w_1),(u_2,v_2,w_2)\}$ is a matching of size two, and no matching can contain more than $|U|=2$ edges; hence $k^\star_Y=2$. The represented pair set is $\Pairset_Y=\{(1,1),(1,2),(2,2)\}$ with $r=3$. Table~\ref{tab:ex3-yes-items} lists every nonpadding compiler item with its signed vector, shifted base-$37$ digits, and scalar weight; for example, the item $L_{11}$ has signed vector $(1,1,1,1,1,0)$, shifted digits $(4,5,9,5,9,2)$, and scalar weight $155821138$. Table~\ref{tab:ex3-yes-triples} audits the target sum of every intended compiler triple, Table~\ref{tab:ex3-yes-groups} displays all $21$ one-live separated groups, and Table~\ref{tab:ex3-group1} gives the complete item-level audit of the thirteen symmetric weights in group~$1$.
			
			{\small
				\begin{longtable}{@{}c c p{0.27\textwidth} p{0.24\textwidth} r@{}}
					\caption{All compiler items for the yes-instance.}\label{tab:ex3-yes-items}\\
					\toprule
					Class & Item & Signed vector & Shifted digits & Scalar weight\\
					\midrule
					\endfirsthead
					\toprule
					Class & Item & Signed vector & Shifted digits & Scalar weight\\
					\midrule
					\endhead
					$X_N$ & $A_{1}$ & $(0,-1,-1,0,0,0)$ & $(3,3,7,4,8,2)$ & 153893511 \\
					$X_N$ & $A_{2}$ & $(0,-2,-4,0,0,0)$ & $(3,2,4,4,8,2)$ & 153889367 \\
					$X_N$ & $L_{11}$ & $(1,1,1,1,1,0)$ & $(4,5,9,5,9,2)$ & 155821138 \\
					$X_N$ & $L_{12}$ & $(1,1,1,2,4,0)$ & $(4,5,9,6,12,2)$ & 161494274 \\
					$X_N$ & $L_{22}$ & $(1,2,4,2,4,0)$ & $(4,6,12,6,12,2)$ & 161498418 \\
					$Y_N$ & $B_{1}$ & $(0,0,0,-1,-1,0)$ & $(3,4,8,3,7,2)$ & 151970103 \\
					$Y_N$ & $B_{2}$ & $(0,0,0,-2,-4,0)$ & $(3,4,8,2,4,2)$ & 146296967 \\
					$Y_N$ & $C_{1}$ & $(1,0,0,0,0,1)$ & $(4,4,8,4,8,3)$ & 223238875 \\
					$Y_N$ & $C_{2}$ & $(1,0,0,0,0,2)$ & $(4,4,8,4,8,4)$ & 292582832 \\
					$Y_N$ & $F_{11}$ & $(-1,-2,-2,-2,-2,0)$ & $(2,2,6,2,6,2)$ & 150042476 \\
					$Y_N$ & $F_{12}$ & $(-1,-2,-2,-4,-8,0)$ & $(2,2,6,0,0,2)$ & 138696204 \\
					$Y_N$ & $F_{22}$ & $(-1,-4,-8,-4,-8,0)$ & $(2,0,0,0,0,2)$ & 138687916 \\
					$Z_N$ & $R_{11}$ & $(0,1,1,1,1,0)$ & $(3,5,9,5,9,2)$ & 155821137 \\
					$Z_N$ & $R_{12}$ & $(0,1,1,2,4,0)$ & $(3,5,9,6,12,2)$ & 161494273 \\
					$Z_N$ & $R_{22}$ & $(0,2,4,2,4,0)$ & $(3,6,12,6,12,2)$ & 161498417 \\
					$Z_N$ & $D_{111}$ & $(-2,-1,-1,-1,-1,-1)$ & $(1,3,7,3,7,1)$ & 82624738 \\
					$Z_N$ & $D_{222}$ & $(-2,-2,-4,-2,-4,-2)$ & $(1,2,4,2,4,0)$ & 7603501 \\
					$Z_N$ & $D_{122}$ & $(-2,-1,-1,-2,-4,-2)$ & $(1,3,7,2,4,0)$ & 7607645 \\\bottomrule
				\end{longtable}
			}
			\vskip -0.5cm
			{\small
				\begin{longtable}{@{}c l r@{}}
					\caption{Target-sum audit for every intended compiler triple in the yes-instance.}\label{tab:ex3-yes-triples}\\
					\toprule
					Pair or edge & Triple & Sum\\
					\midrule
					\endfirsthead
					\toprule
					Pair or edge & Triple & Sum\\
					\midrule
					\endhead
					$(1,1)$ & $(A_1,B_1,R_{11})$ & $153893511+151970103+155821137=461684751$\\
					$(1,1,1)$ & $(L_{11},C_1,D_{111})$ & $155821138+223238875+82624738=461684751$\\
					$(1,1)$ & $(L_{11},F_{11},R_{11})$ & $155821138+150042476+155821137=461684751$\\
					$(1,2)$ & $(A_1,B_2,R_{12})$ & $153893511+146296967+161494273=461684751$\\
					$(1,2,2)$ & $(L_{12},C_2,D_{122})$ & $161494274+292582832+7607645=461684751$\\
					$(1,2)$ & $(L_{12},F_{12},R_{12})$ & $161494274+138696204+161494273=461684751$\\
					$(2,2)$ & $(A_2,B_2,R_{22})$ & $153889367+146296967+161498417=461684751$\\
					$(2,2,2)$ & $(L_{22},C_2,D_{222})$ & $161498418+292582832+7603501=461684751$\\
					$(2,2)$ & $(L_{22},F_{22},R_{22})$ & $161498418+138687916+161498417=461684751$\\
					\bottomrule
				\end{longtable}
			}
			
			{\small
				\begin{longtable}{@{}r c c r r r@{}}
					\caption{All separated groups for the yes-instance.}\label{tab:ex3-yes-groups}\\
					\toprule
					Group & Nominal live role & Compiler item & $a_i$ & $b_i$ & $c_i$\\
					\midrule
					\endfirsthead
					\toprule
					Group & Nominal live role & Compiler item & $a_i$ & $b_i$ & $c_i$\\
					\midrule
					\endhead
					1 & $P_1$ & $A_{1}$ & 153893511 & 461684752 & 461684752 \\
					2 & $P_1$ & $A_{2}$ & 153889367 & 461684752 & 461684752 \\
					3 & $P_1$ & $L_{11}$ & 155821138 & 461684752 & 461684752 \\
					4 & $P_1$ & $L_{12}$ & 161494274 & 461684752 & 461684752 \\
					5 & $P_1$ & $L_{22}$ & 161498418 & 461684752 & 461684752 \\
					6 & $P_1$ & $\barrier^X_{6}$ & 461684752 & 461684752 & 461684752 \\
					7 & $P_1$ & $\barrier^X_{7}$ & 461684752 & 461684752 & 461684752 \\
					8 & $P_2$ & $B_{1}$ & 461684752 & 151970103 & 461684752 \\
					9 & $P_2$ & $B_{2}$ & 461684752 & 146296967 & 461684752 \\
					10 & $P_2$ & $C_{1}$ & 461684752 & 223238875 & 461684752 \\
					11 & $P_2$ & $C_{2}$ & 461684752 & 292582832 & 461684752 \\
					12 & $P_2$ & $F_{11}$ & 461684752 & 150042476 & 461684752 \\
					13 & $P_2$ & $F_{12}$ & 461684752 & 138696204 & 461684752 \\
					14 & $P_2$ & $F_{22}$ & 461684752 & 138687916 & 461684752 \\
					15 & $P_3$ & $R_{11}$ & 461684752 & 461684752 & 155821137 \\
					16 & $P_3$ & $R_{12}$ & 461684752 & 461684752 & 161494273 \\
					17 & $P_3$ & $R_{22}$ & 461684752 & 461684752 & 161498417 \\
					18 & $P_3$ & $D_{111}$ & 461684752 & 461684752 & 82624738 \\
					19 & $P_3$ & $D_{222}$ & 461684752 & 461684752 & 7603501 \\
					20 & $P_3$ & $D_{122}$ & 461684752 & 461684752 & 7607645 \\
					21 & $P_3$ & $\barrier^Z_{7}$ & 461684752 & 461684752 & 461684752 \\\bottomrule
				\end{longtable}
			}
			
			\begin{table}[h]
				\centering
				\caption{All thirteen symmetric item weights in group 1 of the yes-instance.}
				\label{tab:ex3-group1}
				\scriptsize
				\setlength{\tabcolsep}{3pt}
				\renewcommand{\arraystretch}{1.1}
				\resizebox{\linewidth}{!}{%
					\begin{tabular}{@{}c c c r@{}}
						\toprule
						Role & Signed vector $(\rho,\eta,hi,hi^2)$ & Shifted digits & Scalar weight\\
						\midrule
						$P_1$ & $(31,461680533,0,0)$ & $(31,2462325559,63,1323)$ & $5582207051525377124449864312837211$\\
						$P_2$ & $(8,1385054256,0,0)$ & $(8,3385699282,63,1323)$ & $5582207051525392045276248039303456$\\
						$P_3$ & $(261,1385054256,0,0)$ & $(261,3385699282,63,1323)$ & $5582207051525392045276248039303709$\\
						$Q_1$ & $(184,-1385054256,2,2)$ & $(184,615590770,65,1325)$ & $5590645762110161102215640446351344$\\
						$Q_2$ & $(85,2308427976,-2,-2)$ & $(85,4309073002,61,1321)$ & $5573768340940593146888564581842349$\\
						$Q_3$ & $(177,2000636735,-2,-2)$ & $(177,4001281761,61,1321)$ & $5573768340940588173279770006353685$\\
						$Q_4$ & $(115,-2000636738,2,2)$ & $(115,8288,65,1325)$ & $5590645762110151154998051295373763$\\
						$Q_5$ & $(23,-1692845497,2,2)$ & $(23,307799529,65,1325)$ & $5590645762110156128606845870862427$\\
						$Q_6$ & $(16,1692845494,-2,-2)$ & $(16,3693490520,61,1321)$ & $5573768340940583199670975430864768$\\
						$Q_7$ & $(27,-615582482,1,1)$ & $(27,1385062544,64,1324)$ & $5586426406817766626528355091849819$\\
						$Q_8$ & $(89,3385690991,-3,-3)$ & $(89,5386336017,60,1320)$ & $5569548985648203644810073802829741$\\
						$Q_9$ & $(188,-307791241,1,1)$ & $(188,1692853785,64,1324)$ & $5586426406817771600137149667338736$\\
						$Q_{10}$ & $(96,0,1,1)$ & $(96,2000645026,64,1324)$ & $5586426406817776573745944242827400$\\\bottomrule
					\end{tabular}%
					}
			\end{table}
			By Theorem~\ref{thm:compiler-identity}, $\OPT_{\mathrm{N}}=r+k^\star=5$, and by \eqref{eq:full-affine},
			\[
			\OPT_{\mathrm{SN}}=36m+r+k^\star=252+3+2=257.
			\]
			The error ledger illustrates $\beta=1$ exactly: a symmetric solution of value $257$ decodes to at least $257-255=2$ source edges, hence is source-optimal; a solution of value $256$ decodes to at least one source edge, and the source error is at most the one-unit destination error. At value 255 the lower bound permits a source error as large as two, equal to the destination error; the decoder may return a better solution.
			
			\subsubsection{A no-instance (\texorpdfstring{$k^\star=1$}{k*=1})}
			Keep the same vertex sets and take
			\[
			E_N=\{(u_1,v_1,w_1),\,(u_1,v_2,w_2),\,(u_2,v_1,w_2)\},
			\]
			so that every pair of source edges intersects: the first two share $u_1$, the first and third share $v_1$, and the last two share $w_2$. Thus no two source edges form a matching, while every single edge is feasible, so $k^\star_N=1$; the instance is a genuine no-instance for a perfect matching of the two vertices per class while remaining nontrivial as a maximization instance (the zero-optimum case is handled separately in Appendix~\ref{app:lred-main}). The represented pair set is $\Pairset_N=\{(1,1),(1,2),(2,1)\}$, again $r=3$, and all common parameters are unchanged; Table~\ref{tab:ex3-no-items} lists every compiler item of the no-instance, and Table~\ref{tab:ex3-no-groups} its $21$ separated groups.
			
			{\small
				\begin{longtable}{@{}c c p{0.27\textwidth} p{0.20\textwidth} 
						r@{}}
					\caption{Every compiler item in the no-instance.}\label{tab:ex3-no-items}\\
					\toprule
					Class & Item & Signed vector & Shifted digits & Scalar weight\\
					\midrule
					\endfirsthead
					\toprule
					Class & Item & Signed vector & Shifted digits & Scalar weight\\
					\midrule
					\endhead
					$X_N$ & $A_{1}$ & $(0,-1,-1,0,0,0)$ & $(3,3,7,4,8,2)$ & 153893511 \\
					$X_N$ & $A_{2}$ & $(0,-2,-4,0,0,0)$ & $(3,2,4,4,8,2)$ & 153889367 \\
					$X_N$ & $L_{11}$ & $(1,1,1,1,1,0)$ & $(4,5,9,5,9,2)$ & 155821138 \\
					$X_N$ & $L_{12}$ & $(1,1,1,2,4,0)$ & $(4,5,9,6,12,2)$ & 161494274 \\
					$X_N$ & $L_{21}$ & $(1,2,4,1,1,0)$ & $(4,6,12,5,9,2)$ & 155825282 \\
					$Y_N$ & $B_{1}$ & $(0,0,0,-1,-1,0)$ & $(3,4,8,3,7,2)$ & 151970103 \\
					$Y_N$ & $B_{2}$ & $(0,0,0,-2,-4,0)$ & $(3,4,8,2,4,2)$ & 146296967 \\
					$Y_N$ & $C_{1}$ & $(1,0,0,0,0,1)$ & $(4,4,8,4,8,3)$ & 223238875 \\
					$Y_N$ & $C_{2}$ & $(1,0,0,0,0,2)$ & $(4,4,8,4,8,4)$ & 292582832 \\
					$Y_N$ & $F_{11}$ & $(-1,-2,-2,-2,-2,0)$ & $(2,2,6,2,6,2)$ & 150042476 \\
					$Y_N$ & $F_{12}$ & $(-1,-2,-2,-4,-8,0)$ & $(2,2,6,0,0,2)$ & 138696204 \\
					$Y_N$ & $F_{21}$ & $(-1,-4,-8,-2,-2,0)$ & $(2,0,0,2,6,2)$ & 150034188 \\
					$Z_N$ & $R_{11}$ & $(0,1,1,1,1,0)$ & $(3,5,9,5,9,2)$ & 155821137 \\
					$Z_N$ & $R_{12}$ & $(0,1,1,2,4,0)$ & $(3,5,9,6,12,2)$ & 161494273 \\
					$Z_N$ & $R_{21}$ & $(0,2,4,1,1,0)$ & $(3,6,12,5,9,2)$ & 155825281 \\
					$Z_N$ & $D_{111}$ & $(-2,-1,-1,-1,-1,-1)$ & $(1,3,7,3,7,1)$ & 82624738 \\
					$Z_N$ & $D_{122}$ & $(-2,-1,-1,-2,-4,-2)$ & $(1,3,7,2,4,0)$ & 7607645 \\
					$Z_N$ & $D_{212}$ & $(-2,-2,-4,-1,-1,-2)$ & $(1,2,4,3,7,0)$ & 13276637 \\
					\bottomrule
				\end{longtable}
			}
			
			{\small 
				\begin{longtable}{@{}r c c r r r@{}}
					\caption{All separated groups for the no-instance.}\label{tab:ex3-no-groups}\\
					\toprule
					Group & Nominal live role & Compiler item & $a_i$ & $b_i$ & $c_i$\\
					\midrule
					\endfirsthead
					\toprule
					Group & Nominal live role & Compiler item & $a_i$ & $b_i$ & $c_i$\\
					\midrule
					\endhead
					1 & $P_1$ & $A_{1}$ & 153893511 & 461684752 & 461684752 \\
					2 & $P_1$ & $A_{2}$ & 153889367 & 461684752 & 461684752 \\
					3 & $P_1$ & $L_{11}$ & 155821138 & 461684752 & 461684752 \\
					4 & $P_1$ & $L_{12}$ & 161494274 & 461684752 & 461684752 \\
					5 & $P_1$ & $L_{21}$ & 155825282 & 461684752 & 461684752 \\
					6 & $P_1$ & $\barrier^X_{6}$ & 461684752 & 461684752 & 461684752 \\
					7 & $P_1$ & $\barrier^X_{7}$ & 461684752 & 461684752 & 461684752 \\
					8 & $P_2$ & $B_{1}$ & 461684752 & 151970103 & 461684752 \\
					9 & $P_2$ & $B_{2}$ & 461684752 & 146296967 & 461684752 \\
					10 & $P_2$ & $C_{1}$ & 461684752 & 223238875 & 461684752 \\
					11 & $P_2$ & $C_{2}$ & 461684752 & 292582832 & 461684752 \\
					12 & $P_2$ & $F_{11}$ & 461684752 & 150042476 & 461684752 \\
					13 & $P_2$ & $F_{12}$ & 461684752 & 138696204 & 461684752 \\
					14 & $P_2$ & $F_{21}$ & 461684752 & 150034188 & 461684752 \\
					15 & $P_3$ & $R_{11}$ & 461684752 & 461684752 & 155821137 \\
					16 & $P_3$ & $R_{12}$ & 461684752 & 461684752 & 161494273 \\
					17 & $P_3$ & $R_{21}$ & 461684752 & 461684752 & 155825281 \\
					18 & $P_3$ & $D_{111}$ & 461684752 & 461684752 & 82624738 \\
					19 & $P_3$ & $D_{122}$ & 461684752 & 461684752 & 7607645 \\
					20 & $P_3$ & $D_{212}$ & 461684752 & 461684752 & 13276637 \\
					21 & $P_3$ & $\barrier^Z_{7}$ & 461684752 & 461684752 & 461684752 \\
					\bottomrule
				\end{longtable}
			}
			
			Now
			\[
			\OPT_{\mathrm{SN}}=36m+r+k^\star=252+3+1=256.
			\]
			There is also a direct decoder explanation: if a symmetric solution had $257$ triples, the combined decoder would return at least $257-255=2$ source edges, and no such source matching exists. Thus the missing $257$th destination triple is exactly the encoded source obstruction, not an artifact of the padding or filler scaffold. The fixed offset $\Gamma=255$ is identical in both examples, so the one-unit source optimum difference appears as an exactly one-unit destination optimum difference; the large numerical weights are enforcement devices and do not distort the optimization gap.

\end{appendices}

\end{document}